\documentclass[twocolumn,preprintnumbers,aps,prr,amsmath,amssymb]{revtex4}
\usepackage{amsmath,amssymb,amsfonts,epsfig,subfigure}
\usepackage{color}
\usepackage[utf8]{inputenc}
\usepackage{CJK}

\usepackage[colorlinks,linkcolor=blue,urlcolor=blue,citecolor=blue]{hyperref}
\newcommand{\sysX}{\text{X}} % 系统X的正体定义
\newcommand{\sysY}{\text{Y}} 
\newcommand{\sysF}{\text{F}}
\newcommand{\sysB}{\text{B}}
\newcommand{\sysex}{\text{ex}}
\newcommand{\syshk}{\text{hk}}
\newcommand{\sysXY}{\text{XY}}
\newcommand{\sysI}{\text{I}}
\newcommand{\sysst}{\text{st}}

\definecolor{MBlue}{RGB}{0, 102, 204}
\def \be {\begin{equation}}
\def \ee {\end{equation}}
\def \ba {\begin{aligned}}
\def \ea {\end{aligned}}
\def \bea {\begin{eqnarray}}
\def \eea {\end{eqnarray}}

\begin{document}
\begin{CJK*}{UTF8}{gbsn}

\thispagestyle{empty}

\begin{center}

\title{Correlation-Aware Fluctuation Theorems for Nonequilibrium Feedback Systems}

\author{Conghua Liu$^{1}$,
Qian Zeng$^{2}$,
Jin Wang$^{3,}$\footnote{Corresponding author: jin.wang.1@stonybrook.edu}}

\affiliation{$^{1}$College of Physics, Jilin University, Changchun 130012, China\\
$^{2}$State Key Laboratory of Electroanalytical Chemistry, Changchun Institute of Applied Chemistry, Chinese Academy of Sciences, Changchun 130022, China\\
$^{3}$ Department of Chemistry and Department of Physics and Astronomy, State University of New York at Stony Brook, Stony Brook, New York 11794, USA}

\begin{abstract}
Information thermodynamics treats correlations as resources that enable work extraction under feedback control. For nonequilibrium feedback systems, we show that correlations themselves also incur
irreversible dissipation. We uncover a hierarchical decomposition of entropy production, where both excess and housekeeping contributions admit further system-only and correlation-related components, each satisfying an integral fluctuation theorem and thereby nonnegative on average. While the Sagawa-Ueda-type decomposition isolates measurement-induced correlations through mutual information or transfer entropy, our decomposition additionally identifies the contribution of correlations to heat exchange during feedback dynamics. This allows us to quantify the irreversible dissipation associated with correlations during both nonstationary relaxation and the maintenance of nonequilibrium steady states, complementing the state-based description of correlation magnitude provided by mutual information. As a consequence, we derive a strictly tighter lower bound on the system-bath entropy production than those obtained from the Sagawa-Ueda inequality and the generalized Hatano-Sasa relation. We further demonstrate regimes in which previous bounds would allow Maxwell's-demon-like operation, whereas the present bound excludes it by explicitly accounting for the thermodynamic cost associated with correlations. Our results reveal the dual thermodynamic role of correlations in nonequilibrium feedback systems.

\end{abstract}

\maketitle
\end{center}
\end{CJK*}

\section{Introduction}
In information thermodynamics, correlations between a system and a feedback controller are generally regarded as thermodynamic resources that enable information-to-energy conversion and enhanced performance. This idea is formalized within the Sagawa-Ueda framework, which establishes fundamental bounds relating mutual information (MI) and work extraction~\cite{InfPhy,nature2012,AR,AU,AT,AV,TSNJP2013,SSSS,AS,AW,JMHMESTW,khdkhj}. MI quantifies the magnitude of correlations, while the generation, erasure, and maintenance of correlations are encoded in dynamical, trajectory-dependent processes. A basic question is therefore whether correlations themselves carry an irreversible thermodynamic cost, beyond their role as information resources.

This issue becomes particularly relevant for feedback systems operating far from equilibrium, where entropy production (EP) decomposes into excess and housekeeping contributions~\cite{AL,BE,BF,BN,HaoGeHongQian2010,HaoGe2009}. Although the Sagawa--Ueda inequality has been sharpened by incorporating housekeeping dissipation into information thermodynamics~\cite{BQ} and by developing demon-involved fluctuation theorems for feedback processes~\cite{AY,BA,TTTT}, these advances do not resolve correlation-related irreversibility within the excess--housekeeping structure. In particular, whether correlations give rise to distinct dissipative contributions during nonstationary relaxation and the maintenance of nonequilibrium steady states, and how these contributions can be isolated and quantified, remain unclear. As a result, the thermodynamic irreversibility associated with correlations in genuine nonequilibrium feedback processes remains unresolved.

Indeed, various widely used information-theoretic quantities have been developed in information thermodynamics, including MI~\cite{AR,AV,AT,AU,BQ}, information flow~\cite{JMHMESTW}, and transfer entropy~\cite{SSSS}. These quantities usually enter thermodynamic inequalities as resource-like correction terms rather than as trajectory-level dissipative measures.  In general, neither these information terms nor their complementary parts in the total EP simultaneously possess a forward/reference path-ratio form and satisfy independent thermodynamic integral fluctuation theorems, and thus they do not identify a nonnegative irreversible cost. This limitation becomes sharp in genuine nonequilibrium feedback systems: even  when the controlled system itself produces no EP, the composite process can still dissipate due to correlations during nonstationary relaxation or the maintenance of nonequilibrium steady states (see SM~\cite{smoi} for an explicit construction). The remaining EP is therefore not an information resource, but an irreducible correlation-associated dissipation that reflects the nonequilibrium character of feedback control.

In this paper, we establish a trajectory-level thermodynamic framework for correlation-related irreversibility in genuine nonequilibrium feedback systems. We show that both excess and housekeeping entropy productions admit further decomposition into system-only and correlation-associated contributions, each satisfying an integral fluctuation theorem. The correlation-associated components account for not only the system--demon correlations established during measurement but also the demon's contribution to heat exchange between the system and the thermal bath during feedback process, revealing a thermodynamic structure beyond conventional mutual-information descriptions. Importantly, we show that irreversible correlation dissipation can persist even when the MI remains constant, demonstrating that correlation magnitude and correlation irreversibility are fundamentally distinct thermodynamic concepts. This structure further leads to thermodynamic bounds that are strictly tighter than the Sagawa-Ueda inequality and the generalized Hatano-Sasa relation, which applies broadly to nonequilibrium feedback-controlled systems~\cite{Koskizilard, Koskirefriger, Paneruolloidal, AW,Mizrajibiological, Itotransduction}.

%%%%%%%%%%%%%%%%%%%%%%%%%%%%%%%%%%%%%%%%%%%%%%%%%%%%%%%%%
%%%%%%%%%%%%%%%%%%%%%%%%%%%%%%%%%%%%%%%%%%%%%%%%%%%%%%%%%

\section{Setup} 
Consider a classical composite system consisting of the controlled system $\sysX$ and the demon $\sysY$, in thermal contact with an idealized heat bath at temperature $T=\beta^{-1}$~\cite{AU,AT,TSNJP2013}. The measurement process is modeled by a one-step Markov chain, expressed as 
\be
\ba
P_{f}(x,y)=\sum_{y'}R^{x}_{y,y'}P_i(x,y'),
\ea
\ee
where $P_i(x,y')$ and $P_f(x,y)$ denote joint probabilities before and after measurement, respectively. $R^{x}_{y,y'}$ is the transition probability from the initial state $(x,y')$ to the final state $(x,y)$. After measurement, a feedback control is applied based on the fixed measurement output $y$. Then, the joint probability distribution $P(x,y)$ evolves according to a master equation: 
\be
\ba
d_{t}P(x,y)=\sum_{x'}[w^{y}_{x,x'}(\lambda_t)P(x',y)-w^{y}_{x',x}(\lambda_t)P(x,y)], 
\ea
\ee
where $\lambda_t$ is the time-dependent control parameter and $w^{y}_{x,x'}(\lambda_t)$ denotes the transition rate from $(x',y)$ to $(x,y)$. 

A significant advancement in stochastic thermodynamics is the formulation of thermodynamic quantities at the single-trajectory level~\cite{AA, AD, AC,AB}. Here, we focus on the controlled system, whose state remains unchanged during the measurement process. In the feedback process, the stochastic EP of the composite system can be expressed as~\cite{AU,TSNJP2013} 
\be
\ba
\sigma_{\text{XY}}=\Delta S_{\text{\sysXY}}-\beta Q_{\text{\sysXY}}=\ln\frac{{P_{\text{F}}[x_{\text{F}}(t),y]}}{{P_{\text{B}}[x_{\text{B}}(t),y]}},
\ea
\ee
where $\Delta S_{\text{XY}}=-\ln P_f(x_f,y)+\ln P_i(x_i,y)$ denotes the change in stochastic entropy of the composite system, and $Q_{\text{XY}}$ is the stochastic heat. $P_i(x_i,y)$ and $P_f(x_f,y)$ are the initial and final state probabilities, while $P_{\text{F}}[x_{\text{F}}(t),y]$ and $P_{\text{B}}[x_{\text{B}}(t),y]$ are the probabilities of the forward trajectory in the forward process and its time-reversed trajectory in the backward process, respectively.  Throughout this paper, heat is defined as positive when it flows from the bath into the system.

Steady-state thermodynamics, originally proposed by Oono and Paniconi~\cite{BE} and subsequently developed for Langevin~\cite{BF,BN} and master-equation systems~\cite{HaoGeHongQian2010,HaoGe2009}, states that total EP can be decomposed into excess and housekeeping components, expressed as 
\be
\ba
\sigma_{\sysXY}=\sigma_{\sysXY}^{\sysex}+\sigma_{\sysXY}^{\syshk}. 
\ea
\ee
The excess and housekeeping components are given by 
\be
\ba
\sigma_{\sysXY}^{\sysex}=\Delta S_{\sysXY}-\beta Q_{\sysXY}^{\sysex},\qquad
\sigma_{\sysXY}^{\syshk}=-\beta Q_{\sysXY}^{\syshk},
\ea
\ee
where $Q_{\sysXY}^{\sysex}$ and $Q_{\sysXY}^{\syshk}$ denote the excess and housekeeping heats, respectively. In the present work, we adopt the nonadiabatic/adiabatic decomposition
of entropy production based on dual dynamics~\cite{AL},
in which the excess and housekeeping EPs correspond
to the nonadiabatic and adiabatic EPs, respectively. For master-equation systems, this approach yields a decomposition consistent with the steady-state thermodynamic framework developed by Ge and Qian~\cite{HaoGeHongQian2010,HaoGe2009}, while naturally enabling a direct formulation of fluctuation
theorems at the trajectory level. Specifically, both the excess and housekeeping EPs can be written as the logarithm of the ratio of trajectory probabilities~\cite{AL, CrooksTEXHK}: 
\be
\ba
\sigma_{\sysXY}^{\sysex}=\ln \frac{P_{\sysF}[x_{\sysF}(t),y]}{\overline{P}_{\sysB}[{x}_{\sysB}(t),y]},\qquad
\sigma_{\sysXY}^{\syshk}=\ln \frac{P_{\sysF}[x_{\sysF}(t),y]}{\overline{P}_{\sysF}[{x}_{\sysF}(t),y]},
\ea
\ee
where $\overline{P}$ represents the probability in dual dynamics. Dual dynamics is defined by replacing the original transition rate with $\overline{w}_{x,x'}^{y}(\lambda_t)={w_{x',x}^{y}(\lambda_t)P^{\sysst}_t(x,y)}/{P^{\sysst}_t(x',y)}$, where $P^{\sysst}_t$ denotes the instantaneous stationary distributions~\cite{AL, CrooksTEXHK}. 
The nonadiabatic/adiabatic decomposition~\cite{AL}
coincides with the excess/housekeeping decomposition
in the Hatano--Sasa framework~\cite{BF} for transitions
between steady states. Specifically, in the
Hatano--Sasa framework, the nonequilibrium potential
is defined as $\phi(x,y;\lambda_t)
=-\ln P_t^{\mathrm{st}}(x,y)$. When both the initial
and final states are stationary, the change in this
potential coincides with the stochastic entropy
change of the composite system, i.e.,
$\Delta\phi=\Delta S_{\mathrm{XY}}$.
Consequently, the Hatano--Sasa functional
$\Delta\phi-\beta Q_{\mathrm{XY}}^{\mathrm{ex}}$
coincides exactly with the nonadiabatic EP, while
the entropy flow into the bath associated with the
housekeeping heat coincides with the adiabatic EP.
For general nonstationary processes, the
nonadiabatic/adiabatic decomposition provides a
natural generalization of this framework by
replacing $\Delta\phi$ with
$\Delta S_{\mathrm{XY}}$ evaluated using the
actual initial and final probability distributions,
while retaining the definitions of the excess
and housekeeping heats.

%%%%%%%%%%%%%%%%%%%%%%%%%%%%%%%%%%%%%%%%%%%%%%%%%%%%%%%%%%
%%%%%%%%%%%%%%%%%%%%%%%%%%%%%%%%%%%%%%%%%%%%%%%%%%%%%%%%%
\section{The two-level decomposition of entropy production}
Since the excess and housekeeping EPs are defined at the level of the joint path probabilities, they characterize the total thermodynamic dissipation associated with nonstationary relaxation and stationary nonequilibrium processes, respectively~\cite{AL,BE,BF,HaoGeHongQian2010,HaoGe2009,BN}. Within this framework, irreversibility arising from correlations is already encoded in these joint EPs and therefore cannot be introduced consistently as an additional independent thermodynamic contribution beyond them. Instead, the role of correlations must be elucidated through an appropriate decomposition of the excess and housekeeping EPs. To this end, we further decompose each EP into marginal (system-only) and mixed (correlation-related) contributions. Specifically, the marginal excess and housekeeping EPs, denoted as $\sigma_{\text{X}}^{\text{ex}}$ and $\sigma_{\text{X}}^{\text{hk}}$, are given by the logarithm of the ratio of marginal trajectory probabilities: 
\be
\ba
\sigma_{\text{X}}^{\text{ex}}=\ln \frac{P_{\text{F}}[x_{\text{F}}(t)]}{\overline{P}_{\text{B}}[{x}_{\text{B}}(t)]},\qquad
\sigma_{\text{X}}^{\text{hk}}=\ln \frac{P_{\text{F}}[x_{\text{F}}(t)]}{\overline{P}_{\text{F}}[{x}_{\text{F}}(t)]}.
\ea
\ee
Furthermore, the mixed excess and housekeeping EPs, $\sigma_{\text{I}}^{\text{ex}}$ and $\sigma_{\text{I}}^{\text{hk}}$, are expressed as the differences between the total and 
marginal components of the excess and housekeeping EPs, respectively. Here, the entropy change of $\text{Y}$, as well as the heat exchange between $\text{Y}$ and the bath, are zero due to the time independence of $y$ in the feedback process. Consequently, after
subtracting the contributions of the system
$\mathrm{X}$ alone, the remaining contributions,
$\sigma_{\mathrm{I}}^{\mathrm{ex}}$ and
$\sigma_{\mathrm{I}}^{\mathrm{hk}}$, are associated
with the correlations between $\mathrm{X}$ and
$\mathrm{Y}$. In addition, the corresponding entropy flow components for each transition are analyzed in Sec.~\ref{BayNetworks}~\cite{smoi}.

%%%%%%%%%%%%%%%%%%%%%%%%%
\begin{figure}[t]
\includegraphics[width=8.5cm,height=4cm]{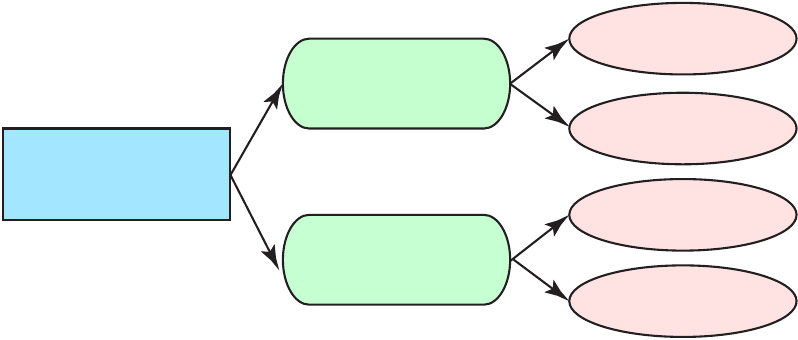}
\put(-223,60){\scalebox{1}{$\sigma_{\text{XY}}=$}}
\put(-236.5,47){\scalebox{1}{$\Delta S_{\text{XY}}-\beta Q_{\text{XY}}$}}
\put(-139,90){\scalebox{1}{$\sigma_{\text{XY}}^{\text{ex}}=$}}
\put(-152,77){\scalebox{1}{$\Delta S_{\text{XY}}-\beta Q_{\text{XY}}^{\text{ex}}$}}
\put(-150.5,24){\scalebox{1}{$\sigma_{\text{XY}}^{\text{hk}}=-\beta Q_{\text{XY}}^{\text{hk}}$}}
\put(-48,104){\scalebox{0.9}{$\sigma_{\text{X}}^{\text{ex}}=$}}
\put(-58,94){\scalebox{0.9}{$\Delta S_{\text{X}}-\beta Q_{\text{X}}^{\text{ex}}$}}
\put(-48,74){\scalebox{0.9}{$\sigma_{\text{I}}^{\text{ex}}=$}}
\put(-58,64){\scalebox{0.9}{$-\Delta I-\beta Q_{\text{I}}^{\text{ex}}$}}
\put(-56,39){\scalebox{0.9}{$\sigma_{\text{X}}^{\text{hk}}=-\beta Q_{\text{X}}^{\text{hk}}$}}
\put(-56,10){\scalebox{0.9}{$\sigma_{\text{I}}^{\text{hk}}=-\beta Q_{\text{I}}^{\text{hk}}$}}
\caption{Schematic illustration of the decomposition of EP, where the ensemble average of each unit is always nonnegative. Here, $\Delta S_{\text{X}}$ and $\Delta I$ represent the change in entropy of system $\text{X}$ and in MI. The entropy flow is correspondingly decomposed into four parts due to the decomposition of EP.}
\label{Fig1}
\end{figure}
%%%%%%%%%%%%%%%%%%%%%%%%

Both $\sigma_{\text{I}}^{\text{ex}}$ and $\sigma_{\text{I}}^{\text{hk}}$ can be interpreted in terms of MI between trajectories~\cite{VVVV, JMH2014, ADS2013, EPR2010,AY, BA, BB}, which vanish for uncorrelated subsystems. We note that $\sigma_{\text{I}}^{\text{ex}}$ and $\sigma_{\text{I}}^{\text{hk}}$ can be expressed as 
\be
\ba
\sigma_{\text{I}}^{\text{ex}}=\ln\frac{P_{\text{F}}[x_{\text{F}}(t)|y]}{P_{\text{F}}[x_{\text{F}}(t)]}-\ln\frac{\overline{P}_{\text{B}}[x_{\text{B}}(t)|y]}{\overline{P}_{\text{B}}[x_{\text{B}}(t)]},
\ea
\ee
\be
\ba
\sigma_{\text{I}}^{\text{hk}}=\ln\frac{P_{\text{F}}[x_{\text{F}}(t)|y]}{P_{\text{F}}[x_{\text{F}}(t)]}-\ln\frac{\overline{P}_{\text{F}}[x_{\text{F}}(t)|y]}{\overline{P}_{\text{F}}[x_{\text{F}}(t)]},
\ea
\ee
thus $\sigma_{\text{I}}^{\text{ex}}$ ($\sigma_{\text{I}}^{\text{hk}}$) corresponds to the difference between the MI of the forward trajectories under the original dynamics and the MI of the backward (forward) trajectories under the dual dynamics. Since trajectory MI encodes correlations distributed over the entire temporal evolution~\cite{VVVV}, the difference with respect to the reference backward process captures the time-antisymmetric component that quantifies irreversible correlation along stochastic paths. Analogous to excess and housekeeping EPs, these two quantities differ only in the choice of reference backward processes and thus characterize distinct facets of correlation irreversibility. In particular, $\sigma_{\mathrm I}^{\mathrm{ex}}$ quantifies the correlation-associated irreversible dissipation arising from nonstationary relaxation, whereas $\sigma_{\mathrm I}^{\mathrm{hk}}$ quantifies its housekeeping counterpart. Remarkably, the latter can remain nonzero on average even in nonequilibrium steady states, where the magnitude of correlations, as quantified by the MI, remains invariant in time. This reveals that correlation magnitude and correlation irreversibility are fundamentally distinct physical concepts. In this sense, our results provide a signature of time irreversibility at the correlation level, complementing state-based descriptions in terms of MI. 

\begin{figure}[t]
\includegraphics[width=8.5cm,height=4cm]{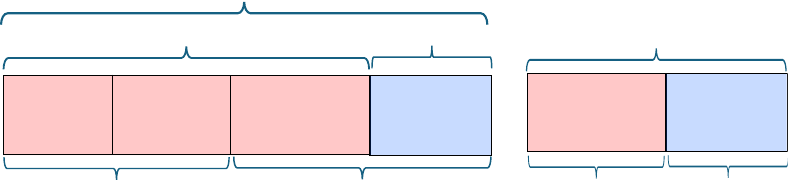}
\put(-233,35){\scalebox{1}{$\Delta S_{\text{X}}$}}
\put(-205,35){\scalebox{1}{$-\beta Q^{\text{ex}}_{\text{X}}$}}
\put(-165,35){\scalebox{1}{$-\beta Q^{\text{ex}}_{\text{I}}$}}
\put(-185,52){\scalebox{1}{$-\beta Q^{\text{ex}}_{\text{XY}}$}}
\put(-122,35){\scalebox{1}{$-\Delta I$}}
\put(-187,90){\scalebox{1}{$\sigma^{\text{ex}}$}}
\put(-237,90){\scalebox{1}{$(1)$}}
\put(-122,90){\scalebox{1}{$-\Delta I$}}
\put(-50,90){\scalebox{1}{$\sigma_{\text{XY}}^{\text{hk}}$}}
\put(-175,118){\scalebox{1}{$\sigma^{\text{ex}}_{\text{XY}}$}}
\put(-237,-8){\scalebox{1}{$(2)$}}
\put(-212,-8){\scalebox{1}{$\sigma_{\text{X}}^{\text{ex}}$}}
\put(-136,-8){\scalebox{1}{$\sigma_{\text{I}}^{\text{ex}}$}}
\put(-74,42){\scalebox{1}{$-\beta Q_{\text{X}}^{\text{hk}}$}}
\put(-33,42){\scalebox{1}{$-\beta Q_{\text{I}}^{\text{hk}}$}}
\put(-66,-8){\scalebox{1}{$\sigma_{\text{X}}^{\text{hk}}$}}
\put(-23,-8){\scalebox{1}{$\sigma_{\text{I}}^{\text{hk}}$}}
\caption{Two types of decomposition of entropy production: (1) the Sagawa--Ueda-type decomposition and (2) the decomposition proposed in the present work. In contrast to the former, our decomposition further separates the heat into system-only and correlation-associated contributions, such that the corresponding entropy production 
components individually satisfy integral fluctuation theorems (derived below).}
\label{Fig12}
\end{figure}

The proposed decomposition is motivated by the following three requirements: (i) the sum of the marginal and mixed contributions must equal the total excess or housekeeping EP, respectively; (ii) the marginal contribution must be a system-only quantity determined solely by the marginal trajectory probabilities of the controlled system $\mathrm{X}$; and (iii) the mixed contribution must characterize the correlations between $\mathrm{X}$ and $\mathrm{Y}$ and therefore vanish when the two subsystems are statistically independent at the trajectory level. To illustrate the implications of these requirements, consider an alternative redistribution preserving $\sigma_{\mathrm{XY}}^{\alpha}$, which can be written as $\tilde{\sigma}_{\mathrm{X}}^\alpha=\sigma_{\mathrm{X}}^\alpha+\phi$ and $\tilde{\sigma}_{\mathrm{I}}^\alpha=\sigma_{\mathrm{I}}^\alpha-\phi$, with $\alpha$ being $\mathrm{ex}$ or $\mathrm{hk}$. Such a redistribution automatically satisfies requirement (i). If $\phi$ depends on the demon variable, the marginal term is no longer system-only, violating requirement (ii). If $\phi$ is determined solely by the marginal trajectory statistics of the system, the mixed term contains a purely marginal contribution and does not generally vanish in the uncorrelated limit, thereby potentially violating requirement (iii). Therefore, a nontrivial redistribution generally alters the physical interpretation of at least one of the two contributions. In addition, such a redistribution does not generally preserve a representation in terms of logarithmic ratios of well-defined marginal or conditional path probabilities, and hence need not satisfy the FT structure established below. In Fig.~\ref{Fig1}, we present the two-level decomposition of the EP, where the ensemble average of each unit is always nonnegative  (proof provided later). Here, the correlation-related contribution not only enters the entropy change \(\Delta S_{\text{XY}}\) through the mutual-information term, but also affects the entropy flow into the bath. This structure is further elucidated in the Bayesian networks for feedback control (see Sec.~\ref{BayNetworks}). In Fig.~\ref{Fig12}, we further illustrate the distinction between the Sagawa--Ueda-type decomposition and the decomposition proposed in the present work. While the former separates the contribution of correlations to the entropy change through the MI term, our decomposition further resolves the contributions of correlations to the entropy flow into the bath. Importantly, this further decomposition is not merely a mathematical rearrangement of thermodynamic quantities, but identifies distinct irreversible contributions that individually satisfy integral fluctuation theorems, as demonstrated in the following section.

%%%%%%%%%%%%%%%%%%%%%%%%%
%%%%%%%%%%%%%%%%%%%%%%%%

%%%%%%%%%%%%%%%%%%%%%%%%%%%%%%%%%%%%%%%%%%%%%%%%%%%%%%%

%%%%%%%%%%%%%%%%% %%%%%%%%%%%%%%%%%%%%%%%%%%%%%%%%%%%%%%%%
%%%%%%%%%%%%%%%%%%%%%%%%%%%%%%%%%%%%%%%%%%%%%%%%%%%%%%%%%
\section{Four new integral fluctuation theorems}
We find that the IFTs hold for both the marginal and mixed components of the excess and housekeeping EPs, written as: 
\be
\ba
\langle e^{-\sigma_{\text{X}}^{\text{ex}}}\rangle=\langle e^{-\sigma_{\text{X}}^{\text{hk}}}\rangle=\langle e^{-\sigma_{\text{I}}^{\text{ex}}}\rangle=\langle e^{-\sigma_{\text{I}}^{\text{hk}}}\rangle=1.
\ea
\ee
The proof proceeds as follows:
\be
\ba
\label{eq:10}
\langle e^{-\sigma_{\text{X}}^{\text{ex}}}\rangle=\sum_{x_{\text{F}}(t),y}P_{\text{F}}[x_{\text{F}}(t),y]\frac{\overline{P}_{\text{B}}[{x}_{\text{B}}(t)]}{P_{\text{F}}[x_{\text{F}}(t)]}=1,
\ea
\ee
\be
\ba
\label{eq:11}
\langle e^{-\sigma_{\text{X}}^{\text{hk}}}\rangle=\sum_{x_{\text{F}}(t),y}P_{\text{F}}[x_{\text{F}}(t),y]\frac{\overline{P}_{\text{F}}[{x}_{\text{F}}(t)]}{P_{\text{F}}[x_{\text{F}}(t)]}=1,
\ea
\ee
\be
\ba
\label{eq:12}
\langle e^{-\sigma_{\text{I}}^{\text{ex}}}\rangle=\sum_{x_{\text{F}}(t),y}P_{\text{F}}[x_{\text{F}}(t),y]\frac{\overline{P}_{\text{B}}[{x}_{\text{B}}(t),y]P_{\text{F}}[x_{\text{F}}(t)]}{P_F[x_{\text{F}}(t),y]\overline{P}_{\text{B}}[{x}_{\text{B}}(t)]}=1,
\ea
\ee
\be
\ba
\label{eq:13}
\langle e^{-\sigma_{\text{I}}^{\text{hk}}}\rangle=\sum_{x_{\text{F}}(t),y}P_{\text{F}}[x_{\text{F}}(t),y]\frac{\overline{P}_{\text{F}}[{x}_{\text{F}}(t),y]P_{\text{F}}[x_{\text{F}}(t)]}{P_{\text{F}}[x_{\text{F}}(t),y]\overline{P}_{\text{F}}[{x}_{\text{F}}(t)]}=1.
\ea
\ee
For both the Eqs.~(\ref{eq:10}) and (\ref{eq:12}) to equal to $1$, it is required that $P_i(x_i, y) \neq 0$ for all initial states $(x_i, y)$~\cite{smoi}. This nonzero initial probability condition, necessary for the validity of the IFT, has also been mentioned in Ref.~\cite{AU}. Otherwise, some trajectories would exist in the backward process without corresponding counterparts in the forward process.

Using Jensen's inequality $\langle e^x\rangle\geq e^{\langle x\rangle}$ in these IFTs, we immediately obtain the nonnegativity of the ensemble average of the units highlighted in pink in Fig.~\ref{Fig1}. Even when the IFTs are violated, $\langle \sigma_{\sysX}^{\sysex} \rangle$ and $\langle \sigma_{\sysI}^{\sysex} \rangle$ remain nonnegative due to the nonnegativity of Kullback-Leibler divergence and the log-sum inequality, respectively~\cite{smoi}. The nonnegativity of $\langle \sigma_{\sysI}^{\sysex} \rangle$ implies a new bound on the average change in MI: 
\be
\ba
\label{eqq19}
\langle\Delta I\rangle\leq -\beta \langle Q_{\text{I}}^{\text{ex}}\rangle,
\ea
\ee
where both sides vanish for independent subsystems~\cite{MIFBOUND}. This inequality reveals a relationship between MI and energy, analogous to the Clausius inequality that connects entropy and energy. In the quasistatic limit, where the driving is slow enough for the system to remain in the instantaneous steady state, the bound is saturated since $\langle\sigma^{\text{ex}}_{\text{XY}}\rangle=0$, and the change in MI is fully accounted for by the correlation-related excess entropy flow. Away from the quasistatic limit, this excess entropy flow generally contains an irreversible contribution that is not converted into a change in MI, except in some special cases such as when the subsystems remain uncorrelated throughout the process. The gap is precisely given by $\langle\sigma_{\text{I}}^{\text{ex}}\rangle$, which characterizes the thermodynamic irreversibility associated with correlations during nonstationary relaxation. Here, our interpretation of $\sigma_{\mathrm I}^{\mathrm{ex}}$ as correlation-associated irreversible dissipation is further supported by the following five properties: (i) it is a trajectory-dependent quantity whose antisymmetric structure makes it odd under the exchange of the forward and reference backward processes;(ii) it satisfies an integral fluctuation theorem; (iii) its ensemble average is nonnegative; (iv) it vanishes in the absence of statistical correlations between the subsystems at the trajectory level; and (v) its nonnegative ensemble average enters the thermodynamic bounds, reducing the upper bound on the extractable work by $T\langle\sigma_{\mathrm I}^{\mathrm{ex}}\rangle$, and this property will be shown in next section. The same reasoning applies to $\sigma_{\mathrm I}^{\mathrm{hk}}$. Moreover, the bound in Eq.~(\ref{eqq19}) is tighter than the Sagawa-Ueda inequality, since
\be
\ba
\langle\Delta I\rangle&\leq -\beta \langle Q_{\text{I}}^{\text{ex}}\rangle\leq -\beta \langle Q_{\text{I}}^{\text{ex}}\rangle + \langle\sigma_{\text{X}}^{\text{ex}}\rangle+\langle\sigma_{\text{X}}^{\text{hk}}\rangle+\langle\sigma_{\text{I}}^{\text{hk}}\rangle\\
&=\langle\Delta S_{\text{X}}\rangle-\beta \langle Q_{\text{XY}}\rangle=\langle\sigma\rangle.
\ea
\ee
Here, the system-bath EP $\sigma$ differs from the total EP $\sigma_{\text{XY}}$ by the change in MI, expressed as $\sigma_{\text{XY}}=\sigma-\Delta I$.

%%%%%%%%%%%%%%%%%%%%%%%%%%%%%%%%%%%%%%%%%%%%%%%%%%%%%%%%%
%%%%%%%%%%%%%%%%%%%%%%%%%%%%%%%%%%%%%%%%%%%%%%%%%%%%%%%%%

\section{Tighter bounds}
A refined decomposition of EP can enhance the bounds on fundamental thermodynamic quantities. Based on the new IFTs, we can write the following inequalities:
\be
\ba
\label{eq:21}
\langle\sigma\rangle\geq\langle\sigma_{\text{XY}}^{\text{hk}}\rangle+\langle\sigma_{\text{I}}^{\text{ex}}\rangle+\langle\Delta I\rangle\geq\langle\sigma_{\text{XY}}^{\text{hk}}\rangle+\langle\Delta I\rangle\geq\langle\Delta I\rangle.
\ea
\ee
In Ref.~\cite{AU}, the Sagawa-Ueda inequality establishes a fundamental constraint for $\langle\sigma\rangle$, given by the relation $\langle\sigma\rangle\geq \langle\Delta I\rangle$. In Ref.~\cite{BQ}, the Hatano-Sasa relation~\cite{BF} has been generalized to feedback-driven processes between nonequilibrium states, demonstrating that $\langle\sigma\rangle\geq \langle\sigma_{\text{XY}}^{\text{hk}}\rangle+\langle\Delta I\rangle$. Our key theoretical advancement is embodied in the relation $\langle\sigma_{\text{X}}^{\text{ex}}\rangle=\langle\sigma_{\text{XY}}\rangle-\langle\sigma_{\text{XY}}^{\text{hk}}\rangle-\langle\sigma_{\text{I}}^{\text{ex}}\rangle\geq 0$, which reveals a further constrained inequality:
\be
\ba
\label{eq:22}
\langle\sigma\rangle\geq\langle\sigma_{\text{XY}}^{\text{hk}}\rangle+\langle\sigma_{\text{I}}^{\text{ex}}\rangle+\langle\Delta I\rangle.
\ea
\ee

Due to the inequalities in Eq.~(\ref{eq:21}), our bound on $\langle\sigma\rangle$ is tighter than the results reported in Refs.~\cite{AU} and~\cite{BQ}. This improvement is anticipated, as our decomposition of EP is the most refined. The refined bound provides additional information
about how the irreversible dissipation associated
with correlations constrains information-to-energy
conversion. Even when the system--bath entropy
production $\langle\sigma\rangle$ is directly
accessible experimentally, its value alone does
not reveal how much irreversible dissipation is
associated with correlations. Although evaluating
the correction terms $\langle\sigma_{\mathrm I}^{\mathrm{ex}}\rangle$
and $\langle\sigma_{\text{XY}}^{\text{hk}}\rangle$ may require additional
information or experimental effort, their explicit
identification allows us to distinguish and quantify
the respective contributions of correlation-associated
excess dissipation and housekeeping dissipation
to the thermodynamic constraints on feedback control.

All three bounds on $\langle\sigma\rangle$ correspond to the nonnegativity of the ensemble averages of the units depicted in Fig.~\ref{Fig1}, while situated at different hierarchical levels, with distinct colors representing each level. These three units are $\sigma_{\text{XY}}$, $\sigma_{\text{XY}}^{\text{ex}}$, and $\sigma_{\text{X}}^{\text{ex}}$, respectively. To achieve the tightest bound on $\langle\sigma\rangle$, one should utilize the inequality 
\be
\ba
\langle\sigma_{\text{min}}\rangle\geq 0,
\ea
\ee
where $\langle\sigma_{\text{min}}\rangle$ is the minimum value among $\langle\sigma_{\text{X}}^{\text{ex}}\rangle$, $\langle\sigma_{\text{X}}^{\text{hk}}\rangle$, $\langle\sigma_{\text{I}}^{\text{ex}}\rangle$, and $\langle\sigma_{\text{I}}^{\text{hk}}\rangle$. These four quantities are generally not ordered and thus are not universally comparable; instead, they provide complementary bounds whose relative tightness depends on the physical regime under consideration~\cite{smoi}. The bound associated with $\langle\sigma_{\mathrm{X}}^{\mathrm{ex}}\rangle\ge0$ is chosen here because it isolates the correlation-related cost while remaining tighter than that obtained from the generalized Hatano-Sasa relation. Our bound also surpasses the recently proposed limit on conditional EP~\cite{BA}, which has since been experimentally verified~\cite{TTTT}. While it is shown to be tighter than the Sagawa-Ueda inequality~\cite{BA}, it is not necessarily stronger than the generalized Hatano-Sasa bound, thereby restricting its applicability in nonequilibrium systems. 

%%%%%%%%%%%%%%%%%%%%%%
\begin{table*}[t]
\setlength{\tabcolsep}{1.5mm}{
\begin{center}
\begin{tabular}{ccccccc}
\hline\hline
& &Our Bounds& & Abreu-Seifert Bounds~\cite{BQ}& & Sagawa-Ueda Bounds~\cite{AU}\\\hline
Absorbed heat $\langle Q_{\text{XY}}\rangle$&$\leq$ & $ Q_{\text{B}}^{\text{SU}}-T\langle\sigma_{\text{XY}}^{\text{hk}}\rangle-T\langle\sigma_{\text{I}}^{\text{ex}}\rangle$&$\leq$ & $ Q_{\text{B}}^{\text{SU}}-T\langle\sigma_{\text{XY}}^{\text{hk}}\rangle$&$\leq$ & $ Q_{\text{B}}^{\text{SU}}$\\
Extractable work $\langle W\rangle$&$\leq$ & $ W_{\text{B}}^{\text{SU}}-T\langle\sigma_{\text{XY}}^{\text{hk}}\rangle-
T\langle\sigma_{\text{I}}^{\text{ex}}\rangle$&$\leq$ & $ W_{\text{B}}^{\text{SU}}-T\langle\sigma_{\text{XY}}^{\text{hk}}\rangle$&$\leq$ &$ W_{\text{B}}^{\text{SU}}$\\
ITE conversion efficiency $\eta$&$\leq$&$ 1+(\langle\sigma_{\text{XY}}^{\text{hk}}\rangle+\langle\sigma_{\text{I}}^{\text{ex}}\rangle)/\langle\Delta I\rangle$&$\leq$&$ 1+\langle\sigma_{\text{XY}}^{\text{hk}}\rangle/\langle\Delta I\rangle$&$\leq$&$ 1$\\
\hline\hline
\end{tabular}
\caption{Comparison of our bounds on heat, work, and information-to-energy (ITE) conversion efficiency with previous results~\cite{AU, BQ}. Here, $Q_{\text{B}}^{\text{SU}} = T\langle\Delta S_{\text{XY}}\rangle = T\langle\Delta S_{\text{X}}\rangle - T\langle\Delta I\rangle$, $W_{\text{B}}^{\text{SU}} = -\Delta F(\text{X}) - T\langle\Delta I\rangle$, and $\eta = (\langle W\rangle + \Delta F(\text{X}))/(-T\langle\Delta I\rangle)$, where $F(\text{X}) = \langle E\rangle - T\langle S_{\text{X}}\rangle$ is the free energy of $\text{X}$. During the feedback process, the correlation is utilized and $\langle\Delta I\rangle < 0$.}
\label{tab1}
\end{center}}
\end{table*}
%%%%%%%%%%%%%%%%%%%%%%

A tighter bound on $\langle\sigma\rangle$ also implies improved constraints for heat, work, and information-to-energy (ITE) conversion efficiency~\cite{AW,TSY2018,JTJ2013,TJJD2021,GSTTH2020}. The first law of thermodynamics is expressed as 
\be
\ba
\Delta E=-W+Q_{\text{XY}},
\ea
\ee
where $W$ is the extractable work, $E$ is the energy of $\text{X}$, and $Q_{\text{XY}}$ is the heat absorbed by $\text{X}$. Combining this expression and $\sigma=\Delta S_{\text{X}}-\beta Q_{\text{XY}}$ with Eq.~(\ref{eq:22}), we obtain new bounds on heat, work, and ITE conversion efficiency. In Table~\ref{tab1}, we compare them with previous results~\cite {AU,BQ}, demonstrating that our bounds are the tightest. This implies that, in nonequilibrium information engines, the upper bounds on the average extractable work and the ITE conversion efficiency are both reduced by the correlation-related energetic cost, which vanishes for uncorrelated subsystems. This also suggests a trade-off in demon-assisted systems: enhancing energy utilization efficiency requires lowering the energetic cost associated with correlations, which in turn limits the achievable control capability.

%%%%%%%%%%%%%%%%%%%%%%%%%%%%%%%%%%%%%%%%%%%%%%%%%%%%%%%%%%%%%%%%%%%%%%%%%%%%%%%%%%%%%%%%%%%%%%%%%%%%%%%%%%%%%%%%%%
\section{Continuous measurement and feedback}
To further illustrate the distinction from the Sagawa-Ueda decomposition, we analyze continuous measurement and feedback in the framework of Ref.~\cite{khdkhj}. The system trajectory and measurement output are denoted by $\mathcal{X}$ and $\mathcal{Y}$, and the feedback protocol is selected according to measurement outputs as \(
\Lambda(\mathcal{Y})\). The thermodynamic irreversibility is characterized by~\cite{khdkhj}
\be
\ba
\sigma+I_c=\ln\frac{P[\mathcal{X},\mathcal{Y}]}{P_{\text{B}}[\mathcal{X}_{\text{B}},\mathcal{Y}]},
\ea
\ee
and the Sagawa--Ueda inequality becomes~\cite{khdkhj}
\be
\ba
\langle\sigma\rangle\geq-\langle I_c\rangle,
\ea
\ee
where 
\be
\ba
\sigma=\ln\frac{P[\mathcal{X}|\Lambda(\mathcal{Y})]}{P_{\text{B}}[\mathcal{X}_{\text{B}}|\Lambda_{\text{B}}(\mathcal{Y})]}
\ea
\ee
and the transfer entropy 
\be
\ba
\label{eqkj24}
I_c=\ln\frac{P_c[\mathcal{Y}|\mathcal{X}]}{P[\mathcal{Y}]}
\ea
\ee
is the information acquired by measurement. Here, the relation $P[\mathcal{X},\mathcal{Y}]=P[\mathcal{X}|\Lambda(\mathcal{Y})]P_c[\mathcal{Y}|\mathcal{X}]$ and $P_{\text{B}}[\mathcal{X}_{\text{B}},\mathcal{Y}]=P_{\text{B}}[\mathcal{X}_{\text{B}}|\Lambda_{\text{B}}(\mathcal{Y})]P[\mathcal{Y}]$ have been used. 

To clarify the physical meanings of $P[\mathcal{X}|\Lambda(\mathcal{Y})]$ and $P_c[\mathcal{Y}|\mathcal{X}]$, we consider a system trajectory $\mathcal{X}=[x_0,x_1,\ldots,x_n]$ and a corresponding sequence of measurement outcomes $\mathcal{Y}=[y_0,y_1,\ldots,y_{n-1}]$. By arranging the system states and measurement outcomes in temporal order, we obtain the joint trajectory $[\mathcal{X},\mathcal{Y}]
=[x_0,y_0,x_1,y_1,\ldots,x_{n-1},y_{n-1},x_n]$.

At each time step $t_k$, the control parameter
$\lambda_k(\mathcal{Y}_k)$ is determined by the
measurement record up to that time,
$\mathcal{Y}_k=[y_0,y_1,\ldots,y_k]$.
For a given measurement record $\mathcal{Y}$,
the corresponding control protocol
$\Lambda(\mathcal{Y})=[\lambda_0(\mathcal{Y}_0),
\ldots,\lambda_{n-1}(\mathcal{Y}_{n-1})]$ is fixed.
The probability of realizing the system trajectory
$\mathcal{X}$ under this prescribed control protocol
is given by~\cite{khdkhj}
\begin{equation}
P[\mathcal{X}|\Lambda(\mathcal{Y})]
=P_0[x_0]\prod_{k=0}^{n-1}
P[x_{k+1}|\mathcal{X}_k,\lambda_k(\mathcal{Y}_k)],
\end{equation}
where $P_0[x_0]$ denotes the initial probability
distribution of the system, and
$P[x_{k+1}|\mathcal{X}_k,\lambda_k(\mathcal{Y}_k)]$
is the transition probability to state $x_{k+1}$
given the system history $\mathcal{X}_k=[x_0,x_1,\ldots,x_k]$ and the
control parameter $\lambda_k(\mathcal{Y}_k)$.
In the presence of feedback control,
$P[\mathcal{X}|\Lambda(\mathcal{Y})]$ generally
differs from the conventional conditional probability
$P[\mathcal{X}|\mathcal{Y}]$, since conditioning on the measurement record also provides information about the underlying system states. This distinction can be explicitly seen from the
joint probability decomposition
$P[\mathcal{X},\mathcal{Y}]
=P[\mathcal{X}|\Lambda(\mathcal{Y})]
P_c[\mathcal{Y}|\mathcal{X}]$, $P[\mathcal{X},\mathcal{Y}]=P[\mathcal{X}|\mathcal{Y}]P[\mathcal{Y}]$, 
and the definition of the transfer entropy
in Eq.~(\ref{eqkj24}), which yield $P[\mathcal{X}|\mathcal{Y}]
=P[\mathcal{X}|\Lambda(\mathcal{Y})]e^{I_c}$.

In addition, we assume that the measurement outcome $y_k$ depends 
on the system trajectory up to the measurement time, 
$X_k=[x_0,x_1,\ldots,x_k]$, and is conditionally 
independent of previous measurement outcomes given $X_k$. 
The quantity $P_c[\mathcal{Y}|\mathcal{X}]$ is then 
defined as the product of the individual measurement 
probabilities~\cite{khdkhj}, i.e., 
\be
\ba
P_c[\mathcal{Y}|\mathcal{X}]
=\prod_{k=0}^{n-1}P[y_k|X_k],
\ea
\ee
where $X_k=[x_0,x_1,\ldots,x_k]$. In the presence of feedback control, this quantity generally differs from the conventional conditional probability 
\be
\ba
P[\mathcal{Y}|\mathcal{X}]
=\prod_{k=0}^{n-1}P[y_k|\mathcal{X},Y_{k-1}],
\ea
\ee
where $Y_{k-1}=[y_0,y_1,\ldots,y_{k-1}]$. 
This distinction arises because the measurement outcome 
$y_k$ influences the subsequent evolution of the system 
through feedback control. Consequently, by Bayes' theorem, 
conditioning on the entire trajectory $\mathcal{X}$ 
generally yields a different probability distribution 
for $y_k$ than conditioning only on $X_k$.

%%%%%%%%%%%%%%%%%%%%%%%%%
\begin{figure*}[t]
\includegraphics[width=0.96\textwidth]{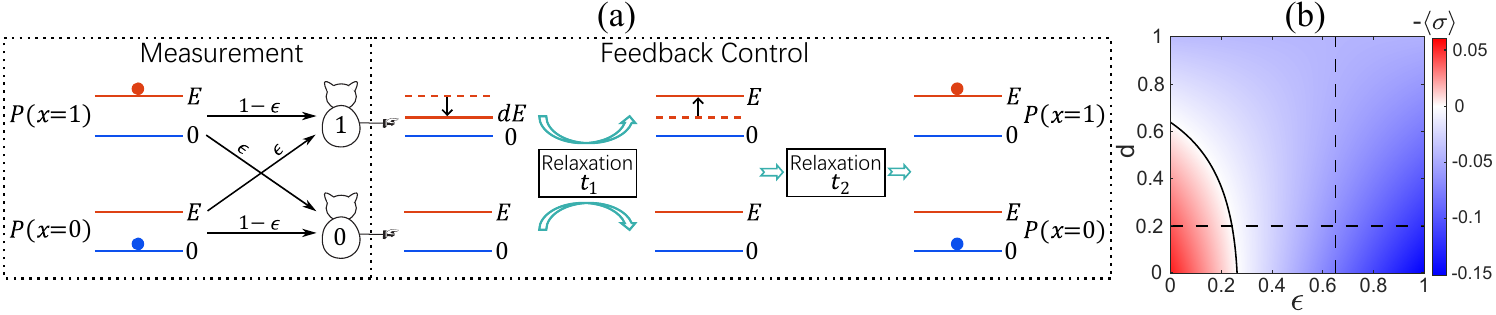}
%\put(-380.5,69){\scalebox{0.7}{Y}}
\put(-382,77){\scalebox{1}{Y}}
\put(-460,77){\scalebox{1}{X}}
\caption{(a) Measurement and feedback scheme. (b) $-\langle\sigma\rangle$ as a function of measurement error probability $\epsilon$ and scale factor $d$.}
\label{Fig2}
\end{figure*}
%%%%%%%%%%%%%%%%%%%%%%% 

We emphasize that the Sagawa--Ueda inequality isolates the correlation generated during measurement, quantified by \(I_c\), but does not explicitly resolve the contribution of correlations induced by the subsequent feedback dynamics. The latter contribution can affect the entropy flux into the bath, as shown previously. Indeed, the forward trajectory mutual information can be decomposed as
\be
\ba
\label{kkkq10}
I_{\mathrm{traj}}
= \ln\frac{P[\mathcal{X},\mathcal{Y}]}{P[\mathcal{X}]P[\mathcal{Y}]}
= \ln\frac{P_c[\mathcal{Y}|\mathcal{X}]}{P[\mathcal{Y}]}
+ \ln\frac{P[\mathcal{X}|\Lambda(\mathcal{Y})]}{P[\mathcal{X}]},
\ea
\ee
where $P[\mathcal{X},\mathcal{Y}]=P_c[\mathcal{Y}|\mathcal{X}]P[\mathcal{X}|\Lambda(\mathcal{Y})]$ has been used~\cite{khdkhj}. The first term is precisely \(I_c\), while the second term quantifies the dependence of the generated system trajectory on the measurement record during the feedback process. In the absence of feedback control, we have
\be
\ba
\label{kkkq11}
P[\mathcal{Y}|\mathcal{X}]
&=\prod_{k=0}^{n-1}P[y_k|\mathcal{X},Y_{k-1}]=\prod_{k=0}^{n-1}P[y_k|\mathcal{X}]\\
&=\prod_{k=0}^{n-1}P[y_k|X_k]=P_c[\mathcal{Y}|\mathcal{X}]
\ea
\ee
where the second equality follows from the assumption that the measurement error does not explicitly depend on previous measurement outcomes $Y_{k-1}$, and the third equality follows from the absence of feedback control. Substituting Eq.~(\ref{kkkq11}) into Eq.~(\ref{kkkq10}), 
we obtain
\be
\ba
\ln\frac{P[\mathcal{X}|\Lambda(\mathcal{Y})]}
{P[\mathcal{X}]}=0.
\ea
\ee
In the backward experiment, no measurement is performed, and hence there is no measurement-induced contribution analogous to $I_c$. The corresponding backward trajectory mutual information is therefore
\be
\ba
\widetilde{I}_{\mathrm{traj}}
= \ln\frac{P_{\text{B}}[\mathcal{X}_{\text{B}},\mathcal{Y}]}{P_{\text{B}}[\mathcal{X}_{\text{B}}]P[\mathcal{Y}]}
= \ln\frac{P_{\text{B}}[\mathcal{X}_{\text{B}}|\Lambda_{\text{B}}(\mathcal{Y})]}
{P_{\text{B}}[\mathcal{X}_{\text{B}}]}.
\ea
\ee
Thus, the trajectory mutual information resolves correlations associated with both measurement and feedback. The total irreversibility can be decomposed as 
\be
\ba
\label{LJIKIJ1}
\sigma+I_c=\sigma_{\text{X}}+\sigma_{\text{I}},
\ea
\ee
with \(\sigma_{\text{X}}=\ln\{P[\mathcal{X}]/P_{\text{B}}[\mathcal{X}_{\text{B}}]\}\) and $\sigma_{\text{I}}=I_{\rm traj}-\widetilde I_{\rm traj}$. The essential difference between the two decompositions in Eq.~(\ref{LJIKIJ1}) lies in whether the contribution associated with correlations arising from the feedback process is explicitly separated from the total irreversibility. Thermodynamically, this contribution is reflected in the correlation-associated heat illustrated in Fig.~\ref{Fig1} and Fig.~\ref{Fig12}. Furthermore, both \(\sigma_{\text{X}}\) and \(\sigma_{\text{I}}\) likewise satisfy independent integral fluctuation theorems and define distinct irreversibility contributions.

%%%%%%%%%%%%%%%%%%%%%%%%%%%%%%%%%%%%%%%%%%%%%%%%%%%%%%%%%
%%%%%%%%%%%%%%%%%%%%%%%%%%%%%%%%%%%%%%%%%%%%%%%%%%%%%%%%%
\section{Simulation verification}
We consider a composite system in contact with a hot bath and a cold bath, whose nonequilibrium steady state is sustained by a persistent heat current (also see Ref.~\cite{smoi} for periodically driven single-bath systems). The corresponding measurement-feedback scheme is illustrated in Fig.~\ref{Fig2}(a), and parameter details are provided in the SM~\cite{smoi}. Initially, $\text{X}$ and $\text{Y}$ are uncorrelated. The demon $\text{Y}$ measures the state of system $\text{X}$ with error probability $P(y\neq x|x)=\epsilon$. If the outcome is $y=1$, the energy of state $x=1$ instantaneously changes from $E$ to $dE$ (with scale factor $0\leq d\leq 1$), followed by relaxation over a time $t_1$. Subsequently, the energy of $x=1$ returns instantaneously from $dE$ to $E$, and the system relaxes for another interval $t_2$ to reach the steady state. Otherwise, the system relaxes for $t_1+t_2$ to reach the same steady state.

%%%%%%%%%%%%%%%%%%%%%%%%%
\begin{figure}[t]
\includegraphics[width=8.5cm]{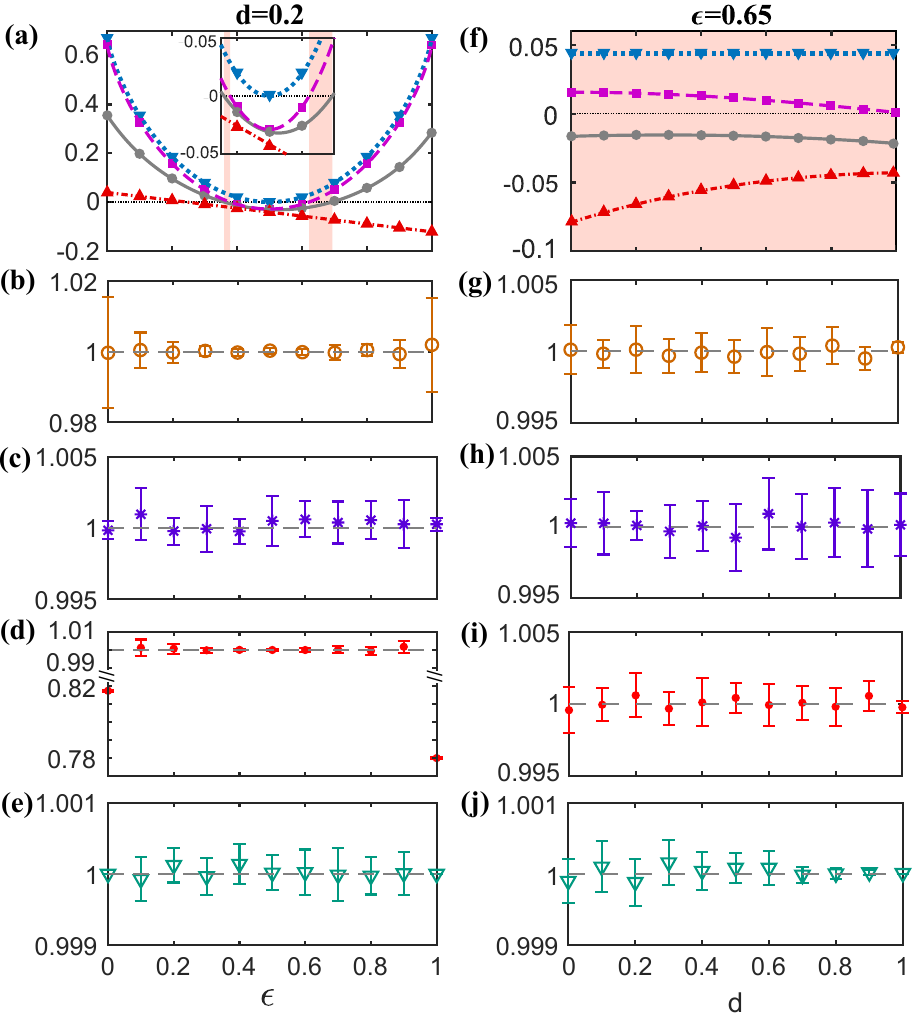}
\caption{(a,f) Numerical verification of the tighter bound on system-bath EP. The dotted curves with filled downward triangles, dashed curves with filled squares, solid curves with filled circles, and dot-dashed curves with filled upward triangles correspond to $-\langle\Delta I\rangle$, $-\langle\sigma_{\text{XY}}^{\text{hk}}\rangle - \langle\Delta I\rangle$, $-\langle\sigma_{\text{XY}}^{\text{hk}}\rangle - \langle\sigma_{\text{I}}^{\text{ex}}\rangle - \langle\Delta I\rangle$, and $-\langle\sigma\rangle$, respectively. Symbols denote numerical results obtained via the Gillespie algorithm, solid lines indicate fitted curves, and the remaining line styles represent analytical results. (b-e, g-j) Numerical verification of the four new IFTs. Vertical coordinates from top to bottom: $\langle\exp(-\sigma_{\text{X}}^{\text{ex}})\rangle$, $\langle\exp(-\sigma_{\text{X}}^{\text{hk}})\rangle$, $\langle\exp(-\sigma_{\text{I}}^{\text{ex}})\rangle$, and $\langle\exp(-\sigma_{\text{I}}^{\text{hk}})\rangle$.}
\label{Fig3}
\end{figure}
%%%%%%%%%%%%%%%%%%%%%%%

The parameters are chosen such that the probability distribution $P(x)$ of the final steady state in the feedback process coincides with that of the initial state in the measurement process. Consequently, the changes in entropy and energy of $\text{X}$ are zero in the entire measurement-feedback process. Measurement does not change the nature of the controlled system, and we have $\langle\Delta S_{\text{X}}\rangle=\langle\Delta E\rangle=0$ for the feedback process. By substituting $-\langle W\rangle+\langle Q_h\rangle+\langle Q_c\rangle=0$ into $-\langle\sigma\rangle=\beta_h\langle Q_h\rangle+\beta_c\langle Q_c\rangle$, the Sagawa-Ueda inequality can then be expressed as $-\langle\Delta I\rangle\geq(\beta_h-\beta_c)\langle Q_h\rangle+\beta_c\langle W\rangle=(\beta_c-\beta_h)\langle Q_c\rangle+\beta_h\langle W\rangle=-\langle\sigma\rangle$, where $\beta_h$ and $\beta_c$ are the inverse temperatures of the hot and cold baths. $\langle W\rangle$ is the extractable work, $\langle Q_h\rangle$ and $\langle Q_c\rangle$ are the heats that $\text{X}$ absorbs from the hot and cold baths, respectively. This indicates that a negative value of $\langle\Delta I\rangle$ might result in $\langle Q_h\rangle<0$, $\langle Q_c\rangle>0$, and $\langle W\rangle>0$. Therefore, utilizing mutual information can enable the reversal of heat transfer and the extraction of work without a decrease in free energy. In the absence of feedback control, we have $\langle\Delta I\rangle=0$, leading to $\langle\sigma\rangle\geq 0$, and the above process becomes prohibited.

In Fig.~\ref{Fig2}(b), we plot the distribution of $-\langle\sigma\rangle$ as a function of $d$ and $\epsilon$. The red region ($\langle\sigma\rangle<0$) below the black solid line is inaccessible without feedback control, and thus corresponds to a Maxwell's-demon-like operational regime. Then, we generate stochastic trajectories for the possible experimental realization in Fig.~\ref{Fig2}(a) and calculate various EPs for $\epsilon = 0.65$ and $d = 0.2$, corresponding to the dashed line in Fig.~\ref{Fig2}(b)~\cite{BBAA, smoi}. While the Sagawa-Ueda inequality and the generalized Hatano-Sasa relation provide bounds on system-bath EP, our findings indicate that these bounds are not sufficiently tight under nonequilibrium scenarios. This is confirmed in Fig.~\ref{Fig3}(a,f) by rewriting Eq.~(\ref{eq:21}) as 
\be
\ba
-\langle\sigma\rangle&\leq-\langle\sigma_{\text{XY}}^{\text{hk}}\rangle-\langle\sigma_{\text{I}}^{\text{ex}}\rangle-\langle\Delta I\rangle\leq-\langle\sigma_{\text{XY}}^{\text{hk}}\rangle-\langle\Delta I\rangle\\
&\leq-\langle\Delta I\rangle.
\ea
\ee
Furthermore, we successfully verify the four IFTs in Fig.~\ref{Fig3}(b-e,g-j), with error bars of less than $2\%$. The violation of the IFT for $\epsilon=0,1$ in Fig.~\ref{Fig3}(d) is due to the zero initial probabilities for certain $(x_i, y)$ in the feedback process (see the next section for a dedicated discussion). 

Moreover, the orange region in Fig.~\ref{Fig3}(a,f) identifies the physically admissible parameter regime in which the upper bounds on $-\langle\sigma\rangle$ derived from the Sagawa-Ueda inequality and the generalized Hatano-Sasa relation remain positive, while our bound becomes negative. In this parameter range, the former bounds would still permit $\langle\sigma\rangle<0$, and thus do not exclude Maxwell's-demon-like operation. By contrast, our bound explicitly incorporates the correlation-related irreversible
contribution and therefore rules out such behavior. This demonstrates that the distinction is not merely a quantitative tightening but a qualitative change in the physically allowed thermodynamic behavior.

%%%%%%%%%%%%%%%%%%%%%%%%%
\begin{figure}[t]
\includegraphics[width=8.5cm]{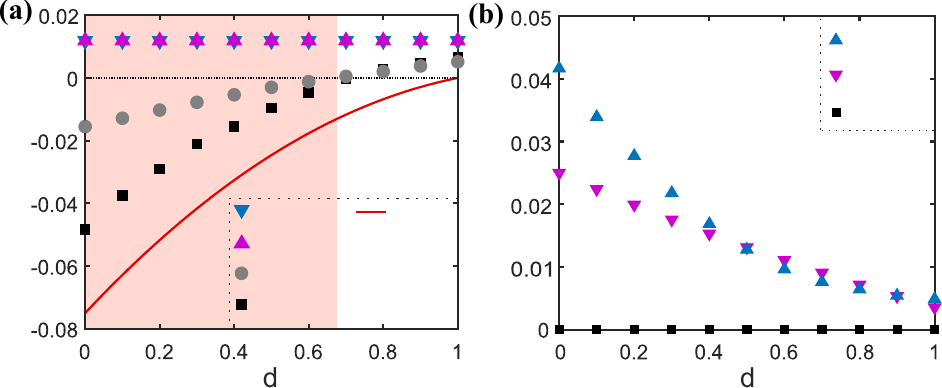}
\put(-175,44){\scalebox{0.5}{$W^{\text{SU}}_{\text{B}}$}}
\put(-175,36){\scalebox{0.5}{$W^{\text{SU}}_{\text{B}}-T\langle\sigma^{\text{hk}}_{\text{XY}}\rangle$}}
\put(-175,27.8){\scalebox{0.5}{$W^{\text{SU}}_{\text{B}}-T\langle\sigma^{\text{hk}}_{\text{XY}}\rangle-T\langle\sigma^{\text{ex}}_{\text{I}}\rangle$}}
\put(-175,19.6){\scalebox{0.5}{$W^{\text{SU}}_{\text{B}}-T\langle\sigma^{\text{hk}}_{\text{XY}}\rangle-T\langle\sigma^{\text{ex}}_{\text{X}}\rangle$}}
\put(-140,43.8){\scalebox{0.5}{$\langle W\rangle$}}
\put(-20,88.5){\scalebox{0.6}{$\langle\sigma^{\text{hk}}_{\text{I}}\rangle$}}
\put(-18,78.9){\scalebox{0.6}{$\langle I\rangle$}}
\put(-19.6,70){\scalebox{0.6}{$\langle\Delta I\rangle$}}
\caption{Two limiting cases: (a) Single-bath setup at $\epsilon=0.55$, where the steady state is an equilibrium state. Different bounds on average extractable work $\langle W\rangle$ are compared. Here, $\Delta F(\text{X})=0$ and the Sagawa-Ueda bound reads $W^{\text{SU}}_{\text{B}}=-T\langle\Delta I\rangle$. (b) The system is maintained in a nonequilibrium steady state over a finite time interval. Each point is calculated via 80000 stochastic trajectories.}
\label{Fig108}
\end{figure}
%%%%%%%%%%%%%%%%%%%%%%%

In addition, we examine two limiting cases of Fig.~\ref{Fig2}(a)~\cite{smoi}. First, when the two-bath setup is reduced to a single-bath setup such that the steady state becomes an equilibrium state, we analyze the extractable work bound in Table~\ref{tab1} and identify an analogous orange regime in Fig.~\ref{Fig108}(a). There, the previous two bounds would permit work extraction via feedback control without a decrease in free energy, whereas our bound strictly forbids such a possibility. Furthermore, we plot the bound obtained by incorporating the energetic cost $T\langle\sigma^{\text{ex}}_{\text{X}}\rangle$, and show that it is not necessarily tighter than the one incorporating $T\langle\sigma^{\text{ex}}_{\text{I}}\rangle$. Second, when the system remains in a nonequilibrium steady state, the irreversible dissipation $\langle\sigma^{\text{hk}}_{\text{I}}\rangle$ is nonzero while the MI remains constant, as shown in Fig.~\ref{Fig108}(b). This demonstrates that correlation dissipation persists even when the MI remains constant, indicating that state-based information measures are insufficient to capture correlation-related irreversibility.

\section{Origin of the anomalous behavior in Fig.~\ref{Fig3}(d)}
In Fig.~\ref{Fig3}(d), the integral fluctuation theorem $\langle e^{-\sigma_{\text{I}}^{\text{ex}}}\rangle=1$ no longer holds for both perfect ($\epsilon=0$) and fully erroneous ($\epsilon=1$) measurements. We show below that this anomaly originates from the vanishing probability of certain initial states in the forward process.

We first analyze the violation of the IFT $\langle e^{-\sigma_{\text{X}}^{\text{ex}}}\rangle=1$. We write
\be
\ba
\label{seq:2}
&\langle e^{-\sigma_{\text{X}}^{\text{ex}}}\rangle=\sum_{x_{\text{F}}(t),y}P_{\text{F}}[x_{\text{F}}(t),y]\times\frac{\overline{P}_{\text{B}}[x_{\text{B}}(t)]}{P_{\text{F}}[x_{\text{F}}(t)]}\\
&=\sum_{(a,b)\in\mathcal{S}}\sum_{x^a_{\text{{F}}}(t),y^b}P_{\text{F}}[x^a_{\text{F}}(t),y^b]\times\frac{\overline{P}_{\text{B}}[x^a_{\text{B}}(t)]}{P_{\text{F}}[x^a_{\text{F}}(t)]}\\
&=\sum_{a\in\mathcal{S}^a}\sum_{b\in\mathcal{S}^{b(a)}}\sum_{x^a_{\text{{F}}}(t),y^b}P_{\text{F}}[x^a_{\text{F}}(t),y^b]\times\frac{\overline{P}_{\text{B}}[x^a_{\text{B}}(t)]}{P_{\text{F}}[x^a_{\text{F}}(t)]}\\
&=\sum_{a\in\mathcal{S}^a}\sum_{x^a_{\text{{F}}}(t)}\bigg\{\sum_{b\in\mathcal{S}^{b(a)}}\sum_{y^b}P_{\text{F}}[x^a_{\text{F}}(t),y^b]\bigg\}\times\frac{\overline{P}_{\text{B}}[x^a_{\text{B}}(t)]}{P_{\text{F}}[x^a_{\text{F}}(t)]}\\
&=\sum_{a\in\mathcal{S}^a}\sum_{x^a_{\text{{F}}}(t)}P_{\text{F}}[x^a_{\text{F}}(t)]\times\frac{\overline{P}_{\text{B}}[x^a_{\text{B}}(t)]}{P_{\text{F}}[x^a_{\text{F}}(t)]}\\
&=\sum_{a\in\mathcal{S}^a}\sum_{x^a_{\text{{B}}}(t)}\overline{P}_{\text{B}}[x^a_{\text{B}}(t)].
\ea
\ee
Here, $\mathcal{S}$ denotes the set of all initial states $(x,y)$ with nonzero probability in the forward process, and events outside $(a,b)\in\mathcal{S}$ cannot occur in the forward process. We denote by $x_{\text{F}}^a(t)$ the forward trajectory starting from $x=a$, by $y^b$ the trajectory with $y=b$, and by $x_{\text{B}}^a(t)$ the backward trajectory ending at $x=a$. Owing to time reversal, a forward trajectory starting from $x=a$ maps onto a backward trajectory terminating at the same state. $\mathcal{S}^a$ denotes the set of all possible $a$ values in $\mathcal{S}$, and $\mathcal{S}^{b(a)}$ the set of all possible $b$ values corresponding to a fixed $a$ in $\mathcal{S}$. The identity
$\sum_{b\in\mathcal{S}^{b(a)}}\sum_{y^b} P_{\text{F}}[x_{\text{F}}^a(t),y^b]=P_{\text{F}}[x_{\text{F}}^a(t)]$
holds because $P_{\text{F}}[x_{\text{F}}^a(t),y^b]=0$ for all $b\notin\mathcal{S}^{b(a)}$. Since the backward trajectories ending at states $a\notin\mathcal{S}^a$ in the reference backward process may occur with nonzero probability due to the master equation evolution, the integral fluctuation theorem can be violated.

A similar mechanism underlies the violation of $\langle e^{-\sigma_{\text{I}}^{\text{ex}}}\rangle=1$. We write
\be
\ba
\label{seq:3}
&\langle e^{-\sigma_{\text{I}}^{\text{ex}}}\rangle=\sum_{x_{\text{F}}(t),y}P_{\text{F}}[x_{\text{F}}(t),y]\times\frac{\overline{P}_{\text{B}}[x_{\text{B}}(t),y]P_{\text{F}}[x_{\text{F}}(t)]}{P_{\text{F}}[x_{\text{F}}(t),y]\overline{P}_{\text{B}}[x_{\text{B}}(t)]}\\
&=\sum_{a\in\mathcal{S}^a}\sum_{b\in\mathcal{S}^{b(a)}}\sum_{x^a_{\text{{F}}}(t),y^b}P_{\text{F}}[x^a_{\text{F}}(t),y^b]\times\frac{\overline{P}_{\text{B}}[x^a_{\text{B}}(t),y^b]P_{\text{F}}[x^a_{\text{F}}(t)]}{P_{\text{F}}[x^a_{\text{F}}(t),y^b]\overline{P}_{\text{B}}[x^a_{\text{B}}(t)]}\\
&=\sum_{a\in\mathcal{S}^a}\sum_{b\in\mathcal{S}^{b(a)}}\sum_{x^a_{\text{{F}}}(t),y^b}\frac{\overline{P}_{\text{B}}[x^a_{\text{B}}(t),y^b]P_{\text{F}}[x^a_{\text{F}}(t)]}{\overline{P}_{\text{B}}[x^a_{\text{B}}(t)]}\\
&=\sum_{a\in\mathcal{S}^a}\sum_{x^a_{\text{{F}}}(t)}\bigg\{\sum_{b\in\mathcal{S}^{b(a)}}\sum_{y^b}\overline{P}_{\text{B}}[x^a_{\text{B}}(t),y^b]\bigg\}\frac{P_{\text{F}}[x^a_{\text{F}}(t)]}{\overline{P}_{\text{B}}[x^a_{\text{B}}(t)]},
\ea
\ee
where $\overline{P}_{\text{B}}[x^a_{\text{B}}(t)]=\sum_{b\in\mathcal{S}^{b}}\sum_{y^{b}}\overline{P}_{\text{B}}[x^a_{\text{B}}(t),y^b]$ because $y$ does not change during the feedback process. The set $\mathcal{S}^b$ comprises all possible $b$ values in $\mathcal{S}$ and is not necessarily identical to $\mathcal{S}^{b(a)}$. Due to the master equation evolution, the backward probability $\overline{P}_{\text{B}}[x^a_{\text{B}}(t),y^b]$ can be nonzero for $b\notin\mathcal{S}^{b(a)}$. Thus, we obtain $\sum_{b\in\mathcal{S}^{b(a)}}\sum_{y^b}\overline{P}_{\text{B}}[x^a_{\text{B}}(t),y^b]\leq \sum_{b\in\mathcal{S}^{b}}\sum_{y^b}\overline{P}_{\text{B}}[x^a_{\text{B}}(t),y^b]$. This contrasts with the forward process, for which $\sum_{b\in\mathcal{S}^{b(a)}}\sum_{y^b} P_{\text{F}}[x_{\text{F}}^a(t),y^b]=P_{\text{F}}[x_{\text{F}}^a(t)]$ as shown before. Since $\sum_{a\in\mathcal{S}^a}\sum_{x^a_{\text{{F}}}(t)}P_{\text{F}}[x^a_{\text{F}}(t)]=1$, Eq.~(\ref{seq:3}) is not necessarily equal to 1 but is always not greater than 1.

%%%%%%%%%%%%%%%%%%%%%%%%%
\begin{figure}[t]
\includegraphics[width=8.4cm]{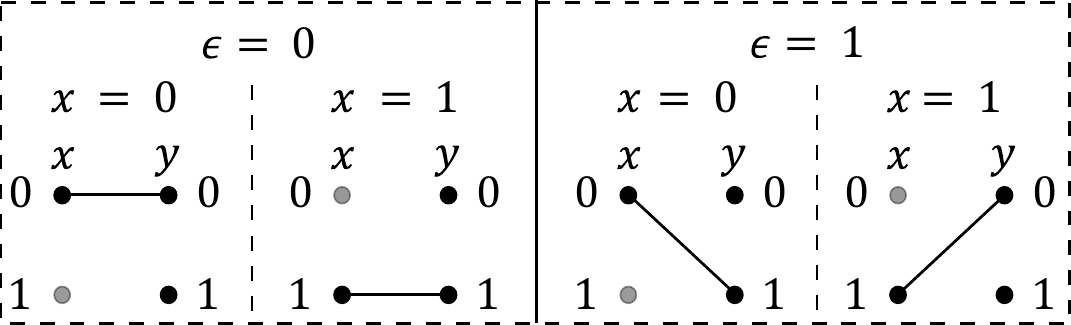}
\caption{Initial states in the feedback process after perfect ($\epsilon=0$) and fully erroneous ($\epsilon=1$) measurements, where the lines indicate initial states with nonzero probability.}
\label{Fig111}
\end{figure}
%%%%%%%%%%%%%%%%%%%%%%%%

We now specify the conditions for which Eq.(\ref{seq:2}) and Eq.(\ref{seq:3}) equal unity. Eq.~(\ref{seq:2}) is unity when $\mathcal{S}^{a}$ includes all the states of system $\text{X}$. Eq.~(\ref{seq:3}) is unity when $\mathcal{S}^{b(a)}=\mathcal{S}^{b}$ for all $a$. Because $y$ does not change over the evolution, $\mathcal{S}^{b}$ includes all the states of system $\text{Y}$. When both conditions are satisfied, the probabilities of all the initial states in the forward process are nonzero. Finally, we account for the anomalous behavior in Fig.~\ref{Fig3}(d) under both perfect and fully erroneous measurements, with the corresponding initial states of the feedback process shown in Fig.~\ref{Fig111}. For $\epsilon=0$, $\mathcal{S}^a=\{0,1\}$, $\mathcal{S}^b=\{0,1\}$, $\mathcal{S}^{b(a=0)}=\{0\}$, and $\mathcal{S}^{b(a=1)}=\{1\}$. For $\epsilon=1$, $\mathcal{S}^a=\{0,1\}$, $\mathcal{S}^b=\{0,1\}$, $\mathcal{S}^{b(a=0)}=\{1\}$, and $\mathcal{S}^{b(a=1)}=\{0\}$. In both cases, the integral fluctuation theorem $\langle e^{-\sigma_{\text{X}}^{\text{ex}}}\rangle=1$ holds since $\mathcal{S}^{a}$ includes all the states of system $\text{X}$, whereas $\langle e^{-\sigma_{\text{I}}^{\text{ex}}}\rangle=1$ is violated since $\mathcal{S}^{b(a=0)}$ and $\mathcal{S}^{b(a=1)}$ differ from $\mathcal{S}^{b}$, in full agreement with the numerical results presented in Fig.~\ref{Fig3}(d).

%%%%%%%%%%%%%%%%%%%%%%%%%%%%%%%%%%%%%%%%%%%%%%%%%%%%%%%%%

\section{Interpretation in Bayesian networks}
\label{BayNetworks}
\begin{figure}[t]
\includegraphics[width=5cm]{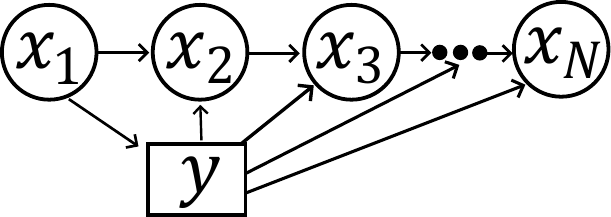}
\caption{Bayesian networks for feedback control. Nodes and edges denote states and causal relationships~\cite{SSSS}.}
\label{Fig121}
\end{figure}

Here, we provide a further interpretation of the proposed decomposition using the Bayesian networks associated with the feedback-control process, as illustrated in Fig.~\ref{Fig121}~\cite{SSSS}. In this representation, \(x_k\) denotes the state of system \(\mathrm X\) at time \(t_k\), while \(y\) represents the state of the demon. In the Bayesian-network factorization of the path probability, the
corresponding pathwise excess entropy-flow factor can be written as 
\be
\ba
\Delta S_{\mathrm{bath}}^{k+1}=\ln \frac{P_{\mathrm{F}}(x_{k+1}\mid x_k,\dots,x_1,y)}{\overline{P}_{\mathrm{B}}(x_k\mid x_{k+1},\dots,x_N,y)}.
\ea
\ee
For dynamics that are Markovian conditioned on \(y\), this expression reduces to the usual form \(\Delta S_{\mathrm{bath}}^{k+1}=\ln [{P_{\mathrm{F}}(x_{k+1}\mid x_k,y)}/{\overline{P}_{\mathrm{B}}(x_k\mid x_{k+1},y)}]\)~\cite{SSSS}.

%%%%%%%%%%%%%%%%%%%%%%%%%
%%%%%%%%%%%%%%%%%%%%%%%%

The correlation-related part of the entropy-flow factor is obtained by subtracting the demon-marginalized contribution from the demon-conditioned one, namely 
\be
\ba
&\Delta S_{\mathrm{bath}}^{k+1(\text{I})}=\\
&\ln\frac{P_{\mathrm{F}}(x_{k+1}\mid x_k,\dots,x_1,y)}{\overline{P}_{\mathrm{B}}(x_k\mid x_{k+1},\dots,x_N,y)}-\ln \frac{P_{\mathrm{F}}(x_{k+1}\mid x_k,\dots,x_1)}{\overline{P}_{\mathrm{B}}(x_k\mid x_{k+1},\dots,x_N)}.
\ea
\ee
Together with the stochastic change in MI, $\Delta I=\ln[{P_f(y|x_N)}/{P_i(y|x_1)}]$, this gives 
\be
\ba
\sigma_{\mathrm I}^{\mathrm{ex}}=-\Delta I+\sum_{k=1}^{N-1}\Delta S_{\mathrm{bath}}^{k+1(\mathrm I)}.
\ea
\ee
The corresponding integral fluctuation theorem can then be written compactly as 
\be
\ba
&\langle \exp[-(\sigma^{\text{ex}}_{\text{I}})]\rangle=\langle \exp[-(-\Delta I+ \sum_{k=1}^{N-1}\Delta S^{k+1(I)}_{\text{bath}})]\rangle\\
&=\sum_{\mathcal{X},y} P_{\text{F}}(\mathcal{X},y)\times\frac{P_f(y|x_N)}{P_i(y|x_1)}\times\frac{\overline{P}_{\text{B}}(x_1|x_2,\dots,x_N,y)}{P_{\text{F}}(x_2|x_1,y)}\times \dots\\
&\times\frac{\overline{P}_{\text{B}}(x_{N-1}|
x_N,y)}{P_{\text{F}}(x_N|x_{N-1},\dots,x_1,y)}\times\frac{P_{\text{F}}(x_2|x_1)}{\overline{P}_{\text{B}}(x_1|x_2,\dots,x_N)}\times\dots\\
&\times\frac{P_{\text{F}}(x_N|x_{N-1},\dots,x_1)}{\overline{P}_{\text{B}}(x_{N-1}|x_{N})}\times\frac{P_f({x_N})P_i({x_1})}{P_i({x_1})P_f({x_N})}\\
&=\sum_{\mathcal{X},y} P_{\text{F}}(\mathcal{X},y)\times\frac{\overline{P}_{\text{B}}(\mathcal{X},y)}{P_{\text{F}}(\mathcal{X},y)}\times \frac{{P}_{\text{F}}(\mathcal{X})}{\overline{P}_{\text{B}}(\mathcal{X})}=1,
\ea
\ee
where $\mathcal{X}=\{x_1,\dots,x_N\}$. This representation shows that \(\sigma_{\mathrm I}^{\mathrm{ex}}\) consists of a mutual-information change and a sum of 
correlation-related entropy-flow contributions associated 
with individual transitions, supporting its interpretation as a correlation-associated irreversible dissipation.

%%%%%%%%%%%%%%%%%%%%%%%%%%%%%%%%%%%%%%%%%%%%%%%%%%%%%%%%%
\section{Conclusions and discussions}
In summary, we have shown that correlations in genuine nonequilibrium feedback systems can introduce thermodynamic irreversibility. This result follows from a hierarchical decomposition of entropy production, in which both excess and housekeeping contributions further split into system-only and correlation-associated components, each satisfying an integral fluctuation theorem and therefore nonnegative on average. Unlike the Sagawa--Ueda-type decomposition, which separates the contribution associated with correlations arising from measurements, quantified by mutual information in single measurement and by transfer entropy in continuous measurements, our decomposition further separates the contribution associated with correlations arising from the feedback process, as thermodynamically reflected in the correlation-associated heat. This structure leads to thermodynamic bounds that are strictly tighter than those derived from the Sagawa-Ueda inequality~\cite{AU} and the generalized Hatano-Sasa relation~\cite{BQ}. In particular, parameter regimes that would still allow Maxwell-demon-like operation under previous bounds can become forbidden once the energetic cost associated with correlations is explicitly accounted for. Our results therefore reveal the dual thermodynamic role of correlations in nonequilibrium feedback systems: while correlations enable information-to-energy conversion, they can also give rise to irreversible dissipation during both relaxation and the maintenance of nonequilibrium steady states, thereby refining the energetic accounting of such processes. Since the present framework relies only on single-trajectory statistics, which have previously been measured in several stochastic thermodynamics experiments~\cite{BBAB, BBAC}, experimental verification should be feasible. Finally, we emphasize that the marginal EP in our decomposition should not be confused with the apparent EP~\cite{JBCVU2012,MPUsei2018,NakazatoIto}. Since the latter is constructed after Markovianizing the projected dynamics, it neglects memory contributions, and the residual part of the total EP is therefore not purely correlation-related. A detailed comparison is given in the SM~\cite{smoi}.

\section*{ACKNOWLEDGMENTS}
C. H. Liu acknowledges support from the National Natural Science Foundation of China Grant Nos. 12547167, 12234019, and 12150004, from the Science and Technology Development Plan Project of Jilin Province under Grant No. SKL 202302029, and from the Postdoctoral Fellowship Program and the China Postdoctoral Science Foundation under Grant No.~GZC20261834.

%%%%%%%%%%%%%%%%%%%%%%%%%%%%%%%%%%%%%%%%%%%%%%%%%%%%%%%%%
%%%%%%%%%%%%%%%%%%%%%%%%%%%%%%%%%%%%%%%%%%%%%%%%%%%%%%%%%

%\newpage

%%%%%%%%%%%%%%%%%%%%%%%%%%%%%%%%%%%%%%%%%%%%%%%%%%%%%%%%%
%%%%%%%%%%%%%%%%%%%%%%%%%%%%%%%%%%%%%%%%%%%%%%%%%%%%%%%%%

%%%%%%%%%%%%%%%%%%%%%%% 
%%%%%%%%%%%%%%%%%%%%%%%%%%%%%%%%%%%%%%%%%%%%%%%%%%%%%%%%%
%%%%%%%%%%%%%%%%%%%%%%%%%%%%%%%%%%%%%%%%%%%%%%%%%%%%%%%%%

%%%%%%%%%%%%%%%%%%%%%%%%%%%%%%%%%%%%%%%%%%%%%%%%%%%%%%%%%
%%%%%%%%%%%%%%%%%%%%%%%%%%%%%%%%%%%%%%%%%%%%%%%%%%%%%%%%%
%%%%%%%%%%%%%%%%%%%%%%%%%%%%%%%%%%%%%%%%%%%%%%%%%%%%%%%%%
%%%%%%%%%%%%%%%%%%%%%%%%%%%%%%%%%%%%%%%%%%%%%%%%%%%%%%%%%

%%%%%%%%%%%%%%%%%%%%%%%%%%%%%%%%%%%%%%%%%%%%%%%%%%%%%%%%%


\begin{thebibliography}{99}

%1
\bibitem{InfPhy}
R. Landauer, \emph{Information is physical}, Phys. Today {\bf 44}, 23 (1991).
%
\bibitem{nature2012}
A. B{\'e}rut, A. Arakelyan, A. Petrosyan, S. Ciliberto, R. Dillenschneider, and E. Lutz, \emph{Experimental verification of Landauer's principle linking information and thermodynamics}, Nature {\bf 483}, 187 (2012).
\bibitem{AR}
J. M. Parrondo, J. M. Horowitz, and T. Sagawa, \emph{Thermodynamics of information}, Nat. Phys. {\bf 11}, 131 (2015).
%6
\bibitem{AV}
T. Sagawa and M. Ueda, \emph{Second Law of Thermodynamics with Discrete Quantum Feedback Control}, Phys. Rev, Lett. {\bf 100}, 080403 (2008).
%5
\bibitem{AT}
T. Sagawa and M. Ueda, \emph{Generalized Jarzynski Equality under Nonequilibrium Feedback Control}, Phys. Rev. Lett. {\bf 104}, 090602 (2010).
%4
\bibitem{AU}
T. Sagawa and M. Ueda, \emph{Fluctuation Theorem with Information Exchange: Role of Correlations in Stochastic Thermodynamics}, Phys. Rev. Lett. {\bf 109}, 180602 (2012).
%
\bibitem{TSNJP2013}
T. Sagawa and M. Ueda, \emph{Role of Mutual Information in
Entropy Production under Information Exchanges}, New
J. Phys. {\bf 15}, 125012 (2013).
%
\bibitem{JMHMESTW}
J. M. Horowitz and M. Esposito, \emph{Thermodynamics with Continuous Information Flow}, Phys. Rev. X {\bf 4},  031015 (2014).
%
\bibitem{khdkhj}
T. Sagawa and M. Ueda, \emph{Nonequilibrium thermodynamics of feedback control}, Phys. Rev. E {\bf 85}, 021104 (2012).
%2
\bibitem{SSSS}
S. Ito and T. Sagawa, \emph{Information thermodynamics on causal networks}, Phys. Rev. Lett. {\bf 111}, 180603 (2013).
%3
\bibitem{AS}
T. Sagawa, \emph{Thermodynamics of Information Processing in Small Systems} (Springer, Japan, 2012).
\bibitem{AW}
S. Toyabe, T. Sagawa, M. Ueda, E. Muneyuki and M. Sano, \emph{Experimental demonstration of information-to-energy conversion and validation of the generalized Jarzynski equality}, Nat. Phys. {\bf 6}, 988 (2010).
%20
\bibitem{BE}
Y. Oono and M. Paniconi, \emph{Steady state Thermodynamics}, Prog. Theor. Phys. Suppl. {\bf 130}, 29 (1998).
%21
\bibitem{BF}
T. Hatano and S. -I. Sasa, \emph{Steady-State Thermodynamics of Langevin Systems}, Phys. Rev. Lett. {\bf 86}, 3463 (2001).
%23
\bibitem{BN}
T. Speck and U. Seifert, \emph{Integral fluctuation theorem for the housekeeping heat}, J. Phys. A: Math Gen. {\bf 38}, L581 (2005).
%
\bibitem{HaoGeHongQian2010}
H. Ge and H. Qian, \emph{Physical origins of entropy production, free energy dissipation, and their mathematical representations}, Phys. Rev. E {\bf 81}, 051133 (2010).
%
\bibitem{HaoGe2009}
H. Ge, \emph{Extended forms of the second law for general time-dependent stochastic processes}, Phys. Rev. E {\bf 80}, 021137 (2009).
%24
\bibitem{AL}
M. Esposito and C. Van den Broeck, \emph{Three Detailed Fluctuation Theorems}, Phys. Rev. Lett. {\bf 104}, 090601 (2010). 
%25
\bibitem{BQ}
D. Abreu and U. Seifert, \emph{Thermodynamics of Genuine Nonequilibrium States under Feedback Control}, Phys. Rev. Lett. {\bf 108}, 030601 (2012).
\bibitem{AY}
P. P. Potts and P. Samuelsson, \emph{Detailed Fluctuation Relation for Arbitrary Measurement and Feedback Schemes}, Phys. Rev. Lett. {\bf 121}, 210603 (2018).
%10
\bibitem{BA}
Q. Zeng and J. Wang, \emph{New fluctuation theorems on Maxwell's demon}, Sci. Adv. {\bf 7}, eabf1807 (2021).
\bibitem{TTTT}
L. L. Yan, J. T. Bu, Q. Zeng, K. Zhang, K. F. Cui, F. Zhou, S. L Su, L. Chen, J. Wang, G. Chen, and M. Feng, \emph{Experimental Verification of Demon-Involved Fluctuation Theorems}, Phys. Rev. Lett. {\bf 133}, 090402 (2024).
%87
\bibitem{smoi}
See Supplemental Material at https://doi.org/10.1103/jgl7-63gj
for the definitions of fundamental quantities, clarifications of
entropy-production decompositions, illustrative examples, mathematical derivations, limiting cases, a systematic comparison of different thermodynamic bounds, and additional analyses of periodically driven systems, which include Refs.~[50, 51].
%
\bibitem{Koskirefriger}
J. V. Koski, A. Kutvonen, I. M. Khaymovich, T. Ala-Nissila, and J. P. Pekola, \emph{On-chip Maxwell's demon as an information-powered refrigerator}, Phys. Rev. Lett. {\bf 115}, 260602 (2015).
%
\bibitem{Koskizilard}
J. V. Koski, V. F. Maisi, J. P. Pekola, and D. V. Averin, \emph{Experimental realization of a Szilard engine with a single electron}, Proc. Natl. Acad. Sci. U.S.A. {\bf 111}, 13786 (2014).
%
\bibitem{Paneruolloidal}
G. Paneru and H. Kyu Pak, \emph{Colloidal engines for innovative tests of information thermodynamics}. Adv. Phys. X {\bf 5}, 1823880 (2020).
%
\bibitem{Itotransduction}
S. Ito and T. Sagawa, \emph{Maxwell's demon in biochemical signal transduction with feedback loop}, Nat. Comm. {\bf 6}, 7498 (2015).
%
\bibitem{Mizrajibiological}
E. Mizraji, \emph{The biological Maxwell's demons: exploring ideas about the information processing in biological systems}, Theor. Biosci. {\bf 140}, 307 (2021).
%28
\bibitem{AD}
U. Seifert, \emph{Entropy production along a stochastic trajectory and an integral fluctuation theorem}, Phys. Rev. Lett. {\bf 95}, 040602 (2005).
%27
\bibitem{AC}
U. Seifert, \emph{Stochastic thermodynamics, fluctuation theorems and molecular machines}, Rep. Prog. Phys. {\bf 75}, 126001 (2012).
%
\bibitem{AA}
 K. Sekimoto,
 \emph{Stochastic Energetics} (Springer, Berlin Heidelberg, 2010).
 %22
\bibitem{AB}
N. Shiraishi, \emph{An Introduction to Stochastic Thermodynamics} (Springer, Singapore, 2023).
%
\bibitem{CrooksTEXHK}
From the viewpoint of the Crooks fluctuation theorem, the total, excess, and housekeeping entropy productions can be interpreted as trajectory entropy productions arising from different choices of backward dynamics: the time-reversed original dynamics, the time-reversed dual dynamics, and the forward dual dynamics, respectively.
%84
\bibitem{VVVV}
F. Tostevin and P. Rein ten Wolde, \emph{Mutual Information between Input and Output Trajectories of Biochemical Networks}, Phys. Rev. Lett. {\bf 102}, 218101 (2009).
\bibitem{JMH2014}
J. M. Horowitz and H. Sandberg, \emph{Second-law-like inequalities with information and their interpretations}, New J. Phys. {\bf 16}, 125007 (2014).
%91
\bibitem{ADS2013}
A. C. Barato, D. Hartich, and U. Seifert, \emph{Information-theoretic versus thermodynamic entropy production in autonomous sensory networks}, Phys. Rev. E {\bf 87}, 042104 (2013).
%92
\bibitem{EPR2010}
E. Tostevin and P. R. Ten Wolde, \emph{Mutual information in time-varying biochemical systems}, Phys. Rev. E {\bf 81}, 061917 (2010).
%65
\bibitem{BB}
G. Diana and M. Esposito, \emph{Mutual entropy production in bipartite systems}, J. Stat. Mech. {\bf 16}, P04010 (2014).


%
\bibitem{MIFBOUND}
Since $-\beta\langle Q_{\text{I}}^{\text{ex}}\rangle=\langle\sigma_{\text{I}}^{\text{ex}}\rangle+\langle\Delta I\rangle$, both $\langle\sigma_{\text{I}}^{\text{ex}}\rangle$ and $\langle\Delta I\rangle$ are information-related terms that vanish for uncorrelated systems.
%
\bibitem{TSY2018}
T. Admon, S. Rahav, and Y. Roichman, \emph{Experimental Realization of an Information Machine with Tunable Temporal Correlations}, Phys. Rev. Lett. {\bf 121}, 180601 (2018).
%88
\bibitem{JTJ2013}
J. M. Horowitz, T. Sagawa, and J. M. Parrondo, \emph{Imitating Chemical Motors with Optimal Information Motors}, Phys. Rev. Lett. {\bf 111}, 010602 (2013).
%89
\bibitem{TJJD2021}
T. K. Saha, J. N. E. Lucero, J. Ehrich, D. A. Sivak, and J. Bechhoefer, \emph{Maximizing power and velocity of an information engine}, Proc. Natl. Acad. Sci. U. S. A. {\bf 118}, e2023356118(2021).
%90
\bibitem{GSTTH2020}
G. Paneru, S. Dutta, T. Sagawa, T. Tlusty, and H. K. Pak, \emph{Efficiency fluctuations and noise induced refrigerator-to-heater transition in information engines}, Nat. Commun. {\bf 11}, 1012 (2020).
%77
\bibitem{BBAA}
D. T. Gillespie, \emph{Exact Stochastic Simulation of Coupled Chemical Reactions}, J. Phys. Chem. {\bf 81}, 2340 (1977).
%78
\bibitem{BBAB}
S. Schuler, T. Speck, C. Tietz, J. Wrachtrup, and U. Seifert, \emph{Experimental Test of the Fluctuation Theorem for a Driven Two-Level System with Time-Dependent Rates}, Phys. Rev. Lett. {\bf 94}, 180602 (2005).
%79
\bibitem{BBAC}
C. Tietz, S. Schuler, T. Speck, U. Seifert, and J. Wrachtrup, \emph{Measurement of Stochastic Entropy Production}, Phys. Rev. Lett. {\bf 97}, 050602 (2006).
\bibitem{JBCVU2012}
J. Mehl, B. Lander, C. Bechinger, V. Blickle, U. Seifert, \emph{Role of hidden slow degrees of freedom in the fluctuation theorem}, Phys. Rev. Letts. 108, 220601 (2012).
\bibitem{MPUsei2018}
M. Uhl, P. Pietzonka, and U. Seifert, \emph{Fluctuations of apparent entropy production in networks with hidden slow degrees of freedom}, J. Stat. Mech.: Theory Exp. 2018, 023203 (2018).
\bibitem{NakazatoIto}
M. Nakazato and S. Ito, \emph{Geometrical aspects of entropy production in stochastic thermodynamics based on Wasserstein distance}, Phys. Rev. Res. {\bf 3}, 043093 (2021).
%36
\bibitem{AM}
M. Esposito and C. Van den Broeck, \emph{Three faces of the second laws. \uppercase\expandafter{\romannumeral1}. Master equation formulation}, Phys. Rev. E {\bf 82}, 011143 (2010).
\bibitem{TMCOVER}
T. M. Cover and J. A. Thomas, \emph{Elements of Information
Theory} (John Wiley\&Sons, New York, 1991).










\end{thebibliography}
\end{document}

\begin{CJK*}{UTF8}{gbsn}

\title{Supplemental Materials for ``Correlation-Aware Fluctuation Theorems for Nonequilibrium Feedback Systems"}

\author{Conghua Liu$^{1}$,
Qian Zeng$^{2}$,
Jin Wang$^{3}$\footnote{Corresponding author: jin.wang.1@stonybrook.edu}}

\affiliation{$^{1}$College of Physics, Jilin University, Changchun 130012, China\\
$^{2}$State Key Laboratory of Electroanalytical Chemistry, Changchun Institute of Applied Chemistry, Chinese Academy of Sciences, Changchun 130022, China\\
$^{3}$ Department of Chemistry and Department of Physics and Astronomy, State University of New York at Stony Brook, Stony Brook, New York 11794, USA}

\maketitle
\end{CJK*}
\onecolumngrid

In Supplemental Material~\ref{Deffundquan}, we provide the definitions of the fundamental quantities used in the main text, and clarify the distinction between marginal and apparent entropy productions introduced in Seifert's work, including their corresponding entropy-flow terms. We also provide a schematic comparison to illustrate the difference between the marginal EP and the system-bath entropy production appearing in the Sagawa-Ueda inequality. In Supplemental Material~\ref{EXAvmep}, we present an explicit nonequilibrium steady-state example in which the marginal, system-only entropy production of the controlled system vanishes, whereas the mixed, correlation-related housekeeping entropy production remains nonzero. In Supplemental Material~\ref{EBtDDF}, we demonstrate the mathematical equivalence between the dual-dynamics formulation and the Ge-Qian decomposition. In Supplemental Material~\ref{section1}, we demonstrate that the integral fluctuation theorems $\langle e^{-\sigma_{\text{X}}^{\text{ex}}}\rangle = 1$ and $\langle e^{-\sigma_{\text{I}}^{\text{ex}}}\rangle = 1$ break down when certain initial probabilities vanish, while the inequalities $\langle\sigma_{\text{X}}^{\text{ex}}\rangle \geq 0$ and $\langle\sigma_{\text{I}}^{\text{ex}}\rangle \geq 0$ still hold. Supplemental Material~\ref{section2} details the example in the main text, including the model setup, parameter choices, numerical scheme, and additional results. In Supplemental Material~\ref{tlimrcase}, we provide the details of the two limiting cases discussed in the main text. In Supplemental Material~\ref{Comtherbound}, we provide a systematic comparison of the thermodynamic bounds that follow from the nonnegativity of the different entropy-production components introduced in the main text. In Supplemental Material~\ref{section3}, we extend the analysis to a periodically driven system and reaffirm our theoretical predictions. Finally, Supplemental Material~\ref{section4} shows that the additional energetic cost, characterized by the entropy production $\langle\sigma_{\text{I}}^{\text{ex}}\rangle$, vanishes when the two subsystems are not correlated.
\tableofcontents

%%%%%%%%%%%%%%%%%%%%%%%%%%%%%%%%%%%%%%%%%%%%%%%%%%%%%%%%%%%%%
\section{Definitions of Fundamental Quantities}
\label{Deffundquan}

In this section, we provide the definitions of the fundamental quantities used in the main text, as well as several related quantities for completeness. These quantities include entropy, apparent entropy production, mutual information, heat, work, entropy production, and information-to-energy conversion efficiency. Specifically, these definitions are listed as follows.

(1) Entropy: Within stochastic thermodynamics, we adopt the Shannon entropy. For a discrete stochastic variable $x$ with probability distribution $P(x)$ of subsystem $\text{X}$, the ensemble-averaged Shannon entropy is defined as $\langle S_{\text{X}}\rangle=-\sum_{x}P(x)\ln P(x)$, while the corresponding stochastic entropy is $S_{\text{X}}=-\ln P(x)$. For the composite system $(\text{X},\text{Y})$ with joint distribution $P(x,y)$, the average entropy reads $\langle S_{\text{X}\text{Y}}\rangle=-\sum_{x,y}P(x,y)\ln P(x,y)$, and the stochastic entropy is $S_{\text{X}\text{Y}}=-\ln P(x,y)$. For continuous variables, the summations are replaced by the integrals.

(2) Apparent entropy production: Apparent entropy production was introduced by J. Mehl et al. for continuous stochastic variables~\cite{JBCVU2012} and later extended to discrete-state systems by M. Uhl et al.~\cite{MPUsei2018}. It characterizes the entropy production inferred when slow hidden degrees of freedom are not observed. Experimentally, they showed that this quantity obeys a fluctuation-theorem-like symmetry with slope 1 in the short-time limit, while at longer times a constant slope different from unity is observed, with possible nonlinear, entropy-production-dependent slopes in the intermediate regime. Consequently, the apparent EP does not, in general, satisfy the standard integral fluctuation theorem that would guarantee the nonnegativity of its ensemble average. 

First, we review the definition of apparent entropy production~\cite{MPUsei2018}.
Consider a composite system \((\mathrm{X},\mathrm{Y})\) evolving according to the master equation
\begin{equation}
\partial_t P(x,y)
=
\sum_{x'}
\left[
w^{y}_{x,x'}(\lambda_t)P(x',y)
-
w^{y}_{x',x}(\lambda_t)P(x,y)
\right].
\end{equation}
By summing over the hidden degrees of freedom \(y\), one obtains an effective evolution equation for the marginal distribution \(P(x)\):
\begin{equation}
\partial_t P(x)
=
\sum_{x'}
\left[
w_{x,x'}(\lambda_t)P(x')
-
w_{x',x}(\lambda_t)P(x)
\right],
\end{equation}
where the effective transition rates are defined as $w_{x,x'}(\lambda_t)
=
\sum_y
w^y_{x,x'}(\lambda_t)
{P(x',y)}/{P(x')}$. This definition exactly preserves the marginal probability current, since $w_{x,x'}(\lambda_t)P_t(x')
=
\sum_y
w^y_{x,x'}(\lambda_t)P_t(x',y)$. Therefore, the above equation gives the exact evolution of the one-time marginal distribution \(P_t(x)\). However, this exactness holds only at the level of the marginal probability flow. The rate \(w_{x,x'}(\lambda_t)\) is an ensemble-averaged rate over all trajectories that are at state \(x'\) at time \(t\). It is not, in general, the true transition rate conditioned on a particular observed history of \(\mathrm{X}\). 

Because the effective rates depend on the instantaneous conditional distribution \(P_t(y|x')\), the effective marginal dynamics are generally not closed as an autonomous Markovian dynamics of \(\mathrm{X}\) alone. The apparent entropy production is then obtained by inserting \(w_{x,x'}(\lambda_t)\) into the Markovian entropy-production formula, yielding
\begin{equation}
\sigma_{\mathrm{app}}
=
\ln\frac{P_i(x_i)}{P_f(x_f)}
+
\sum_{x'\to x}
\ln
\frac{
w_{x,x'}(\lambda_t)
}{
w_{x',x}(\lambda_t)
}.
\end{equation}

This quantity is therefore a Markov-like estimator, which treats the corresponding ensemble-averaged effective rates as if they were the transition rates of a Markov process for the observed variable. Equivalently, one can formally write
\begin{equation}
\sigma_{\mathrm{app}}
=
\ln
\frac{
P_{\mathrm{F}}^{\mathrm{eff}}[x_{\mathrm{F}}(t)]
}{
P_{\mathrm{B}}^{\mathrm{eff}}[x_{\mathrm{B}}(t)]
},
\end{equation}
where \(P_{\mathrm{F}}^{\mathrm{eff}}\) and \(P_{\mathrm{B}}^{\mathrm{eff}}\) are the path probabilities of the effective Markov process constructed from the rates \(w_{x,x'}(\lambda_t)\). For example,
\begin{equation}
\begin{aligned}
P_{\mathrm{F}}^{\mathrm{eff}}[x_{\mathrm{F}}(t)]
=
P_i(x_i)
\prod_{n=1}^{N}
\left\{
w_{x_n,x_{n-1}}(\lambda_{t_n})
\exp\left[
\int_{t_{n-1}}^{t_n}
w_{x_{n-1},x_{n-1}}(\lambda_t)\,dt
\right]
\right\}\times
\exp\left[
\int_{t_N}^{t_f}
w_{x_N,x_N}(\lambda_t)\,dt
\right].
\end{aligned}
\end{equation}

In experiments, the ensemble average is performed by counting the number of sampled trajectories generated by the actual dynamics. The statistical weight of each trajectory is \(1/K\), where \(K\) is the total number of sampled trajectories. In the large-sample limit, the empirical average is equivalent to the true path measure:
\begin{equation}
\frac{1}{K}\sum_{k=1}^{K}(\cdots)
\longrightarrow
\sum_{x_{\mathrm{F}}(t)}
P_{\mathrm{F}}[x_{\mathrm{F}}(t)](\cdots)=\sum_{x_{\mathrm{F}}(t),y}
P_{\mathrm{F}}[x_{\mathrm{F}}(t),y](\cdots).
\end{equation}
This point is important because the apparent entropy production is defined from the effective path-probability ratio, while the experimental trajectories are generated by the original dynamics. Thus, 
\begin{equation}
\left\langle e^{-\sigma_{\mathrm{app}}}\right\rangle_{\mathrm{true}}
=
\sum_{x_{\mathrm{F}}(t),y}
P_{\mathrm{F}}[x_{\mathrm{F}}(t),y]
\frac{
P_{\mathrm{B}}^{\mathrm{eff}}[x_{\mathrm{B}}(t)]
}{
P_{\mathrm{F}}^{\mathrm{eff}}[x_{\mathrm{F}}(t)]
}.
\end{equation}
This quantity is not necessarily equal to unity, because the sampling measure 
\(P_{\mathrm{F}}[x_{\mathrm{F}}(t)]\) is generally different from the effective Markovian path measure 
\(P_{\mathrm{F}}^{\mathrm{eff}}[x_{\mathrm{F}}(t)]\).

Another definition of the apparent entropy production was stated in Ref.~\cite{NakazatoIto}. 
This definition is closely related, but it is formulated at the level of the average entropy-production rate. 
In their manuscript, the Fokker-Planck equation is written as
\begin{equation}
\begin{aligned}
\frac{\partial P(x,y)}{\partial t}
&=
-\frac{\partial }{\partial x}
\left[v^{\text{X}}(x,y)P(x,y)\right]
-\frac{\partial }{\partial y}
\left[v^{\text{Y}}(x,y)P(x,y)\right],
\\
v^{\text{X}}(x,y)
&=
-\mu \frac{\partial}{\partial x}
\left[V(x,y)+T\ln P(x,y)\right],
\\
v^{\text{Y}}(x,y)
&=
-\mu \frac{\partial}{\partial y}
\left[V(x,y)+T\ln P(x,y)\right].
\end{aligned}
\end{equation}
By integrating out the hidden degree of freedom \(y\), one obtains an effective evolution equation for the marginal distribution \(P(x)\):
\begin{equation}
\begin{aligned}
\frac{\partial P^{\text{X}}(x)}{\partial t}
&=
-\frac{\partial}{\partial x}
\left(\overline{v}^{\text{X}}(x)P(x)\right),
\\
\overline{v}^{\text{X}}(x)
&=
\int dy\, v^{\text{X}}(x,y)P(y|x).
\end{aligned}
\end{equation}
Here \(\overline{v}^{\mathrm{X}}(x)\) is the conditional average of the microscopic probability velocity. 
It exactly reproduces the marginal probability current, $\overline{v}^{\mathrm{X}}(x)P(x)
=
\int dy\, v^{\mathrm{X}}(x,y)P(x,y)$, but it is still an averaged current-level quantity. The apparent entropy production rate is then obtained by inserting \(\overline{v}^{\text{X}}(x)\) into the Markovian entropy production rate formula, yielding
\begin{equation}
\label{eqappeq}
\left\langle\dot{\sigma}_{\text{app}}\right\rangle_{\mathrm{eff}}
=
\frac{1}{\mu T}
\int dx\,
\left[\overline{v}^{\text{X}}(x)\right]^2P(x),
\end{equation}
which is always nonnegative. This quantity should therefore be understood as a Markov-form apparent entropy-production rate constructed from the effective marginal current. It is an entropy-production-like rate for the Markovianized marginal description, rather than the exact entropy production rate of the projected non-Markovian process. 

If one further promotes the effective marginal equation to an auxiliary Markov process with path probability \(P_{\mathrm F}^{\mathrm{eff}}[x_{\mathrm{F}}(t)]\), then the corresponding trajectory-level apparent entropy production satisfies an integral fluctuation theorem with respect to that auxiliary process:
\begin{equation}
\begin{aligned}
\left\langle e^{-\sigma_{\mathrm{app}}}\right\rangle_{\mathrm{eff}}
&=
\sum_{x_{\mathrm{F}}(t)}
P_{\mathrm{F}}^{\mathrm{eff}}[x_{\mathrm{F}}(t)]
\frac{
P_{\mathrm{B}}^{\mathrm{eff}}[x_{\mathrm{B}}(t)]
}{
P_{\mathrm{F}}^{\mathrm{eff}}[x_{\mathrm{F}}(t)]
}
\\
&=
\sum_{x_{\mathrm{B}}(t)}
P_{\mathrm{B}}^{\mathrm{eff}}[x_{\mathrm{B}}(t)]
=1 .
\end{aligned}
\end{equation}
Here the subscript ``eff'' is important: the average is taken over the auxiliary effective Markov process, not over the true projected dynamics generated by the original \((\mathrm{X},\mathrm{Y})\) process. Under this same effective path measure, the ensemble-averaged rate of the trajectory-level entropy production is precisely the Markovian apparent entropy-production rate introduced in Eq.~(\ref{eqappeq}).
Thus, the nonnegative rate formula and the integral fluctuation theorem are mutually consistent, but both refer to the same auxiliary Markovianized marginal dynamics.

Then, a natural question is what the difference is between this apparent construction and our decomposition. The key point is that the apparent entropy production is Markov-form. It is obtained by replacing the hidden-variable-dependent dynamics with an effective marginal dynamics, such as replacing $v^{\mathrm{X}}(x,y)$ by its conditional average $\overline{v}^{\mathrm{X}}(x)$, or replacing the transition rates $w^{y}_{x,x'}$ by effective rates $w_{x,x'}$. These effective quantities preserve the exact one-time marginal probability current, but they do not preserve the exact path measure of the projected process. Thus, the apparent entropy production can be interpreted as the entropy production of an auxiliary Markovianized marginal process, once the effective marginal current or rates are promoted to a genuine Markov path measure.

This construction is different from our decomposition, which is based on exact path probabilities of the original dynamics. For a genuinely non-Markovian marginal process, the transition probability of the observed variable generally depends on its full history. Thus, one has
\be
\ba
P_{\mathrm{F}}(x_{k+1}|x_k,\ldots,x_1)
&=\sum_y P_{\mathrm{F}}(x_{k+1}|x_k,\ldots,x_1,y) P_{\mathrm{F}}(y|x_k,\ldots,x_1)
\\
&=\sum_y P_{\mathrm{F}}(x_{k+1}|x_k,y) P_{\mathrm{F}}(y|x_k,\ldots,x_1),
\ea
\ee
where we have used $P_{\mathrm{F}}(x_{k+1}|x_k,\ldots,x_1,y)=P_{\mathrm{F}}(x_{k+1}|x_k,y)$ because the full dynamics are Markovian. The conditional distribution \(P_{\mathrm{F}}(y|x_k,\ldots,x_1)\) is the posterior distribution of the hidden variable at time \(t_k\), conditioned on the whole observed history of \(\mathrm{X}\). It generally differs from the instantaneous ensemble conditional distribution \(P(y|x_k)\), because different observed histories ending at the same state \(x_k\) can contain different information about \(y\). 

By contrast, the effective-rate construction in apparent entropy production uses a Markovianized rate
\begin{equation}
w_{x_{k+1},x_k}
= \sum_y w^{y}_{x_{k+1},x_k} P(y|x_k).
\end{equation}
The essential difference is therefore the replacement
\begin{equation}
P_{\mathrm{F}}(y|x_k,\ldots,x_1)
\longrightarrow P(y|x_k).
\end{equation}
This replacement averages over all histories that end at \(x_k\). 
It preserves the marginal probability current, but it removes the memory contained in the history-conditioned hidden-state distribution. 
Consequently, the apparent entropy production is not the exact non-Markovian entropy production of the observed process. 
It is the entropy production obtained after replacing the projected non-Markovian dynamics by an auxiliary Markovianized marginal dynamics. 
Here ``Markovianized'' does not mean that the marginal evolution equation for \(P_t(x)\) is approximate. 
Rather, it means that the ensemble-averaged effective rate is used as if it were the transition rate for each observed history of \(\mathrm{X}\).

Equivalently, the exact projected non-Markovian entropy flow should be written in terms of history-dependent conditional path probabilities. 
At the \(k\)-th step, the \(\mathrm{X}\)-only conditional entropy-flow contribution in our decomposition takes the form
\begin{equation}
\Delta S_{\mathrm{bath}}^{k+1}
= \ln \frac{ P_{\mathrm{F}}(x_{k+1}|x_k,\ldots,x_1) }
{ P_{\mathrm{B}}(x_k|x_{k+1},\ldots,x_N) }.
\end{equation}
This expression differs from the apparent heat defined with effective rates. 
The apparent construction instead replaces the history-dependent transition probabilities by Markov-form transition rates built from \(P_{t_k}(y_k|x_k)\). 
Hence, the difference between the exact projected entropy flow and the apparent entropy flow may be regarded schematically as a memory correction:
\begin{equation}
\Delta S_{\mathrm{bath}}^{\mathrm{nonMarkov}}
= \Delta s_{\mathrm{bath}}^{\mathrm{app}} + \Delta s_{\mathrm{memory}},
\end{equation}
Here \(\Delta s_{\mathrm{memory}}\) represents the correction arising from the difference between the history-conditioned distribution 
\(P_{\mathrm{F}}(y_k|x_k,\ldots,x_1)\) and the instantaneous ensemble conditional distribution 
\(P_{t_k}(y_k|x_k)\) used in the effective-rate description. 

Only under special conditions do the exact projected dynamics and the effective Markovianized dynamics coincide. 
The general condition is that, for every observed history and every allowed transition,
\[
\sum_y w^y_{x_{k+1},x_k}(\lambda_{t_k})P_{\rm F}(y|x_k,\ldots,x_1)
=
\sum_y w^y_{x_{k+1},x_k}(\lambda_{t_k})P_{t_k}(y|x_k).
\]
A stronger sufficient condition is
\[
P_{\rm F}(y|x_k,\ldots,x_1)=P_{t_k}(y|x_k)
\]
for all relevant histories. This can occur under time-scale separation, where the hidden variable rapidly relaxes to the conditional stationary distribution. Another special case occurs when all visible transition rates are independent of the hidden state,
\(w^y_{x',x}(\lambda_t)=w_{x',x}(\lambda_t)\). In this case,
\[
\sum_y w^y_{x',x}(\lambda_t)P_{\rm F}(y|x,\ldots)
=
\sum_y w^y_{x',x}(\lambda_t)P_t(y|x)
=
w_{x',x}(\lambda_t),
\]
even if the two conditional distributions of \(y\) are different. Thus, the hidden memory may still be present, but it does not affect the observed transition statistics of \(X\).

More importantly, the difference between the total entropy production and the apparent entropy production is not a purely correlation-related term. It also contains the memory correction lost by Markovianizing the observed dynamics. Therefore, the remaining contribution does not have the same physical meaning as the correlation-associated dissipation introduced in our framework.

%%%%%%%%%%%%%%%%%%%%%%%%%
\begin{figure}[t]
\includegraphics[width=8.5cm]{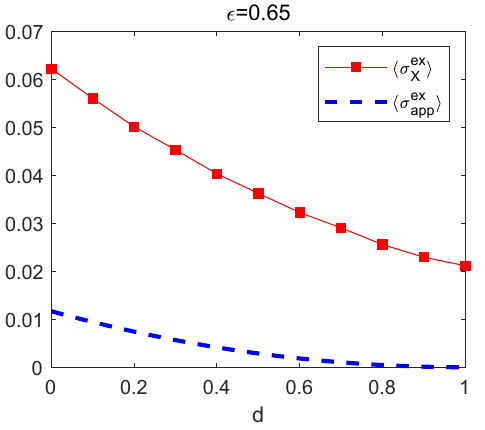}
\caption{Numerical comparison of the marginal excess entropy production $\langle\sigma^{\text{ex}}_{\text{X}}\rangle$ and the apparent excess entropy production $\langle\sigma^{\text{ex}}_{\text{app}}\rangle$. The parameter sets are the same as those used in Fig. 4(f-j) of the main text.}
\label{Figapp}
\end{figure}
%%%%%%%%%%%%%%%%%%%%%%%

For comparison with our decomposition, we further introduce the apparent excess entropy production in a discrete system. 
When the joint distribution \(P(x,y)\) reaches a stationary state, the marginal distribution \(P(x)\) is also stationary. 
Denoting the stationary marginal distribution by \(P^{\mathrm{st}}(x)\), the apparent excess entropy production is defined as
\begin{equation}
\left\langle\sigma_{\mathrm{app}}^{\mathrm{ex}}\right\rangle_{\text{eff}}
=
\int dt
\left\{
\sum_{x,x'}
w_{x,x'}(\lambda_t)P(x')
\ln
\frac{
P^{\mathrm{st}}(x)P(x')
}{
P^{\mathrm{st}}(x')P(x)
}
\right\}.
\end{equation}
This definition allows a direct comparison between the apparent excess entropy production and the marginal excess entropy production in our decomposition. 
In our numerical example, the apparent contribution is smaller, as illustrated in Fig.~\ref{Figapp}.

\begin{figure}[t]
\includegraphics[width=7cm]{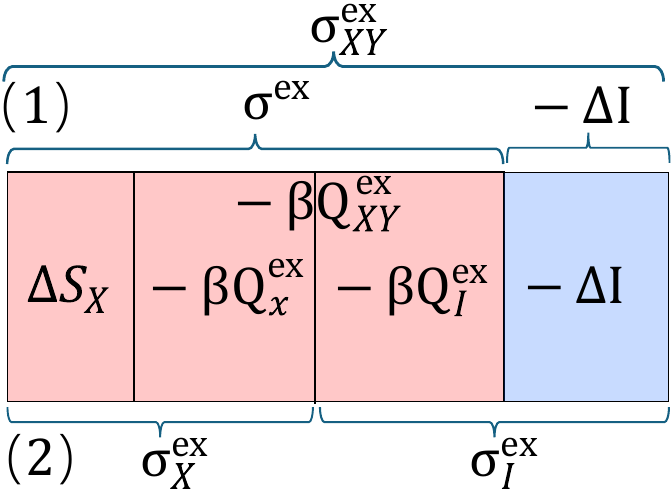}
\caption{Two types of decomposition of the total excess EP:
(1) the Sagawa-Ueda-type decomposition;
(2) the decomposition proposed in the present work, in which the system-only and correlation-related contributions are explicitly separated.}
\label{Fig199u}
\end{figure}

(3) System-bath entropy production: The system-bath entropy production entering the Sagawa--Ueda inequality is defined as the sum of the stochastic entropy change of the controlled system and the entropy change of the heat bath, $\sigma=\Delta S_{\text{X}}-\beta Q_{\text{XY}}$, where $Q_{\mathrm{XY}}$ denotes the heat absorbed by the composite system from the bath. To clarify the difference between the system-bath entropy production and our trajectory-level decomposition, we schematically compare the two constructions in the nonstationary relaxation case, as shown in Fig.~\ref{Fig199u}. In the Sagawa-Ueda framework, the total excess entropy production, $\sigma_{\mathrm{XY}}^{\mathrm{ex}}$, is decomposed into a system-bath excess entropy production, $\sigma^{\mathrm{ex}}$, and the decrease in mutual information, $-\Delta I$. The system-bath excess entropy production $\sigma^{\mathrm{ex}}$ further consists of the entropy change of the controlled system, $\Delta S_{\mathrm{X}}$, and the excess entropy flux from the heat bath, $-\beta Q_{\mathrm{XY}}^{\mathrm{ex}}$. Although $-\Delta I$ is explicitly correlation-related, $\sigma^{\mathrm{ex}}$ itself cannot be regarded as a genuinely marginal quantity. This is because the correlation-related entropy-flow term $-\beta Q^{\text{ex}}_{\text{I}}=\sigma^{\text{ex}}_{\text{I}}+\Delta I$ is absorbed into $\sigma^{\mathrm{ex}}$. We refer to $-\beta Q_{\mathrm{I}}^{\mathrm{ex}}$ as a correlation-related term, since $\sigma_{\mathrm{I}}^{\mathrm{ex}}$ is associated with trajectory-level mutual information, whereas $\Delta I$ is related to state-level mutual information; both quantify correlation-dependent contributions.
%%%%%%%%%%%%%%%%%%%%%%%%%
%%%%%%%%%%%%%%%%%%%%%%%%

(4) Mutual information: We distinguish between state mutual information and trajectory mutual information.

The state mutual information measures the magnitude of instantaneous correlation between the two subsystems. For the joint probability distribution $P(x,y)$ of the composite system $(\text{X},\text{Y})$, the ensemble-average state mutual information is defined as $\langle I\rangle=\sum_{x,y}P(x,y)\ln\frac{P(x,y)}{P(x)P(y)}$, while the stochastic state mutual information is $I=\ln\frac{P(x,y)}{P(x)P(y)}$. It satisfies the standard identity $S_{\text{X}\text{Y}}=S_{\text{X}}+S_{\text{Y}}-I$, where $S_{\text{X}\text{Y}}$ is the entropy of the composite system, while $S_{\text{X}}$ and $S_{\text{Y}}$ denote the marginal entropies of the subsystems $\text{X}$ and $\text{Y}$.

The trajectory mutual information encodes correlations distributed over
the entire temporal evolution, which has been discussed in F. Tostevin and P. Rein ten Wolde~\cite{FTPRein2009}. For joint trajectories $(x(t),y(t))$ with path probability $P[x(t),y(t)]$, the stochastic trajectory mutual information is defined as $I_{\text{traj}}(\text{X},\text{Y})=\ln\frac{P[x(t),y(t)]}{P[x(t)]P[y(t)]}$, where the marginal path probabilities are obtained by summing (or integrating) over the complementary trajectories. The ensemble-averaged trajectory mutual information is then given by $\langle I_{\text{traj}}(\text{X},\text{Y})\rangle=\sum_{x(t),y(t)}P[x(t),y(t)]\ln\frac{P[x(t),y(t)]}{P[x(t)]P[y(t)]}$.

(5) Heat: For a discrete-state composite system $(\text{X}, \text{Y})$ coupled to a thermal reservoir at temperature $T$, local detailed balance reads: $\ln\frac{w^y_{x,x'}(\lambda_t)}{w^y_{x',x}(\lambda_t)}=-\beta[E_{x,y}(\lambda_t)-E_{x',y}(\lambda_t)]$, where $E_{x,y}(\lambda_t)$ denotes the energy of state $(x,y)$ and $\beta=1/T$. The ensemble-averaged heat flow absorbed by the system is $\langle\dot{Q}_{\text{XY}}\rangle=\sum_{x,x',y}[E_{x,y}(\lambda_t)-E_{x',y}(\lambda_t)]w^y_{x,x'}(\lambda_t)P(x',y)$. Using local detailed balance, the total average heat over a time interval is $\langle{Q_{\text{XY}}}\rangle=-T\int dt\sum_{x,x',y}w^y_{x,x'}(\lambda_t)P(x',y)\ln\frac{w^y_{x,x'}(\lambda_t)}{w^y_{x',x}(\lambda_t)}$. At the trajectory level, the stochastic heat satisfies $Q_{\text{XY}}=T(\Delta S_{\text{XY}}-\sigma_{\text{XY}})$, where the stochastic entropy production is $\sigma_{\text{XY}}=\ln\frac{P_{\text{F}}[x_{\text{F}}(t),y]}{P_{\text{B}}[x_{\text{B}}(t),y]}$ and the stochastic system entropy change is $\Delta S_{\text{XY}}=-\ln P_f(x_f,y)+\ln P_i(x_i,y)$.

(6) Work: If the system energy depends explicitly on a time-dependent control parameter $\lambda_t$, i.e., $E_{x,y}(\lambda_t)$, the ensemble-averaged extracted work rate is defined as: $\langle\dot{W}\rangle=-\sum_{x,y} P(x,y)\frac{\partial E_{x,y}(\lambda_t)}{\partial \lambda}\dot{\lambda}_t$. The total extracted work during a time interval is $\langle W\rangle=\int dt\langle\dot{W}\rangle$. The first law then reads $\frac{d}{dt}\langle E\rangle=-\langle\dot{W}\rangle+\langle\dot{Q}_{\text{XY}}\rangle$, where $\langle\dot{Q}_{\text{XY}}\rangle$ denotes the ensemble-averaged heat flow absorbed by the system, and the mean system energy is $\langle E\rangle=\sum_{x,y} E_{x,y}(\lambda_t)P(x,y)$.

(7) Entropy production: The ensemble-averaged entropy production rate is defined as $\langle\dot\sigma_{\text{XY}}\rangle=\sum_{x,x',y}w^y_{x,x'}P(x',y)\ln{\frac{w^y_{x,x'}P(x',y)}{w^y_{x',x}P(x,y)}}$. The total entropy production over a finite time interval is $\langle\sigma_{\text{XY}}\rangle=\int dt\langle \dot{\sigma}_{\text{XY}}\rangle$. At the trajectory level, the stochastic entropy production was introduced in the seminal work of U. Seifert~\cite{USEIfer2005}. It is defined as: $\sigma_{\text{XY}}=\ln\frac{P_{\text{F}}[x_{\text{F}}(t),y]}{P_{\text{B}}[x_{\text{B}}(t),y]}$, where $P_{\text{F}}$ and $P_{\text{B}}$ denote the forward and backward path probabilities, respectively.

(8) Information-to-Energy conversion efficiency: For information-driven processes in which information is converted into extractable work, the information-to-energy conversion efficiency has been widely studied both theoretically and experimentally~\cite{AR,AW,TSY2018,JTJ2013,TJJD2021,GSTTH2020}. It is defined as $\eta = (\langle W\rangle + \Delta F(\text{X}))/(-T\langle\Delta I\rangle)$, where $\langle W\rangle$ denotes the extractable work, $\Delta F(\text{X})$ is the change in the free energy of subsystem $\text{X}$, and $\langle\Delta I\rangle$ represents the change in mutual information.

%%%%%%%%%%%%%%%%%%%%%%%%%%%%%%%%%%%%%%%%%%%%%%%%%%%%%%%%%%%%%%%
\section{Example: vanishing marginal entropy production with nonzero mixed housekeeping entropy production}
\label{EXAvmep}
The purpose of this section is to provide an explicit nonequilibrium-steady-state example in which the marginal (system-only) entropy production of the controlled system vanishes, whereas the composite system has a finite housekeeping entropy production associated with system-demon correlations. In this construction, the mutual information remains unchanged, and thus the positive entropy production cannot be attributed to correlation formation or erasure. Rather, it reflects the irreversible cost of maintaining feedback-induced correlations in a nonequilibrium steady state. Therefore, this example illustrates the dual thermodynamic role of correlations: they may enter thermodynamic inequalities as resource-like correction terms, but their maintenance can also give rise to irreversible dissipation.

Consider a three-state system \(X\in\{1,2,3\}\) and a four-state demon memory $Y\in\{A_+,A_-,B_+,B_-\}$. The labels \(A\) and \(B\) encode the measurement information, while the signs \((+)\) and \((-)\) select two actual feedback protocols with opposite stationary currents. Importantly, \((+)\) and \((-)\) are both forward protocols; the \((-)\) protocol is not introduced as an arbitrary reverse dynamics in the definition of entropy production.

We first define the measurement stage. Before measurement, the system is uniformly distributed,
\[
P_0(x=1)=P_0(x=2)=P_0(x=3)=\frac{1}{3}.
\]
The measurement does not change \(X\), but prepares the demon memory according to
\[
M(y|x)=P(Y=y|X=x),
\]
with
\[
\begin{array}{c|cccc}
& A_+ & A_- & B_+ & B_-\\
\hline
x=1 & 3/8 & 3/8 & 1/8 & 1/8\\
x=2 & 1/4 & 1/4 & 1/4 & 1/4\\
x=3 & 1/8 & 1/8 & 3/8 & 3/8
\end{array}.
\]
The post-measurement joint distribution is therefore
\[
P_{\rm m}(x,y)=P_0(x)M(y|x).
\]
One obtains
\[
P_{\rm m}(A_+)=P_{\rm m}(A_-)=P_{\rm m}(B_+)=P_{\rm m}(B_-)=\frac14,
\]
and
\begin{align*}
P_{\rm m}(x|A_+)=P_{\rm m}(x|A_-)=\pi^A
= \left(\frac12,\frac13,\frac16\right),
\\
P_{\rm m}(x|B_+)=P_{\rm m}(x|B_-)=\pi^B
= \left(\frac16,\frac13,\frac12\right).
\end{align*}
Thus \(A\) and \(B\) carry information about \(X\), since $P_{\rm m}(x|A_\pm)\neq P_{\rm m}(x|B_\pm)$. At the same time, the marginal distribution of \(X\) is uniform: 
\be
\ba
P_{\rm m}(x)
= \frac12\pi_x^A+\frac12\pi_x^B
= \left(\frac13,\frac13,\frac13\right).
\ea
\ee
The corresponding mutual information is finite:
\be
\ba
I_{\rm m}(X;Y)
&= \sum_y P_{\rm m}(y) \sum_x P_{\rm m}(x|y) \ln\frac{P_{\rm m}(x|y)}{P_{\rm m}(x)}\\
&= \frac12\ln 3 - \frac23\ln 2 \simeq 0.0872 .
\ea
\ee
Thus, the measurement creates a finite system-demon correlation. In the feedback stage defined below, the post-measurement joint distribution \(P_{\rm m}(x,y)\) will be kept stationary, so the mutual information remains unchanged.

We now define the feedback stage. During feedback, the demon memory is kept fixed, and only transitions of \(X\) are allowed:
\[
(i,y)\to(j,y),\qquad i,j\in\{1,2,3\}.
\]
All transitions that change \(Y\) are forbidden. Denoting
\[
p_i^y(t)=P(X=i,Y=y,t),
\]
the full master equation is
\begin{align*}
\dot p_i^y(t)
= \sum_{j\neq i}
\left[
k_{j\to i}^{y}p_j^y(t)
-
k_{i\to j}^{y}p_i^y(t)
\right].
\end{align*}
Equivalently,
\begin{align*}
\dot p_1^y
= k_{2\to1}^y p_2^y
+ k_{3\to1}^y p_3^y
- (k_{1\to2}^y+k_{1\to3}^y)p_1^y,
\\
\dot p_2^y
= k_{1\to2}^y p_1^y
+ k_{3\to2}^y p_3^y
- (k_{2\to1}^y+k_{2\to3}^y)p_2^y,
\\
\dot p_3^y
= k_{1\to3}^y p_1^y
+ k_{2\to3}^y p_2^y
- (k_{3\to1}^y+k_{3\to2}^y)p_3^y.
\end{align*}

The transition rates are chosen as follows:
\[
\begin{array}{c|cccccc}
y & k_{1\to2} & k_{2\to1} & k_{2\to3} & k_{3\to2} & k_{3\to1} & k_{1\to3}\\
\hline
A_+ & 4 & 3 & 6 & 6 & 12 & 2\\
A_- & 2 & 6 & 3 & 12 & 6 & 4\\
B_+ & 12 & 3 & 6 & 2 & 4 & 6\\
B_- & 6 & 6 & 3 & 4 & 2 & 12
\end{array}.
\]
For each measurement class \(r=A,B\), the two feedback protocols \(r_+\) and \(r_-\) have the same stationary distribution \(\pi^r\), but opposite stationary currents. More precisely, they satisfy
\[
\pi_i^r k_{i\to j}^{r_-}
= \pi_j^r k_{j\to i}^{r_+},
\]
or equivalently,
\[
k_{i\to j}^{r_-}
= k_{j\to i}^{r_+}\frac{\pi_j^r}{\pi_i^r}.
\]
This relation means that the stationary probability current along every edge in \(r_-\) is the reverse of the corresponding current in \(r_+\).

The post-measurement distribution is stationary under the feedback dynamics. Indeed,
\[
P_{\rm ss}(x,y)=P_{\rm ss}(y)\pi_x^y,
\qquad
P_{\rm ss}(y)=\frac14,
\]
with
\[
\pi^{A_+}=\pi^{A_-}=\pi^A,
\qquad
\pi^{B_+}=\pi^{B_-}=\pi^B.
\]
For example, for \(A_+\),
\[
\pi^A=\left(\frac12,\frac13,\frac16\right),
\]
and the inflow and outflow at state \(1\) are
\begin{align*}
\pi_2^A k_{2\to1}^{A_+}
+ \pi_3^A k_{3\to1}^{A_+}
= \frac13\cdot3+\frac16\cdot12
= 3,
\\
\pi_1^A k_{1\to2}^{A_+}
+ \pi_1^A k_{1\to3}^{A_+}
= \frac12\cdot4+\frac12\cdot2
= 3.
\end{align*}
The other states and the other memory values are checked similarly.

We next show that the marginal trajectory entropy production of \(X\) vanishes. Let
\[
\Gamma_X=(x_0,t_1,x_1,\ldots,t_n,x_n)
\]
be a trajectory of \(X\) during a feedback interval \([0,\tau]\), and let \(\Gamma_X^\dagger\) be its time reversal. For a fixed memory value \(y\), the conditional path probability is
\begin{align*}
P_y[\Gamma_X]
= \pi_{x_0}^y
\prod_{m=1}^{n}
k_{x_{m-1}\to x_m}^{y}
\exp\left[
-\int_0^\tau \lambda_{x(t)}^y dt
\right],
\end{align*}
where
\[
\lambda_i^y=\sum_{j\neq i}k_{i\to j}^y
\]
is the escape rate.

For each pair \(r_+\) and \(r_-\), the construction above implies equal escape rates,
\[
\lambda_i^{r_-}=\lambda_i^{r_+}.
\]
Indeed,
\begin{align*}
\lambda_i^{r_-}
= \sum_{j\neq i}k_{i\to j}^{r_-}
= \frac{1}{\pi_i^r}
\sum_{j\neq i}
\pi_j^r k_{j\to i}^{r_+}.
\end{align*}
Since \(\pi^r\) is the stationary distribution of the \(r_+\) dynamics,
\begin{align*}
\sum_{j\neq i}
\pi_j^r k_{j\to i}^{r_+}
= \pi_i^r
\sum_{j\neq i}k_{i\to j}^{r_+}
= \pi_i^r\lambda_i^{r_+}.
\end{align*}
Hence
\[
\lambda_i^{r_-}=\lambda_i^{r_+}.
\]

Using
\[
k_{i\to j}^{r_-}
= k_{j\to i}^{r_+}\frac{\pi_j^r}{\pi_i^r},
\]
one then obtains, for any trajectory \(\Gamma_X\),
\[
P_{r_-}[\Gamma_X^\dagger]
= P_{r_+}[\Gamma_X].
\]
Explicitly,
\begin{align*}
P_{r_-}[\Gamma_X^\dagger]
= \pi_{x_n}^r
\prod_{m=1}^{n}
k_{x_m\to x_{m-1}}^{r_-}
\exp\left[
-\int_0^\tau \lambda_{x(t)}^{r_-}dt
\right].
\end{align*}
Substituting the rate relation gives
\begin{align*}
\prod_{m=1}^{n}
k_{x_m\to x_{m-1}}^{r_-}
= \prod_{m=1}^{n}
k_{x_{m-1}\to x_m}^{r_+}
\prod_{m=1}^{n}
\frac{\pi_{x_{m-1}}^r}{\pi_{x_m}^r}
= \prod_{m=1}^{n}
k_{x_{m-1}\to x_m}^{r_+}
\frac{\pi_{x_0}^r}{\pi_{x_n}^r}.
\end{align*}
Together with \(\lambda_i^{r_-}=\lambda_i^{r_+}\), this yields
\begin{align*}
P_{r_-}[\Gamma_X^\dagger]
= \pi_{x_0}^r
\prod_{m=1}^{n}
k_{x_{m-1}\to x_m}^{r_+}
\exp\left[
-\int_0^\tau \lambda_{x(t)}^{r_+}dt
\right]
= P_{r_+}[\Gamma_X].
\end{align*}
Therefore,
\[
P_{A_+}[\Gamma_X]=P_{A_-}[\Gamma_X^\dagger],
\qquad
P_{B_+}[\Gamma_X]=P_{B_-}[\Gamma_X^\dagger].
\]

The marginal path probability of \(X\) is obtained by summing over the memory variable:
\[
P_X[\Gamma_X]
= \sum_y P_{\rm ss}(y)P_y[\Gamma_X].
\]
Since \(P_{\rm ss}(y)=1/4\), we have
\begin{align*}
P_X[\Gamma_X]
= \frac14 P_{A_+}[\Gamma_X]
+ \frac14 P_{A_-}[\Gamma_X]
+ \frac14 P_{B_+}[\Gamma_X]
+ \frac14 P_{B_-}[\Gamma_X].
\end{align*}
Using the pairwise time-reversal relations, this becomes
\begin{align*}
P_X[\Gamma_X]
= \frac14 P_{A_-}[\Gamma_X^\dagger]
+ \frac14 P_{A_+}[\Gamma_X^\dagger]
+ \frac14 P_{B_-}[\Gamma_X^\dagger]
+ \frac14 P_{B_+}[\Gamma_X^\dagger],
\end{align*}
and hence
\[
P_X[\Gamma_X]=P_X[\Gamma_X^\dagger].
\]
Thus the marginal trajectory entropy production vanishes identically:
\begin{align*}
\sigma_X[\Gamma_X]
= \ln
\frac{P_X[\Gamma_X]}{P_X[\Gamma_X^\dagger]}
= 0,
\end{align*}
and therefore
\[
\langle\sigma_X\rangle=0.
\]

However, the full system-demon process is not reversible. Conditioned on a fixed memory value \(y\), each feedback protocol supports a nonzero stationary current. For example, for \(A_+\),
\[
\pi_1^A k_{1\to2}^{A_+}=2,
\qquad
\pi_2^A k_{2\to1}^{A_+}=1,
\]
and similarly
\[
\pi_2^A k_{2\to3}^{A_+}=2,
\qquad
\pi_3^A k_{3\to2}^{A_+}=1,
\]
\[
\pi_3^A k_{3\to1}^{A_+}=2,
\qquad
\pi_1^A k_{1\to3}^{A_+}=1.
\]
Therefore, the stationary current around the cycle \(1\to2\to3\to1\) is nonzero. The corresponding cycle affinity is
\begin{align*}
\mathcal A^{A_+}
= \ln
\frac{
k_{1\to2}^{A_+}
k_{2\to3}^{A_+}
k_{3\to1}^{A_+}
}{
k_{2\to1}^{A_+}
k_{3\to2}^{A_+}
k_{1\to3}^{A_+}
}
= \ln
\frac{4\cdot6\cdot12}{3\cdot6\cdot2}
= 3\ln2.
\end{align*}
Thus, the entropy production rate conditioned on \(A_+\) is
\[
\dot\Sigma^{A_+}=J^{A_+}\mathcal A^{A_+}=3\ln2>0,
\]
where $J^{A_+}=\pi_1^A k_{1\to2}^{A_+} - \pi_2^A k_{2\to1}^{A_+}$ is the stationary current along the cycle $1\to2\to3\to1$ for $A_{+}$. The same value is obtained for \(A_-\), \(B_+\), and \(B_-\). Consequently, the full entropy production rate is
\begin{align*}
\dot\Sigma_{\text{XY}}
= \sum_y P_{\rm ss}(y)\dot\Sigma^y
= 3\ln2>0.
\end{align*}
Equivalently, at the path level,
\begin{align*}
\langle\sigma_{\text{XY}}\rangle
&=
\sum_y P_{\rm ss}(y)
\sum_{\Gamma_X}
P_y[\Gamma_X]
\ln
\frac{
P_y[\Gamma_X]
}{
P_y[\Gamma_X^\dagger]
}
> 0,
\end{align*}
whereas
\begin{align*}
\langle\sigma_{\text{X}}\rangle
&=
\sum_{\Gamma_X}
P_X[\Gamma_X]
\ln
\frac{
P_X[\Gamma_X]
}{
P_X[\Gamma_X^\dagger]
}
=0.
\end{align*}

Therefore, this example demonstrates that a vanishing marginal entropy production of the controlled system does not imply thermodynamic reversibility of the full feedback process. In this nonequilibrium steady state, the irreversibility missing from the marginal description is correlation-associated: it is not reflected in a change of mutual information, but in the maintenance of stationary system-demon correlations. Hence, maintaining correlations can entail a finite housekeeping cost even when their magnitude remains unchanged.

%%%%%%%%%%%%%%%%%%%%%%%%%%%%%%%%%%%%%%%%%%%%%%%%%%%%%%%%%%%%%%%%%%%%%%%%%%%%%%%%%%%%%%%%%%%%%%%%%%%
\section{Equivalence Between the Dual-Dynamics Formulation and the Ge-Qian Decomposition}
\label{EBtDDF}

In this section, we briefly review the steady-state thermodynamic decomposition of entropy production~\cite{AL,BE,BF,BN,HaoGeHongQian2010,HaoGe2009} and show explicitly that, for Markov jump processes, the dual-dynamics formulation of entropy production decomposition~\cite{AL} is mathematically equivalent to the decomposition into free-energy dissipation and housekeeping heat introduced by Ge and Qian~\cite{HaoGeHongQian2010,HaoGe2009}.

The decomposition of heat dissipation into housekeeping and excess parts was originally introduced in steady-state thermodynamics by Oono and Paniconi~\cite{BE}. Hatano and Sasa later formulated the excess contribution at the single-trajectory level for Langevin systems and derived the corresponding integral fluctuation theorem~\cite{BF}, while Speck and Seifert subsequently established an integral fluctuation theorem for the housekeeping contribution~\cite{BN}. For Markov processes, Ge and Qian developed a general decomposition in which the total entropy production rate is written as the sum of a free-energy dissipation rate and a housekeeping heat rate, and proved the non-negativity of both terms~\cite{HaoGeHongQian2010,HaoGe2009}. This decomposition was later reformulated at the trajectory level by Esposito and coworkers in terms of dual dynamics~\cite{AL}.

We first summarize the formulation by Ge and Qian~\cite{HaoGeHongQian2010,HaoGe2009}. In their framework, the total entropy production rate $\langle\dot{\sigma}_{\mathrm{XY}}\rangle$ can be decomposed as $T\langle\dot{\sigma}_{\mathrm{XY}}\rangle=\langle f_d\rangle+\langle \dot{Q}_{\text{hk}}\rangle$, where $T$ is the temperature of the heat bath. Here $\langle f_d\rangle$ denotes the free-energy dissipation rate associated with spontaneous relaxation, while $\langle \dot{Q}_{\text{hk}}\rangle$ represents the housekeeping heat rate required to maintain nonequilibrium driving. For non-driven isothermal (closed) systems, the free-energy dissipation, which quantifies spontaneous irreversibility, coincides with the total entropy production. In contrast, for driven (open) systems, these two quantities differ, and their difference is precisely given by the housekeeping heat. For the demon-assisted system considered here, the integrals of $\langle\dot{\sigma}_{\text{XY}}\rangle$, $\langle f_d\rangle/T$, and $\langle\dot{Q}_{\text{hk}}\rangle/T$ over a time interval $[0,\tau]$ are given by~\cite{HaoGeHongQian2010,HaoGe2009}:
\be
\ba
\langle\sigma_{\text{XY}}\rangle=\int_0^{\tau} \langle\dot{\sigma}_{\text{XY}}\rangle dt=\frac{1}{2}\int_0^{\tau}\sum_y\sum_{x\neq x'}[w^{y}_{x,x'}(\lambda_t)P(x',y)-w^{y}_{x',x}(\lambda_t)P(x,y)]\ln{\frac{w^{y}_{x,x'}(\lambda_t)P(x',y)}{w^{y}_{x',x}(\lambda_t)P(x,y)}}dt,
\ea
\ee
\be
\ba
\label{tdescs10}
\int_0^{\tau} \frac{\langle f_d\rangle}{T} dt=\frac{1}{2}\int_0^{\tau}\sum_y\sum_{x\neq x'}[w^{y}_{x,x'}(\lambda_t)P(x',y)-w^{y}_{x',x}(\lambda_t)P(x,y)]\ln{\frac{P^{\text{st}}_t(x,y)P(x',y)}{P^{\text{st}}_t(x',y)P(x,y)}}dt,
\ea
\ee
\be
\ba
\label{tdhkscs10}
\int_0^{\tau} \frac{\langle\dot{Q}_{\text{hk}}\rangle}{T} dt=\frac{1}{2}\int_0^{\tau} \sum_y\sum_{x\neq x'}[w^{y}_{x,x'}(\lambda_t)P(x',y)-w^{y}_{x',x}(\lambda_t)P(x,y)]\ln{\frac{w^y_{x,x'}(\lambda_t)P^{\text{st}}_t(x',y)}{w^y_{x',x}(\lambda_t)P^{\text{st}}_t(x,y)}}dt.
\ea
\ee

We now show that these expressions are mathematically equivalent to the dual-dynamics formulation by Esposito and coworkers. In this framework, the excess and housekeeping entropy productions along a trajectory are defined as~\cite{AL}
\be
\ba
\label{exhkbds}
\sigma_{\mathrm{XY}}^{\mathrm{ex}}
=\ln \frac{P_{\mathrm{F}}[x_{\mathrm{F}}(t),y]}{\overline{P}_{\mathrm{B}}[x_{\mathrm{B}}(t),y]},
\qquad
\sigma_{\mathrm{XY}}^{\mathrm{hk}}
=\ln \frac{P_{\mathrm{F}}[x_{\mathrm{F}}(t),y]}{\overline{P}_{\mathrm{F}}[x_{\mathrm{F}}(t),y]},
\ea
\ee
where $\overline{P}$ denotes probabilities evaluated under the dual dynamics. Dual dynamics is defined by replacing the original transition rate with $\overline{w}_{x,x'}^{y}(\lambda_t)={w_{x',x}^{y}(\lambda_t)P^{\text{st}}_t(x,y)}/{P^{\text{st}}_t(x',y)}$, where $P^{\text{st}}_t$ denotes the instantaneous stationary distributions. The trajectory probabilities are written as: 
\be
\ba
P_\sysF[x_\sysF(t),y]=&P_i(x_i,y)\cdot\prod_{n=1}^{N}\{w^{y}_{x_{n},x_{n-1}}(\lambda_{t_n})\cdot \exp[\int_{t_{n-1}}^{t_n}w^{y}_{x_{n-1},x_{n-1}}(\lambda_t)dt]\}\cdot\exp[\int_{t_N}^{t_f}w^{y}_{x_N,x_N}(\lambda_{t})dt], 
\ea
\ee
\be
\ba
P_\sysB[x_\sysB(t),y]=P_f(x_f,y)\cdot\prod_{n=1}^{N}\{w^{y}_{x_{n-1},x_{n}}(\Tilde{\lambda}_{t_f-t_n})\cdot \exp[\int_{t_f-t_{n+1}}^{t_f-t_n}w^{y}_{x_{n},x_{n}}(\Tilde{\lambda}_t)dt]\}\cdot\exp[\int_{t_f-t_1}^{t_f}w^{y}_{x_0,x_0}(\Tilde{\lambda}_{t})dt]
\ea
\ee
\be
\ba
\overline{P}_\sysF[x_\sysF(t),y]=P_i(x_i,y)\cdot\prod_{n=1}^{N}\{\overline{w}^{y}_{x_{n},x_{n-1}}(\lambda_{t_n})\cdot \exp[\int_{t_{n-1}}^{t_n}\overline{w}^{y}_{x_{n-1},x_{n-1}}(\lambda_t)dt]\}\cdot\exp[\int_{t_N}^{t_f}\overline{w}^{y}_{x_N,x_N}(\lambda_{t})dt],
\ea
\ee
and 
\be
\ba
\overline{P}_\sysB[x_\sysB(t),y]=P_f(x_f,y)\cdot\prod_{n=1}^{N}\{\overline{w}^{y}_{x_{n-1},x_{n}}(\Tilde{\lambda}_{t_f-t_n})\cdot \exp[\int_{t_f-t_{n+1}}^{t_f-t_n}\overline{w}^{y}_{x_{n},x_{n}}(\Tilde{\lambda}_t)dt]\}\cdot\exp[\int_{t_f-t_1}^{t_f}\overline{w}^{y}_{x_0,x_0}(\Tilde{\lambda}_{t})dt],
\ea
\ee
where the time-reversed protocol satisfies $\Tilde{\lambda}_{t_f-t}=\lambda_t$.

Substituting these trajectory probabilities into Eq.~(\ref{exhkbds}) yields
\be
\ba
\sigma^{\text{ex}}_{\text{XY}}=\ln\frac{P_i(x_i,y)}{P_f(x_f,y)}+\sum_{n=1}^N\ln\frac{P^{\text{st}}_t(x_n,y)}{P^{st}_t(x_{n-1},y)},\qquad \sigma^{\text{hk}}_{\text{XY}}=\sum_{n=1}^N\ln\frac{w^y_{x_n,x_{n-1}}(\lambda_{t_n})P^{\text{st}}_t(x_{n-1},y)}{w^y_{x_{n-1},x_n}(\lambda_{t_n})P^{\text{st}}_t(x_n,y)}.
\ea
\ee
These single-trajectory entropy productions can be written in integral form as:
\be
\ba
\label{xzpjofscs}
\sigma^{\text{ex}}_{\text{XY}}&=\ln\frac{P_i(x_i,y)}{P_f(x_f,y)}+\sum_y\sum_{x\neq x'}\int_0^{\tau}\ln\frac{P^{\text{st}}_t(x,y)}{P^{\text{st}}_t(x',y)} dN^y_{x,x'}(t), \\ \sigma^{\text{hk}}_{\text{XY}}&=\sum_y\sum_{x\neq x'}\int_0^{\tau}\ln\frac{w^y_{x,x'}(\lambda_{t})P^{\text{st}}_t(x',y)}{w^y_{x',x}(\lambda_{t})P^{\text{st}}_t(x,y)} dN^y_{x,x'}(t).
\ea
\ee
Here, $N^y_{x,x'}(t)$ denotes the cumulative number of jumps from $x'$ to $x$ up to time $\tau$, and its stochastic differential $dN^y_{x,x'}(t)$ serves as an indicator variable (taking values 0 or 1) for whether such a jump occurs within the infinitesimal time interval [$t$, $t+dt$].

Given the probability distribution $P(x,y,t)$ of the system state, the conditional expectation of $dN^y_{x,x'}(t)$ is $E[dN^y_{x,x'}(t)|\text{state at time $t$ is }  (x',y)]=w^y_{x,x'}(\lambda_t)dt$. Consequently, the unconditional expectation is: $E[dN^y_{x,x'}(t)]=w^y_{x,x'}(\lambda_t)P(x',y)dt$. Taking the ensemble average of Eq.~(\ref{xzpjofscs}) and exchanging the order of expectation and integration yields:
\be
\ba
\label{descs10}
\langle\sigma^{\text{ex}}_{\text{XY}}\rangle=-&\int_0^{\tau} \sum_{x,y}\dot{P}(x,y)\ln P(x,y)dt+\sum_y\sum_{x\neq x'}\int_0^{\tau}\ln\frac{P^{\text{st}}_t(x,y)}{P^{\text{st}}_t(x',y)} E[dN^y_{x,x'}(t)]\\
=-&\int_0^{\tau} \sum_y\sum_{x\neq x'}[w^{y}_{x,x'}(\lambda_t)P(x',y)-w^{y}_{x',x}(\lambda_t)P(x,y)]\ln P(x,y)dt+ \\
&\sum_y\sum_{x\neq x'}\int_0^{\tau}\ln\frac{P^{\text{st}}_t(x,y)}{P^{\text{st}}_t(x',y)}w^y_{x,x'}(\lambda_t)P(x',y)dt \\ 
=-&\frac{1}{2}\int_0^{\tau} \sum_y\sum_{x\neq x'}[w^{y}_{x,x'}(\lambda_t)P(x',y)-w^{y}_{x',x}(\lambda_t)P(x,y)][\ln P(x,y)-\ln P(x',y)]dt+ \\ 
&\frac{1}{2}\sum_y\sum_{x\neq x'}\int_0^{\tau}\ln\frac{P^{\text{st}}_t(x,y)}{P^{\text{st}}_t(x',y)}[w^y_{x,x'}(\lambda_t)P(x',y)-w^y_{x',x}(\lambda_t)P(x,y)]dt\\
=\frac{1}{2}& \int_0^{\tau}\sum_y\sum_{x\neq x'}[w^y_{x,x'}(\lambda_t)P(x',y)-w^y_{x',x}(\lambda_t)P(x,y)]\ln\frac{P^{\text{st}}_t(x,y)P(x',y)}{P^{\text{st}}_t(x',y)P(x,y)} dt,
\ea
\ee
\be
\ba
\label{dhkscs10}
\langle\sigma^{\text{hk}}_{\text{XY}}\rangle=&\sum_y\sum_{x\neq x'}\int_0^{\tau}\ln\frac{w^y_{x,x'}(\lambda_{t})P^{\text{st}}_t(x',y)}{w^y_{x',x}(\lambda_{t})P^{\text{st}}_t(x,y)} E[dN^y_{x,x'}(t)]\\
=&\sum_y\sum_{x\neq x'}\int_0^{\tau}\ln\frac{w^y_{x,x'}(\lambda_{t})P^{\text{st}}_t(x',y)}{w^y_{x',x}(\lambda_{t})P^{\text{st}}_t(x,y)}w^y_{x,x'}(\lambda_t)P(x',y)dt \\
=&\frac{1}{2}\int_0^{\tau} \sum_y\sum_{x\neq x'}[w^{y}_{x,x'}(\lambda_t)P(x',y)-w^{y}_{x',x}(\lambda_t)P(x,y)]\ln{\frac{w^y_{x,x'}(\lambda_t)P^{\text{st}}_t(x',y)}{w^y_{x',x}(\lambda_t)P^{\text{st}}_t(x,y)}}dt.
\ea
\ee
These expressions reproduce the free-energy dissipation and housekeeping-heat terms obtained by Ge and Qian, namely Eqs.~(\ref{tdescs10}) and (\ref{tdhkscs10}), thereby establishing the mathematical equivalence between the dual-dynamics formulation and the steady-state thermodynamic decomposition by Ge and Qian for Markov jump processes.

%%%%%%%%%%%%%%%%%%%%%%%%%%%%%%%%%%%%%%%%%%%%%%%%%%%%%%%%%

\section{Violation of the Integral Fluctuation Theorems}
\label{section1}

First, we review the result of Ref.~\cite{AU}, which demonstrates that the relation $\langle e^{-\sigma+\Delta I}\rangle=1$ can be violated when some initial states in the forward process have zero probability. Specifically,
\be
\ba
\label{seq:1}
\langle\exp[-\sigma+\Delta I]\rangle&=\sum_{x_{\text{F}}(t),y}P_{\text{F}}[x_{\text{F}}(t),y]\times\frac{P_{\text{B}}[x_{\text{B}}(t),y]}{P_{\text{F}}[x_{\text{F}}(t),y]}\\
&=\sum_{(a,b)\in\mathcal{S}}\sum_{x^a_{\text{{F}}}(t),y^b}P_{\text{F}}[x^a_{\text{F}}(t),y^b]\times\frac{P_{\text{B}}[x^a_{\text{B}}(t),y^b]}{P_{\text{F}}[x^a_{\text{F}}(t),y^b]}\\
&=\sum_{(a,b)\in\mathcal{S}}\sum_{x^a_{\text{{B}}}(t),y^b}{P_{\text{B}}[x^a_{\text{B}}(t),y^b]},
\ea
\ee
which is not necessarily unity. Here, $\mathcal{S}$ denotes all the initial states with nonzero probability in the forward process, and events outside $(a,b)\in\mathcal{S}$ cannot occur in the forward process. We denote by $x_{\text{F}}^a(t)$ the forward trajectory starting from $x=a$, by $y^b$ the trajectory of $y=b$, and by $x_{\text{B}}^a(t)$ the backward trajectory ending at $x=a$. Since trajectories ending at states $(a,b)\notin\mathcal{S}$ in the backward process may occur with nonzero probability, the integral fluctuation theorem can be violated.

Then, we proceed to prove our results: the integral fluctuation theorems $\langle e^{-\sigma_{\text{X}}^{\text{ex}}}\rangle=1$ and $\langle e^{-\sigma_{\text{I}}^{\text{ex}}}\rangle=1$ can be violated when certain initial states in the forward process have zero probability.  The violation of $\langle e^{-\sigma_{\text{X}}^{\text{ex}}}\rangle=1$ arises because
\be
\ba
\label{seq:2}
\langle\exp[-\sigma_{\text{X}}^{\text{ex}}]\rangle&=\sum_{x_{\text{F}}(t),y}P_{\text{F}}[x_{\text{F}}(t),y]\times\frac{\overline{P}_{\text{B}}[x_{\text{B}}(t)]}{P_{\text{F}}[x_{\text{F}}(t)]}\\
&=\sum_{(a,b)\in\mathcal{S}}\sum_{x^a_{\text{{F}}}(t),y^b}P_{\text{F}}[x^a_{\text{F}}(t),y^b]\times\frac{\overline{P}_{\text{B}}[x^a_{\text{B}}(t)]}{P_{\text{F}}[x^a_{\text{F}}(t)]}\\
&=\sum_{a\in\mathcal{S}^a}\sum_{b\in\mathcal{S}^{b(a)}}\sum_{x^a_{\text{{F}}}(t),y^b}P_{\text{F}}[x^a_{\text{F}}(t),y^b]\times\frac{\overline{P}_{\text{B}}[x^a_{\text{B}}(t)]}{P_{\text{F}}[x^a_{\text{F}}(t)]}\\
&=\sum_{a\in\mathcal{S}^a}\sum_{x^a_{\text{{F}}}(t)}\bigg\{\sum_{b\in\mathcal{S}^{b(a)}}\sum_{y^b}P_{\text{F}}[x^a_{\text{F}}(t),y^b]\bigg\}\times\frac{\overline{P}_{\text{B}}[x^a_{\text{B}}(t)]}{P_{\text{F}}[x^a_{\text{F}}(t)]}\\
&=\sum_{a\in\mathcal{S}^a}\sum_{x^a_{\text{{F}}}(t)}P_{\text{F}}[x^a_{\text{F}}(t)]\times\frac{\overline{P}_{\text{B}}[x^a_{\text{B}}(t)]}{P_{\text{F}}[x^a_{\text{F}}(t)]}\\
&=\sum_{a\in\mathcal{S}^a}\sum_{x^a_{\text{{B}}}(t)}\overline{P}_{\text{B}}[x^a_{\text{B}}(t)],
\ea
\ee
which is not necessarily unity. Here, $\mathcal{S}^a$ denotes all possible $a$ values in $\mathcal{S}$, and $\mathcal{S}^{b(a)}$ all possible $b$ values corresponding to a fixed $a$ in $\mathcal{S}$. The relation
$\sum_{b\in\mathcal{S}^{b(a)}}\sum_{y^b} P_{\text{F}}[x_{\text{F}}^a(t),y^b]=P_{\text{F}}[x_{\text{F}}^a(t)]$
holds because $P_{\text{F}}[x_{\text{F}}^a(t),y^b]=0$ whenever $b\notin\mathcal{S}^{b(a)}$. Importantly, $\mathcal{S}^{b(a)}$ is not necessarily identical to $\mathcal{S}^b$, where $\mathcal{S}^b$ includes all possible $b$ values in $\mathcal{S}$. Since trajectories ending at states $a\notin\mathcal{S}^a$ in the backward process may occur with nonzero probability due to the master equation evolution, the integral fluctuation theorem can be violated.

Similarly, the violation of $\langle e^{-\sigma_{\text{I}}^{\text{ex}}}\rangle=1$ occurs because
\be
\ba
\label{seq:3}
\langle\exp[-\sigma_{\text{I}}^{\text{ex}}]\rangle&=\sum_{x_{\text{F}}(t),y}P_{\text{F}}[x_{\text{F}}(t),y]\times\frac{\overline{P}_{\text{B}}[x_{\text{B}}(t),y]P_{\text{F}}[x_{\text{F}}(t)]}{P_{\text{F}}[x_{\text{F}}(t),y]\overline{P}_{\text{B}}[x_{\text{B}}(t)]}\\
&=\sum_{a\in\mathcal{S}^a}\sum_{b\in\mathcal{S}^{b(a)}}\sum_{x^a_{\text{{F}}}(t),y^b}P_{\text{F}}[x^a_{\text{F}}(t),y^b]\times\frac{\overline{P}_{\text{B}}[x^a_{\text{B}}(t),y^b]P_{\text{F}}[x^a_{\text{F}}(t)]}{P_{\text{F}}[x^a_{\text{F}}(t),y^b]\overline{P}_{\text{B}}[x^a_{\text{B}}(t)]}\\
&=\sum_{a\in\mathcal{S}^a}\sum_{b\in\mathcal{S}^{b(a)}}\sum_{x^a_{\text{{F}}}(t),y^b}\frac{\overline{P}_{\text{B}}[x^a_{\text{B}}(t),y^b]P_{\text{F}}[x^a_{\text{F}}(t)]}{\overline{P}_{\text{B}}[x^a_{\text{B}}(t)]}\\
&=\sum_{a\in\mathcal{S}^a}\sum_{x^a_{\text{{F}}}(t)}\bigg\{\sum_{b\in\mathcal{S}^{b(a)}}\sum_{y^b}\overline{P}_{\text{B}}[x^a_{\text{B}}(t),y^b]\bigg\}\frac{P_{\text{F}}[x^a_{\text{F}}(t)]}{\overline{P}_{\text{B}}[x^a_{\text{B}}(t)]},
\ea
\ee
where $\overline{P}_{\text{B}}[x^a_{\text{B}}(t)]=\sum_{b\in\mathcal{S}^{b}}\sum_{y^{b}}\overline{P}_{\text{B}}[x^a_{\text{B}}(t),y^b]$. Since system $\text{Y}$ does not evolve in time, the sum of $b\in\mathcal{S}^{b}$ actually includes all the possible states of system $\text{Y}$. $\sum_{b\in\mathcal{S}^{b}}\sum_{y^b}\overline{P}_{\text{B}}[x^a_{\text{B}}(t),y^b]$ is not necessarily equal to $\sum_{b\in\mathcal{S}^{b(a)}}\sum_{y^b}\overline{P}_{\text{B}}[x^a_{\text{B}}(t),y^b]$ due to the evolution of system $\text{X}$, in contrast to the forward process. Since $\sum_{a\in\mathcal{S}^a}\sum_{x^a_{\text{{F}}}(t)}P_{\text{F}}[x^a_{\text{F}}(t)]=1$, Eq.~(\ref{seq:3}) is not necessarily equal to 1 but is always less than or equal to 1.

\begin{figure}[t]
\includegraphics[width=8cm]{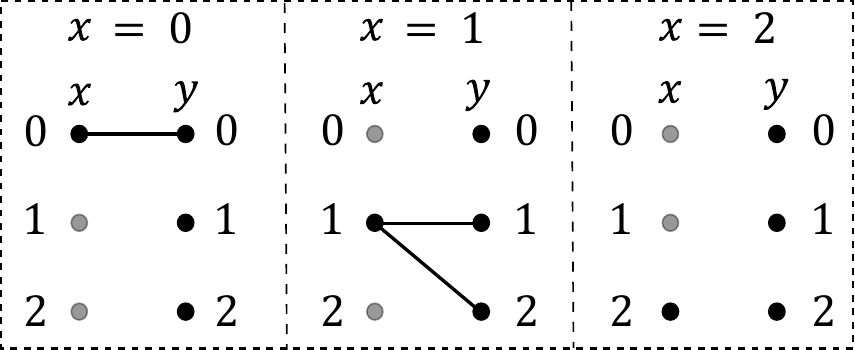}
\caption{An example where systems $\text{X}$ and $\text{Y}$ each have three states $0$, $1$, $2$, where the lines indicate initial states $(x,y)$ with nonzero probability in the forward process.}
\label{Fig110}
\end{figure}

To illustrate the violation of the integral fluctuation theorem, we consider a specific example shown in Fig.\ref{Fig110}. Here, $\mathcal{S}^a=\{0,1\}$, $\mathcal{S}^{b}=\{0,1,2\}$, $\mathcal{S}^{b(a=0)}=\{0\}$, and $\mathcal{S}^{b(a=1)}=\{1,2\}$. The violation of Eq.~(\ref{seq:2}) arises because the corresponding time-reversed trajectories of the forward trajectory can only end in $a\in\{0,1\}$, whereas trajectories ending at $a=2$ in the backward process still have nonzero probability due to the master equation evolution. Furthermore, the violation of the integral fluctuation theorem in Eq.~(\ref{seq:3}) is because $\mathcal{S}^{b(a=0)}$ and $\mathcal{S}^{b(a=1)}$ are not equal to $\mathcal{S}^{b}$. Finally, we specify the conditions under which both Eq.(\ref{seq:2}) and Eq.(\ref{seq:3}) equal unity. Eq.~(\ref{seq:2}) is unity when $\mathcal{S}^{a}$ includes all the states of system $\text{X}$. Eq.~(\ref{seq:3}) is unity when $\mathcal{S}^{b(a)}=\mathcal{S}^{b}$ for all $a$. Because $y$ does not change over the evolution, $\mathcal{S}^{b}$ includes all the states of system $\text{Y}$. When both Eq.(\ref{seq:2}) and Eq.(\ref{seq:3}) are satisfied, the probabilities of all the initial states are nonzero.

%%%%%%%%%%%%%%%%%%%%%%%%%
%%%%%%%%%%%%%%%%%%%%%%%%

Although the integral fluctuation theorems may be violated, both $\langle\sigma_{\text{{X}}}^{{\text{ex}}}\rangle$ and $\langle\sigma_{\text{{I}}}^{\text{{ex}}}\rangle$ remain nonnegative. The nonnegativity of $\langle\sigma_{\text{X}}^{\text{ex}}\rangle$ follows from the Kullback-Leibler divergence, as
\be
\ba
\langle\sigma_{\text{X}}^{\text{{ex}}}\rangle&=\sum_{x_{\text{{F}}}(t),y}P_{\text{F}}[x_{\text{F}}(t),y]\times\ln\frac{P_{\text{F}}[x_{\text{F}}(t)]}{\overline{P}_{\text{B}}[x_{\text{B}}(t)]}\\
&=\sum_{a\in\mathcal{S}^a}\sum_{b\in\mathcal{S}^{b(a)}}\sum_{x^a_{\text{{F}}}(t),y^b}P_{\text{F}}[x_{\text{F}}^a(t),y^b]\times\ln\frac{P_{\text{F}}[x^a_{\text{F}}(t)]}{\overline{P}_{\text{B}}[x^a_{\text{B}}(t)]}\\
&=\sum_{a\in\mathcal{S}^a}\sum_{x^a_{\text{{F}}}(t)}P_{\text{F}}[x_{\text{F}}^a(t)]\times\ln\frac{P_{\text{F}}[x^a_{\text{F}}(t)]}{\overline{P}_{\text{B}}[x^a_{\text{B}}(t)]}\geq 0.
\ea
\ee
The nonnegativity of $\langle\sigma_{\text{I}}^{\text{ex}}\rangle$ is guaranteed by the log-sum inequality, since
\be
\ba
\langle\sigma_{\text{{XY}}}^{\text{{ex}}}\rangle=&\sum_{x_{\text{F}}(t),y}P_{\text{F}}[x_{\text{F}}(t),y]\times\ln\frac{P_{\text{F}}[x_{\text{F}}(t),y]}{\overline{P}_{\text{B}}[x_{\text{B}}(t),y]}\\
=&\sum_{a\in\mathcal{S}^a}\sum_{b\in\mathcal{S}^{b(a)}}\sum_{x^a_{\text{{F}}}(t),y^b}P_{\text{F}}[x^a_{\text{F}}(t),y^b]\times\ln\frac{P_{\text{F}}[x^a_{\text{F}}(t),y^b]}{\overline{P}_{\text{B}}[x^a_{\text{B}}(t),y^b]}\\
\geq&\sum_{a\in\mathcal{S}^a}\sum_{x^a_{\text{{F}}}(t)}\bigg\{\sum_{b\in\mathcal{S}^{b(a)}}\sum_{y^b}P_{\text{F}}[x^a_{\text{F}}(t),y^b]\bigg\}\times\ln\frac{\sum_{b\in\mathcal{S}^{b(a)}}\sum_{y^b}P_{\text{F}}[x^a_{\text{F}}(t),y^b]}{\sum_{b\in\mathcal{S}^{b(a)}}\sum_{y^b}\overline{P}_{\text{B}}[x^a_{\text{B}}(t),y^b]}\\
\geq&\sum_{a\in\mathcal{S}^a}\sum_{x^a_{\text{{F}}}(t)}\bigg\{\sum_{b\in\mathcal{S}^{b(a)}}\sum_{y^b}P_{\text{F}}[x^a_{\text{F}}(t),y^b]\bigg\}\times\ln\frac{\sum_{b\in\mathcal{S}^{b(a)}}\sum_{y^b}P_{\text{F}}[x^a_{\text{F}}(t),y^b]}{\sum_{b\in\mathcal{S}^{b}}\sum_{y^b}\overline{P}_{\text{B}}[x^a_{\text{B}}(t),y^b]}\\
=&\sum_{a\in\mathcal{S}^a}\sum_{x^a_{\text{{F}}}(t)}\bigg\{\sum_{b\in\mathcal{S}^{b(a)}}\sum_{y^b}P_{\text{F}}[x^a_{\text{F}}(t),y^b]\bigg\}\times\ln\frac{P_{\text{F}}[x^a_{\text{F}}(t)]}{\overline{P}_{\text{B}}[x^a_{\text{B}}(t)]}\\
=&\sum_{x_{\text{{F}}}(t),y}P_{\text{F}}[x_{\text{F}}(t),y]\times\ln\frac{P_{\text{F}}[x_{\text{F}}(t)]}{\overline{P}_{\text{B}}[x_{\text{B}}(t)]}=\langle\sigma_{\text{{X}}}^{\text{{ex}}}\rangle,
\ea
\ee
where the first inequality comes from the log-sum inequality and the second from the monotonicity of the logarithm. Consequently,
\be
\ba
\langle\sigma_{\text{I}}^{\text{ex}}\rangle&=\langle\sigma_{\text{{XY}}}^{\text{{ex}}}\rangle-\langle\sigma_{\text{{X}}}^{\text{{ex}}}\rangle\\
&=\sum_{x_{\text{F}}(t),y}P_{\text{F}}[x_{\text{F}}(t),y]\times\ln\frac{P_{\text{F}}[x_{\text{F}}(t),y]}{\overline{P}_{\text{B}}[x_{\text{B}}(t),y]}-\sum_{x_{\text{{F}}}(t),y}P_{\text{F}}[x_{\text{F}}(t),y]\times\ln\frac{P_{\text{F}}[x_{\text{F}}(t)]}{\overline{P}_{\text{B}}[x_{\text{B}}(t)]}\geq 0.
\ea
\ee

\begin{figure}[t]
\includegraphics[width=12cm]{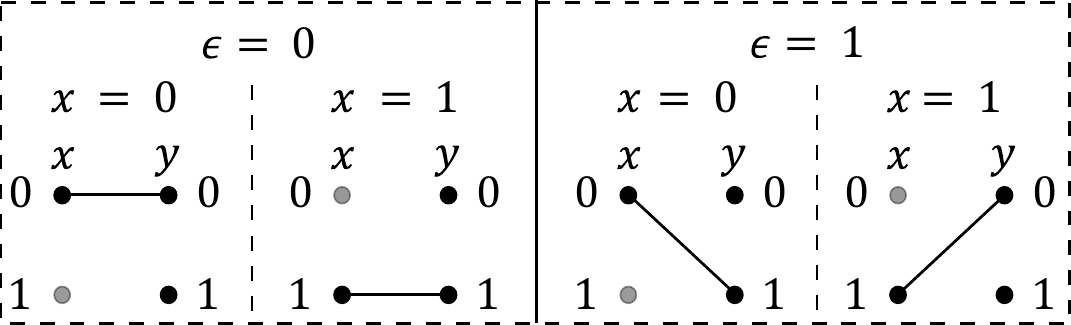}
\caption{Initial states in the feedback process after perfect ($\epsilon=0$) and fully erroneous ($\epsilon=1$) measurements, where the lines indicate initial states with nonzero probability.}
\label{Fig111}
\end{figure}

Finally, we illustrate the example from the main text for both perfect and completely erroneous measurements, with the corresponding initial states of the feedback process shown in Fig.~\ref{Fig111}. For $\epsilon=0$, $\mathcal{S}^a=\{0,1\}$, $\mathcal{S}^b=\{0,1\}$, $\mathcal{S}^{b(a=0)}=\{0\}$, and $\mathcal{S}^{b(a=1)}=\{1\}$. For $\epsilon=1$, $\mathcal{S}^a=\{0,1\}$, $\mathcal{S}^b=\{0,1\}$, $\mathcal{S}^{b(a=0)}=\{1\}$, and $\mathcal{S}^{b(a=1)}=\{0\}$. In both cases, the integral fluctuation theorem $\langle e^{-\sigma_{\text{X}}^{\text{ex}}}\rangle=1$ holds since $\mathcal{S}^{a}$ includes all the states of system $\text{X}$, whereas $\langle e^{-\sigma_{\text{I}}^{\text{ex}}}\rangle=1$ is violated since $\mathcal{S}^{b(a=0)}$ and $\mathcal{S}^{b(a=1)}$ differ from $\mathcal{S}^{b}$, which coincides with the figures in the main text.

%%%%%%%%%%%%%%%%%%%%%%%%%
%%%%%%%%%%%%%%%%%%%%%%%%

%%%%%%%%%%%%%%%%%%%%%%%%%%%%%%%%%%%%%%%%%%%%%%%%%%%%%%%%%
%%%%%%%%%%%%%%%%%%%%%%%%%%%%%%%%%%%%%%%%%%%%%%%%%%%%%%%%%

\section{Details of the model in the main text}
\label{section2}
\begin{figure*}[t]
\includegraphics[width=0.99\textwidth]{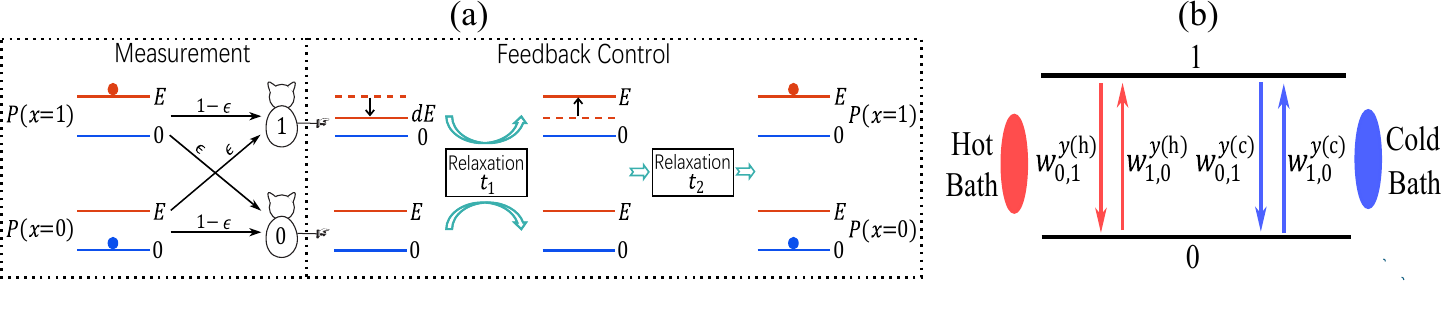}
\caption{(a) Measurement and feedback scheme. Initially, $\text{X}$ and $\text{Y}$ are uncorrelated. The demon $\text{Y}$ measures the state of $\text{X}$ with error probability $P(y\neq x|x)=\epsilon$, after which feedback control is applied according to the measurement outcome. (b) During the feedback process, the controlled system has two states and is in heat contact with hot and cold baths.}
\label{Fig112}
\end{figure*}

In this section, we provide the details of our model in the main text, including the setting of the measurement and feedback control (see Fig.~\ref{Fig112}(a)), the generation of stochastic trajectories using the Gillespie algorithm, the computation of various entropy production, and some supplementary numerical results. 

\subsection{Measurement process}

The measurement operation is the process of establishing the correlation between the system $\text{X}$ and the demon $\text{Y}$. During the measurement process, the demon $\text{Y}$ measures the state of the system $\text{X}$, while the state of $\text{X}$ does not change. As is standard in information thermodynamics, the demon is initialized in an unbiased state to reflect the absence of prior knowledge, i.e., $P_i^{\text{M}}(y=0)=0.5$ and $P_i^{\text{M}}(y=1)=0.5$. Additionally, the initial probabilities of the system $\text{X}$ are set as $P_i^{\text{M}}(x=0)=0.6$ and $P_i^{\text{M}}(x=1)=0.4$. The systems $\text{X}$ and $\text{Y}$ are not correlated at the initial time, thus the initial joint probabilities $P_i^{\text{M}}(x,y)$ are given by: 
\be
\ba
\label{eq:inipro}
\begin{bmatrix}
     
    P_i^{\text{M}}(0,0)& P_i^{\text{M}}(1,0)&P_i^{\text{M}}(0,1)&
    P_i^{\text{M}}(1,1)
    \end{bmatrix}^{\text{T}}
    =\begin{bmatrix}
     
    0.3&  0.2&0.3&0.2
    \end{bmatrix}^{\text{T}},
\ea
\ee
where $\text{T}$ is the transpose of the matrix.

The measurement process is modeled by a one-step Markov chain, expressed as $P_{{f}}^{\text{M}}(x,y)=\sum_{y'}R^x_{y,y'}P_{i}^{\text{M}}(x,y')$. Specifically, the post-measurement probabilities $P_f^{\text{M}}(x,y)$ are given by:
\be
\ba
\begin{bmatrix}
P_f^{\text{M}}(0,0)&P_f^{\text{M}}(1,0)&P_f^{\text{M}}(0,1)&P_f^{\text{M}}(1,1)
\end{bmatrix}^{\text{T}}
&=R\times\begin{bmatrix}
     
    P_i^{\text{M}}(0,0)& P_i^{\text{M}}(1,0)&P_i^{\text{M}}(0,1)&
    P_i^{\text{M}}(1,1)
    \end{bmatrix}^{\text{T}}\\
&=\begin{bmatrix}
1-\epsilon&0&1-\epsilon&0\\
0&\epsilon&0&\epsilon\\
\epsilon&0&\epsilon&0\\
0&1-\epsilon&0&1-\epsilon
\end{bmatrix}
\begin{bmatrix}
   0.3\\
   0.2\\
   0.3\\
   0.2
\end{bmatrix}\\
&=\begin{bmatrix}
0.6(1-\epsilon)&0.4\epsilon&0.6\epsilon&0.4(1-\epsilon)
\end{bmatrix}^{\text{T}}.
\ea
\ee
Here, $\epsilon=P_f^{\text{M}}(y\ne k|x=k)=P_f^{\text{M}}(x=k,y\neq k)/P_f^{\text{M}}(x=k)$ denotes the measurement error probability, with $k=0,1$. During the measurement, the probabilities of the measured system $\text{X}$ remain unchanged: $P_f^{\text{M}}(x=0)=P_i^{\text{M}}(x=0)=0.6$ and $P_f^{\text{M}}(x=1)=P_i^{\text{M}}(x=1)=0.4$, indicating that the measurement does not change the nature of the measured system. Consequently, the entropy change of $\text{X}$ during measurement, $\Delta S({\text{X}})=-\sum_x P_f^{\text{M}}(x)\ln P_f^{\text{M}}(x)-[-\sum_x P_i^{\text{M}}(x)\ln P_i^{\text{M}}(x)]$, and the energy change, $\Delta E=[P_f^{\text{M}}(x=1)-P_i^{\text{M}}(x=1)]\times E$, both vanish.

%%%%%%%%%%%%%%%%%%%%%%%%%
%%%%%%%%%%%%%%%%%%%%%%% 

\subsection{Feedback Process}
After the measurement, a feedback control is applied according to the measurement outcome $y$. For $y=1$, the energy of system $\text{X}$ in state $x=1$ is instantaneously shifted from $E$ to $dE$, followed by relaxation over a time interval $t_1$. Subsequently, the energy returns instantaneously from $dE$ to $E$, and the system relaxes for another interval $t_2$ to reach the steady state. For $y=0$, the energy level remains unchanged, and the system relaxes for a total time $t_1+t_2$ to reach the same steady state. During the feedback process, the demon state $\text{y}$ remains fixed, and the final probability distributions $P(x)$  coincide with the initial distributions of the measurement process, as numerically verified in Sec.~\ref{SSNR}.

When $y=1$, the feedback process consists of two relaxation stages with different transition rates, we treat them as a single relaxation process in the simulation, where the rates are time-dependent and implemented via a Heaviside step function. The time evolution of the joint probability distribution $P(x,y)$ is governed by a master equation, expressed as
\be
\ba
d_{t}P(x,y)=\sum_{x'}[w^{y}_{x,x'}(\lambda_t)P(x',y)-w^{y}_{x',x}(\lambda_t)P(x,y)].
\ea
\ee
where $w^{y}_{x,x'}(\lambda_t)$ is the transition rate from $(x',y)$ to $(x,y)$ at time $t$. Furthermore, both $\sysX$ and $\sysY$ have two states, and we denote them as 0 and 1. 

Since the system is in heat contact with the hot and cold baths, there are two mechanisms for the transition, we denote them as $w^{y(h)}_{x,x'}$ and $w^{y(c)}_{x,x'}$(see Fig.~\ref{Fig112}(b)), and the total transition rate is expressed as $w^{y}_{x,x'}(\lambda_t)=\sum_{v=c,h}w^{y(v)}_{x,x'}(\lambda_t)$. We assume the temperatures of the hot and cold baths as $T_{\text{h}}$ and $T_{\text{c}}$, with inverse temperature $\beta_{\text{h}}$ and $\beta_{\text{c}}$. The transition rates satisfy the local detailed balance conditions. In the first relaxation process with relaxation time $t_1$, the transition rates obey $w^{0(h)}_{1,0}/w^{0(h)}_{0,1}=\exp[-\beta_hE]$, $w^{1(h)}_{1,0}/w^{1(h)}_{0,1}=\exp[-\beta_hdE]$, $w^{0(c)}_{1,0}/w^{0(c)}_{0,1}=\exp[-\beta_cE]$, $w^{1(c)}_{1,0}/w^{1(c)}_{0,1}=\exp[-\beta_cdE]$. In the second relaxation process with relaxation time $t_2$, they satisfy $w^{0(h)}_{1,0}/w^{0(h)}_{0,1}=\exp[-\beta_hE]$, $w^{1(h)}_{1,0}/w^{1(h)}_{0,1}=\exp[-\beta_hE]$, $w^{0(c)}_{1,0}/w^{0(c)}_{0,1}=\exp[-\beta_cE]$, $w^{1(c)}_{1,0}/w^{1(c)}_{0,1}=\exp[-\beta_cE]$. In our simulation, we set $w^{0(h)}_{0,1}=2$, $w^{0(c)}_{0,1}=1$,$w^{1(h)}_{0,1}=4$, $w^{1(c)}_{0,1}=2$, $E=1$, $t_1=t_2=1$, $T_{\text{h}}=3$, and $T_{\text{c}}=1.76$.

\subsection{Generation of stochastic trajectories}
Here, we employ the Gillespie algorithm to generate stochastic trajectories~\cite{BBAA}, which first samples the waiting time in the current state and then selects the mechanism through which the subsequent transition occurs.

We assume that the composite system stays in the state $(x_0,y_0)$ at the initial time $t_i=t_0$ and makes its first transition at time $t_1$. The waiting time $t_1$ is a random variable with probability density $P(t_1)=-w^{y_0}_{x_0,x_0}(t_1)\exp\big[\int_{t_0}^{t_1}w^{y_0}_{x_0,x_0}(t')dt'\big]$. Here, the exponential term is the probability of staying in the state $(x_0,y_0)$ over the time interval from $t_0$ to $t_1$, while the prefactor $-w^{y_0}_{x_0,x_0}(t_1)$ gives the instantaneous transition rate at time $t_1$. $P(t_1)$ is normalized because 
\be
\ba
\int_{t_0}^{\infty}P(t_1)dt_1&=\int_{t_0}^{\infty}\big\{-w^{y_0}_{x_0,x_0}(t_1)\exp\big[\int_{t_0}^{t_1}w^{y_0}_{x_0,x_0}(t')dt'\big]\big\}dt_1\\
&=\big\{-\exp\big[\int_{t_0}^{t_1}w^{y_0}_{x_0,x_0}(t')dt'\big]\big\}\big|_{t_1=t_0}^{t_1=\infty}\\
&=1, 
\ea
\ee
where $w^{y_0}_{x_0,x_0}(t')=-\sum_{x\neq x_0}w^{y_0}_{x,x_0}(t')$ is always negative due to the probability conservation. The cumulative distribution function of the waiting-time variable $t_1$, evaluated at a fixed time $a$ ($\geq t_0$), is given by 
\be
\ba
\text{Pr}\{t_1\leq a\}&=\int_{t_0}^{a}P(t_1)dt_1\\
&=\big\{-\exp\big[\int_{t_0}^{t_1}w^{y_0}_{x_0,x_0}(t')dt'\big]\big\}\big|_{t_1=t_0}^{t_1=a}\\
&=1-\exp\big[\int_{t_0}^{a}w^{y_0}_{x_0,x_0}(t')dt'\big].
\ea
\ee
Furthermore, the survival function (or complementary cumulative distribution function) of the random variable $t_1$ at time $a$ is written as:
\be
\ba
\text{Pr}\{t_1>a\}=1-\text{Pr}\{t_1\leq a\}=\exp\big[\int_{t_0}^{a}w^{y_0}_{x_0,x_0}(t')dt'\big].
\ea
\ee

Then, we introduce a random number $r_1=\exp[\int_{t_0}^{t_1}w^{y_0}_{x_0,x_0}(t')dt']$ and a constant $b=\exp[\int_{t_0}^{a}w^{y_0}_{x_0,x_0}(t')dt']$, where $0\leq b\leq 1$ because $w^{y_0}_{x_0,x_0}(t')$ is always negative. Note that $r_1$ decreases monotonically with $t_1$, the cumulative distribution function and the survival function of the random variable $r_1$, evaluated at the point $b$, can be written as $\text{Pr}\{r_1<b\}=\text{Pr}\{t_1>a\}=b$ and $\text{Pr}\{r_1\geq b\}=\text{Pr}\{t_1\leq a\}=1-b$. This indicates that $r_1$ satisfies a uniform distribution. Thus, to determine the waiting time $t_1$, we can generate a random number $r_1$ that follows a uniform distribution between $0$ and $1$, and the variable $t_1$ can be obtained by solving the equation $r_1=\exp[\int_{t_0}^{t_1}w^{y_0}_{x_0,x_0}(t')dt']$. 

At the jump time $t_1$, the system transitions from state $(x_0,y_0)$ to state $(x_1, y_0)$. Since $\text{X}$ has only two states, $x_1$ is deterministic. The stochasticity arises from the choice of transition mechanism $v$ because the system is in contact with hot and cold baths. Let the two different mechanisms be denoted as $c$ and $h$, and the following procedure can be used to determine the mechanism. The discrete variable $v$ follows the probability mass function $P(v)=-{w_{x_1,x_0}^{y_0(v)}(t_1)}/\sum_{v'=c,h} {w_{x_1,x_0}^{y_0(v')}(t_1)}$. We generate a random number $r_2$ that follows a uniform distribution between 0 and 1. If $r_2$ satisfies $r_2*[\sum_{v'=c,h} {w_{x_1,x_0}^{y_0(v')}(t_1)}]\leq {w_{x_1,x_0}^{y_0(c)}(t_1)}$, the mechanism is chosen as $v=c$; otherwise, the mechanism is $v=h$. By repeating this procedure, we can simulate each waiting time and each transition mechanism, thereby obtaining the entire stochastic trajectory.

\subsection{Calculation of various types of entropy production}
Once the stochastic trajectories are generated, the different types of entropy production can be evaluated, with explicit expressions given below.

\begin{figure}[t]
\includegraphics[width=14cm,height=6cm]{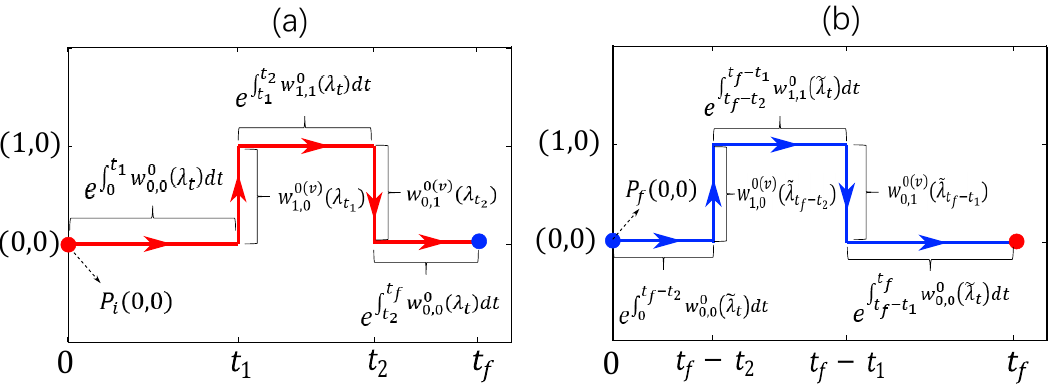}
\caption{The red line in the left panel represents the forward trajectory, while the blue line in the right panel denotes the backward trajectory. The probabilities of these trajectories are given by the successive product of the initial probability at $t=0$, the staying probabilities expressed in exponential form, and the transition rates $w^y_{x',x}$.}
\label{Fig115}
\end{figure}

The total entropy production for each trajectory can be calculated as~\cite{USEIfer2005} 
\be
\ba
\sigma_{\sysXY}=\ln\frac{P_\sysF[x_\sysF(t),y_0]}{P_\sysB[x_\sysB(t),y_0]},
\ea
\ee
where $P_\sysF[x_\sysF(t),y_0]$ and $P_\sysB[x_\sysB(t),y_0]$ are defined as follows:
\be
\ba
\label{eq:31}
P_\sysF[x_\sysF(t),y_0]=P_i(x_i,y_0)\cdot\prod_{n=1}^{N}\{w^{y_0(v_n)}_{x_{n},x_{n-1}}(\lambda_{t_n})\cdot \exp[\int_{t_{n-1}}^{t_n}w^{y_0}_{x_{n-1},x_{n-1}}(\lambda_t)dt]\}\cdot\exp[\int_{t_N}^{t_f}w^{y_0}_{x_N,x_N}(\lambda_{t})dt],
\ea
\ee
\be
\ba
\label{eq:32}
P_\sysB[x_\sysB(t),y_0]=P_f(x_f,y_0)\cdot\prod_{n=1}^{N}\{w^{y_0(v_n)}_{x_{n-1},x_{n}}(\Tilde{\lambda}_{t_f-t_n})\cdot \exp[\int_{t_f-t_{n+1}}^{t_f-t_n}w^{y_0}_{x_{n},x_{n}}(\Tilde{\lambda}_t)dt]\}\cdot\exp[\int_{t_f-t_1}^{t_f}w^{y_0}_{x_0,x_0}(\Tilde{\lambda}_{t})dt].
\ea
\ee
Here, $w^y_{x,x}(\lambda_t)=-\sum_{x'\neq x,v}w^{y(v)}_{x',x}(\lambda_t)$. We assume that there are $N$ jumps, each occurring at time $t_n$, where $n=1,2,3,..., N$. Additionally, we assume that the initial and final times of the forward trajectory are $t_i$=$t_0$ and $t_f=t_{N+1}$. To illustrate the probabilities of the trajectories, Fig.~\ref{Fig115} shows the forward and backward trajectories for the case $N=2$.

%%%%%%%%%%%%%%%%%%%%%%%%%
%%%%%%%%%%%%%%%%%%%%%%%%

On the other hand, we can calculate the dual transition rate $\overline{w}_{x,x'}^{y_0(v)}(\lambda_t)$ using $\overline{w}_{x,x'}^{y_0(v)}(\lambda_t)={w_{x',x}^{y_0(v)}(\lambda_t)P^{\sysst}_{t}(x,y_0)}/{P^{\sysst}_{t}(x',y_0)}$~\cite{AL}, where the instantaneous stationary probability $P^{\sysst}_{t}(x,y_0)$ is determined by $\sum_{x'}[w^{y}_{x,x'}(\lambda_t)P^{\sysst}_{t}(x',y)-w^{y}_{x',x}(\lambda_t)P^{\sysst}_{t}(x,y)]=0$, with the transition rate frozen at time $t$. The excess and housekeeping entropy production can then be calculated as~\cite{AL}:
\be
\ba
\sigma_{\sysXY}^{\sysex}=\ln\frac{P_{\sysF}[x_{\sysF}(t),y_0]}{\overline{P}_{\sysB}[{x}_{\sysB}(t),y_0]},\qquad
\sigma_{\sysXY}^{\syshk}=\ln\frac{P_{\sysF}[x_{\sysF}(t),y_0]}{\overline{P}_{\sysF}[{x}_{\sysF}(t),y_0]},
\ea
\ee
where $\overline{P}_{\sysF}[{x}_{\sysF}(t),y_0]$ and $\overline{P}_{\sysB}[{x}_{\sysB}(t),y_0]$ are given by
\be
\ba
\label{eq:34}
\overline{P}_\sysF[x_\sysF(t),y_0]=P_i(x_i,y_0)\cdot\prod_{n=1}^{N}\{\overline{w}^{y_0(v_n)}_{x_{n},x_{n-1}}(\lambda_{t_n})\cdot \exp[\int_{t_{n-1}}^{t_n}\overline{w}^{y_0}_{x_{n-1},x_{n-1}}(\lambda_t)dt]\}\cdot\exp[\int_{t_N}^{t_f}\overline{w}^{y_0}_{x_N,x_N}(\lambda_{t})dt],
\ea
\ee
\be
\ba
\label{eq:35}
\overline{P}_\sysB[x_\sysB(t),y_0]=P_f(x_f,y_0)\cdot\prod_{n=1}^{N}\{\overline{w}^{y_0(v_n)}_{x_{n-1},x_{n}}(\Tilde{\lambda}_{t_f-t_n})\cdot \exp[\int_{t_f-t_{n+1}}^{t_f-t_n}\overline{w}^{y_0}_{x_{n},x_{n}}(\Tilde{\lambda}_t)dt]\}\cdot\exp[\int_{t_f-t_1}^{t_f}\overline{w}^{y_0}_{x_0,x_0}(\Tilde{\lambda}_{t})dt].
\ea
\ee
Note that $\overline{w}_{x_n,x_n}^{y_0}(\lambda_t)=-\sum_{x'}\overline{w}_{x',x_n}^{y_0}(\lambda_t)=-\sum_{x'}\{w_{x_n,x'}^{y_0}(\lambda_t)P^{\sysst}_{t}(x',y_0)/P^{\sysst}_{t}(x_n,y_0)\}=-\sum_{x'}w^{y_0}_{x',x_n}(\lambda_t)=w_{x_n,x_n}^{y_0}(\lambda_t)$, which significantly simplifies our numerical calculations, as we only need to calculate the dual transition rates when the jump occurs. 

The stochastic excess and housekeeping entropy production can be decomposed into marginal and mixed components, which are calculated as follows. The marginal excess and housekeeping entropy production are obtained by marginalizing over the information from system $\sysY$: $\sigma_{\sysX}^{\sysex}=\ln\big\{\big(\sum_{y_0=0}^1 P_\sysF[x_\sysF(t),y_0]\big)/\big(\sum_{y_0=0}^1\overline{P}_\sysB[{x}_\sysB(t),y_0]\big)\big\}$ and $\sigma_{\sysX}^{\syshk}=\ln\big\{\big(\sum_{y_0=0}^1 P_{\sysF}[x_{\sysF}(t),y_0]\big)/\big(\sum_{y_0=0}^1 \overline{P}_{\sysF}[{x}_{\sysF}(t),y_0]\big)\big\}$. The mixed components are calculated as: $\sigma_{\sysI}^{\sysex}=\sigma_{\sysXY}^{\sysex}-\sigma_{\sysX}^{\sysex}$ and $\sigma_{\sysI}^{\syshk}=\sigma_{\sysXY}^{\syshk}-\sigma_{\sysX}^{\syshk}$. To compute ensemble averages, we randomly generate $2\times10^4$ trajectories (increased to $2\times10^5$ for $\epsilon=0,1$) and evaluate $\langle A\rangle=\sum_{k=1}^{20000}A[x_k(t)]/{20000}$,where $x_k(t)$ denotes the $k$-th trajectory. We repeat the procedure ten times to determine the statistical uncertainties, resulting in $2\times10^5$ ($2\times10^6$ for $\epsilon=0,1$) trajectories per time point. Notably, our numerical calculations utilize only single stochastic trajectories, which have been successfully measured in experiments~\cite{BBAB, BBAC}, demonstrating the feasibility of experimentally verifying our results.

%%%%%%%%%%%%%%%%%%%%%%%%%%%%%%%%%%%%%%%%%%%%%%%%%%%%%%%%%
%%%%%%%%%%%%%%%%%%%%%%%%%%%%%%%%%%%%%%%%%%%%%%%%%%%%%%%%%

\subsection{Some supplementary numerical results}
\label{SSNR}
\begin{figure*}[t]
\includegraphics[width=0.8\textwidth]{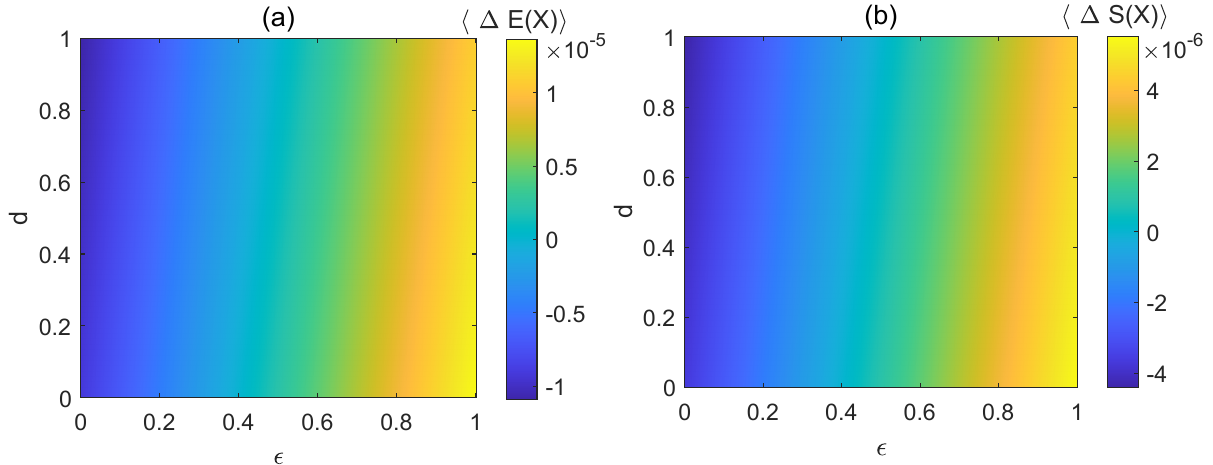}
\caption{Energy change $\langle \Delta E\rangle$ and entropy change $\langle \Delta S(\mathrm{X})\rangle$ as functions of $\epsilon$ and $d$.}
\label{Fig116}
\end{figure*}

During the feedback process, we denote the probabilities at times $0$, $t_1$, and $t_1+t_2$ as $P^0(x,y)$, $P^1(x,y)$, and $P^2(x,y)$, respectively. At time $t_1+t_2$, the system reaches a steady state that satisfies $\sum_{x'}[w^{y}_{x,x'}(\lambda_t)P(x',y)-w^{y}_{x',x}(\lambda_t)P(x,y)]=0$, whose solution $P(x)=\sum_yP(x,y)$ coincides with the initial distribution of $\text{X}$ during measurement. The changes in energy and entropy of the controlled system in the feedback process are given by: $\langle\Delta E\rangle=[P^2(x=1)-P^0(x=1)]E$ and $\langle\Delta S_{\text{X}}\rangle=\sum_xP^0(x)\ln P^0(x)-\sum_x P^2(x)\ln P^2(x)$. Since measurement does not alter the nature of $\text{X}$, these changes are identical to those of the entire measurement-feedback process. As shown in Fig.~\ref{Fig116}, both $\langle \Delta E\rangle$ and $\langle\Delta S(\text{X})\rangle$ vanish, implying that the system has reached the steady state at $t_1+t_2$, where the probability distribution $P(x)$ is the same as the initial distribution in the measurement process.

%%%%%%%%%%%%%%%%%%%%%%%%%
%%%%%%%%%%%%%%%%%%%%%%% 

%%%%%%%%%%%%%%%%%%%%%%%%%
\begin{figure*}[t]
\includegraphics[width=0.8\textwidth]{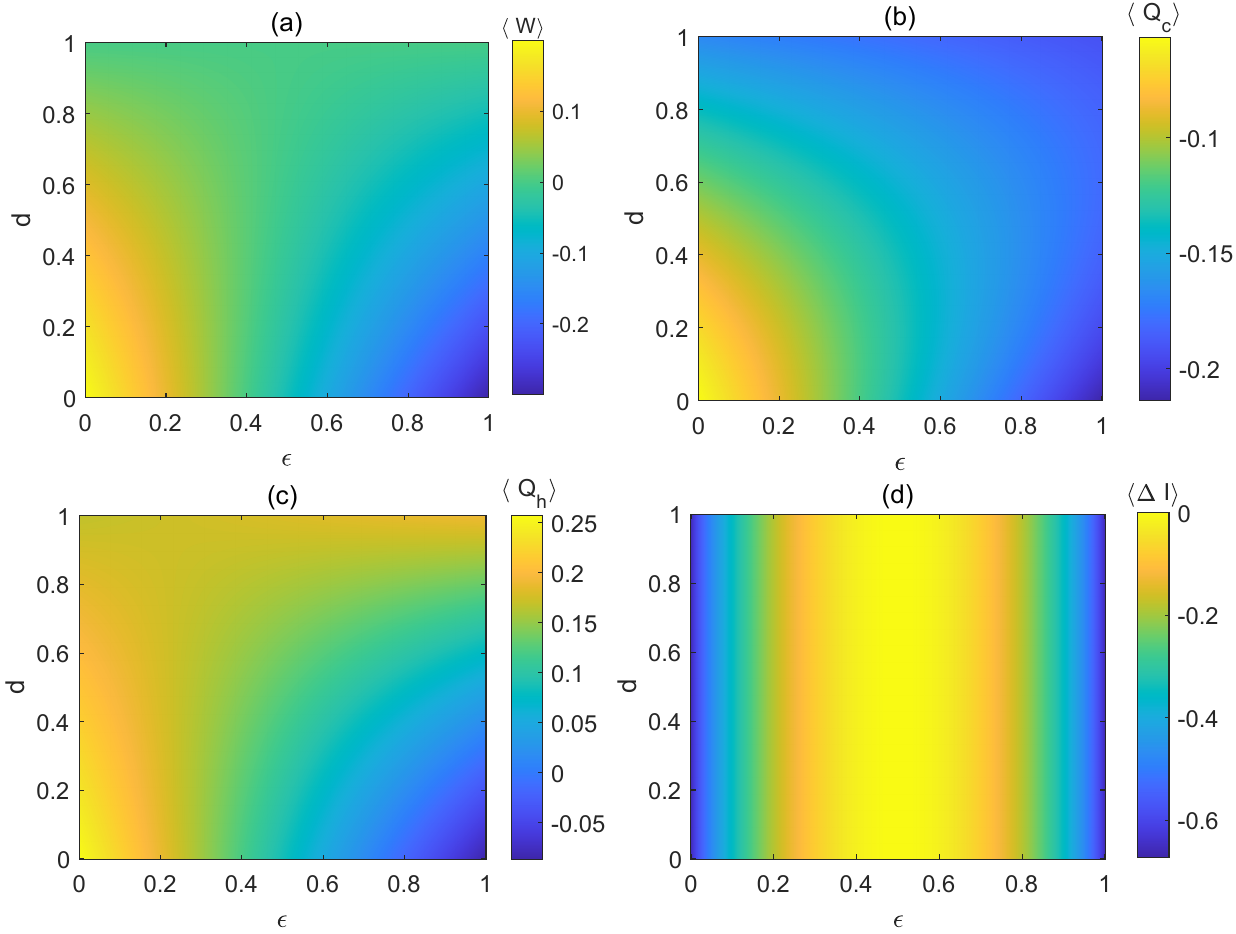}
\caption{Extractable work, heat absorbed from the cold and hot baths, and change in mutual information as functions of $\epsilon$ and $d$.}
\label{Fig117}
\end{figure*}
%%%%%%%%%%%%%%%%%%%%%%% 

Then, we analyze the work, heat, and mutual information change during the feedback process. At time $0$, the extracted work is $\langle W_0\rangle=P^0(1,1)(1-d)E$, while at time $t_1$, the performed work is $\langle W_{1}\rangle=P^1(1,1)(1-d)E$. Hence, the total extractable work is
\be
\ba
\langle W\rangle=\langle W_0\rangle-\langle W_1\rangle=[P^0(1,1)-P^1(1,1)](1-d)E. 
\ea
\ee
The heats absorbed from the hot and cold baths are expressed as
\be
\ba
\langle Q_h\rangle=\int dt\sum_{x,x',y}w^{y(h)}_{x,x'}(\lambda_t)P(x',y)[E(x,y)-E(x',y)],
\ea
\ee
\be
\ba
\langle Q_c\rangle=\int dt\sum_{x,x',y}w^{y(c)}_{x,x'}(\lambda_t)P(x',y)[E(x,y)-E(x',y)]. 
\ea
\ee
The change in mutual information during the feedback is given by
\be
\ba
\langle\Delta I\rangle=\sum_{x,y} P^2(x,y)\ln\frac{P^2(x,y)}{P^2(x)P^2(y)}-\sum_{x,y} P^0(x,y)\ln\frac{P^0(x,y)}{P^0(x)P^0(y)}.
\ea
\ee
In Fig.~\ref{Fig117}, we plot the extractable work, heat absorbed from the cold and hot baths, and change in mutual information as functions of $\epsilon$ and $d$.

%%%%%%%%%%%%%%%%%%%%%%%%%
\begin{figure*}[t]
\includegraphics[width=0.96\textwidth]{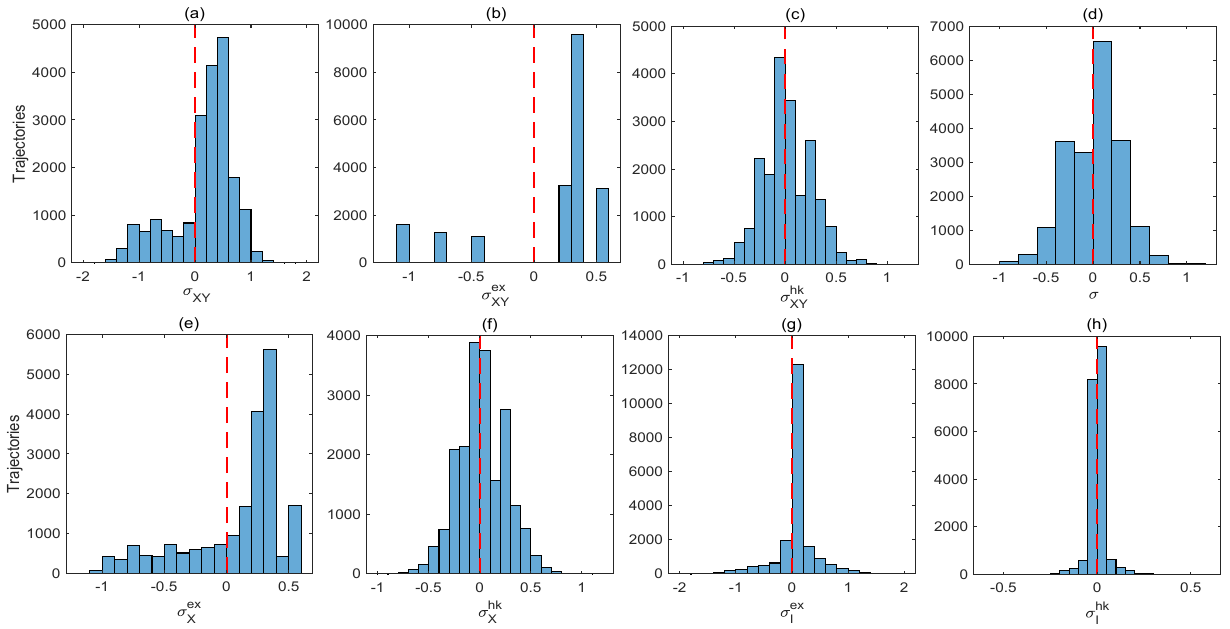}
\caption{The histograms show the distributions of entropy production in the feedback process, with the horizontal axis denoting entropy production and the vertical axis the number of trajectories.}
\label{Fig114}
\end{figure*}
%%%%%%%%%%%%%%%%%%%%%%% 

%%%%%%%%%%%%%%%%%%%%%%%%%
\begin{figure*}[t]
\includegraphics[width=0.8\textwidth]{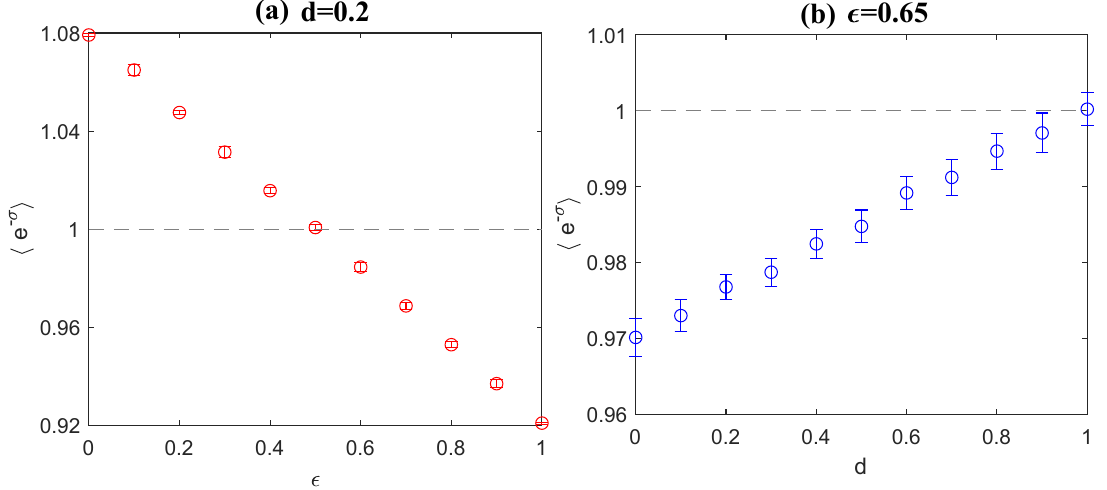}
\caption{Violation of the integral fluctuation theorem, $\langle e^{-\sigma}\rangle\neq1$ for $d=0.2$ and $\epsilon=0.65$.}
\label{Fig113}
\end{figure*}
%%%%%%%%%%%%%%%%%%%%%%% 

Furthermore, the total, excess, and housekeeping entropy productions can be calculated analytically from the following expression~\cite{AM}:
\be
\ba
\label{etep}
\langle\sigma_{\text{XY}}\rangle=\int dt\bigg\{\sum_{x,x',y,v}w^{y(v)}_{x,x'}(\lambda_t)P(x',y)\ln{\frac{w^{y(v)}_{x,x'}(\lambda_t)P(x',y)}{w^{y(v)}_{x',x}(\lambda_t)P(x,y)}}\bigg\},
\ea
\ee
\be
\ba
\label{etsex}
\langle\sigma_{\text{XY}}^{\text{ex}}\rangle=\int dt\bigg\{\sum_{x,x',y,v}w^{y(v)}_{x,x'}(\lambda_t)P(x',y)\ln{\frac{P^{\text{st}}_t(x,y)P(x',y)}{P^{\text{st}}_t(x',y)P(x,y)}}\bigg\},
\ea
\ee
\be
\ba
\label{etshk}
\langle\sigma_{\text{XY}}^{\text{hk}}\rangle=\int dt\bigg\{\sum_{x,x',y,v}w^{y(v)}_{x,x'}(\lambda_t)P(x',y)\ln{\frac{w^{y(v)}_{x,x'}(\lambda_t)P^{\text{st}}_t(x',y)}{w^{y(v)}_{x',x}(\lambda_t)P^{\text{st}}_t(x,y)}}\bigg\}.
\ea
\ee
Notably, all the above thermodynamic quantities can be obtained analytically without resorting to stochastic trajectories generated by the Gillespie algorithm.

After generating stochastic trajectories, we obtain the histograms of different entropy productions, as shown in Figure~\ref{Fig114}. These results indicate that negative stochastic entropy production can occur, but with a lower probability than positive values. The figure also shows that the stochastic excess entropy production for a single trajectory takes only a few discrete values. Stochastic excess entropy production is given by 
\be
\ba
\sigma_{\text{XY}}^{\text{ex}}=\ln\frac{P_i(x_i,y_0)}{P_f(x_f,y_0)}+\sum_{n=1}^N\ln\frac{P^{\text{st}}_{t}(x_n,y_0)}{P^{\text{st}}_{t}(x_{n-1},y_0)},
\ea
\ee
which is independent of the transition mechanism. Because the transition rates remain constant during the intervals $(0, t_1)$ and $(t_1, t_1+t_2)$, many heat contributions in the sum cancel along a single trajectory.

Figure~\ref{Fig113} shows that the system-bath entropy production $\sigma$ violates the integral fluctuation theorem for both $d=0.2$ and $\epsilon=0.65$. When $\epsilon=0.5$ (left panel) and $d=1$ (right panel), feedback control becomes ineffective, and the integral fluctuation theorem for $\sigma$ is recovered.

%%%%%%%%%%%%%%%%%%%%%%%%%%%%%%%%%%%%%%%%%%%%%%%%%%%%%%
\section{Two limiting cases}
\label{tlimrcase}

In this section, we provide the details of the two limiting cases discussed in the main text.  In the first case, the two-bath setup is reduced to a single-bath setup, such that the steady state becomes an equilibrium state. In the second case, the system remains in a nonequilibrium steady state.

For the first case, the feedback-control model is the same as that shown in Fig.~\ref{Fig112}. 
However, the system is no longer coupled to both the hot and cold baths but instead interacts with a single heat bath, so that the steady state becomes an equilibrium state. 
The measurement error probability is set to $\epsilon=0.55$, and the relaxation times are $t_1=t_2=2.5$. 
The energy parameter is $E=1$, and the inverse temperature is $\beta=\ln(3/2)$. 
The transition rates are chosen as $w^0_{0,1}=1$ and $w^1_{0,1}=2$.

During the first relaxation process with duration $t_1=2.5$, the transition rates satisfy 
$w^{0}_{1,0}/w^{0}_{0,1}=\exp[-\beta E]$ and $w^{1}_{1,0}/w^{1}_{0,1}=\exp[-\beta dE]$. 
During the second relaxation process with duration $t_2=2.5$, the rates satisfy 
$w^{0}_{1,0}/w^{0}_{0,1}=\exp[-\beta E]$ and $w^{1}_{1,0}/w^{1}_{0,1}=\exp[-\beta E]$.

\begin{figure}[t]
\includegraphics[width=17cm]{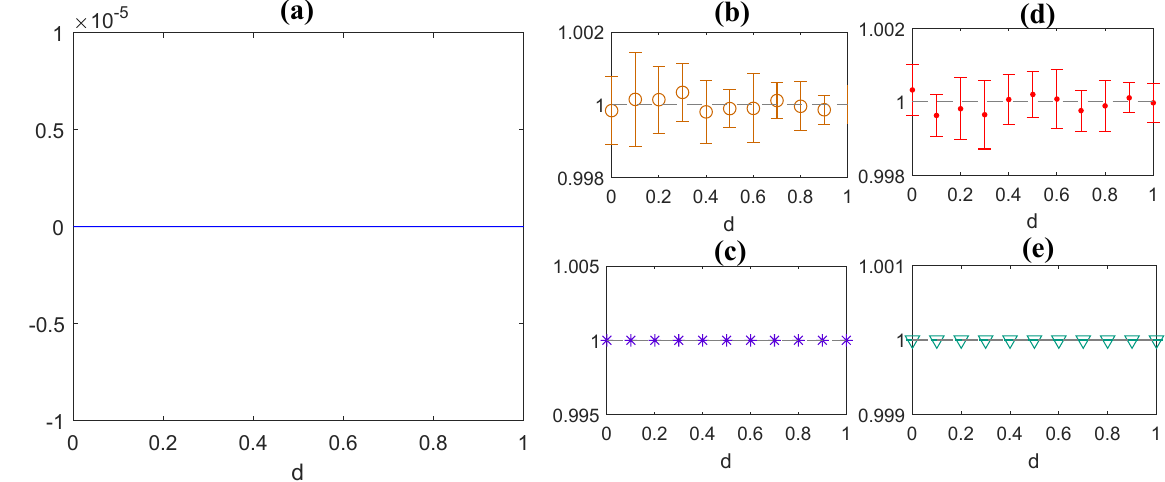}
\put(-480,93){\rotatebox{90}{\scalebox{1}{$\Delta F(X)$}}}
\put(-256,132){\rotatebox{90}{\scalebox{1}{$\langle\exp(-\sigma^{\text{ex}}_{\text{X}})\rangle$}}}
\put(-256,33){\rotatebox{90}{\scalebox{1}{$\langle\exp(-\sigma^{\text{hk}}_{\text{X}})\rangle$}}}
\put(-126,132){\rotatebox{90}{\scalebox{1}{$\langle\exp(-\sigma^{\text{ex}}_{\text{I}})\rangle$}}}
\put(-126,33){\rotatebox{90}{\scalebox{1}{$\langle\exp(-\sigma^{\text{hk}}_{\text{I}})\rangle$}}}
\caption{Limiting case of nonstationary relaxation toward equilibrium. (a) The free-energy change $\Delta F(\mathrm{X})$ as a function of the scale factor $d$. (b-e) Numerical verification of the integral fluctuation relations $\langle\exp(-\sigma^{\text{ex}}_{\text{X}})\rangle=1$, $\langle\exp(-\sigma^{\text{hk}}_{\text{X}})\rangle=1$, $\langle\exp(-\sigma^{\text{ex}}_{\text{I}})\rangle=1$, and $\langle\exp(-\sigma^{\text{hk}}_{\text{I}})\rangle=1$.}
\label{Figbb}
\end{figure}

In this scenario, we numerically compute the free-energy change 
$\Delta F(\mathrm{X})=\langle\Delta E\rangle-T\langle \Delta S_{\mathrm{X}}\rangle$ 
for $\epsilon=0.55$, as shown in Fig.~\ref{Figbb}(a). 
The result confirms that $\Delta F(\mathrm{X})=0$, consistent with the result used in the main text. 
In addition, we numerically verify the integral fluctuation theorem in this case, as shown in Fig.~\ref{Figbb}(b-e).

%%%%%%%%%%%%%%%%%%%%%%%%%
%%%%%%%%%%%%%%%%%%%%%%%

For the second case, the parameter set is chosen as
$w^{0(h)}_{0,1}=1$, $w^{0(c)}_{0,1}=3$, $w^{1(h)}_{0,1}=4$, and $w^{1(c)}_{0,1}=1$.
The energy parameter is $E=1$. The temperatures of the hot and cold baths are $T_h=5.04$ and $T_c=0.72$, respectively.
The durations of the first and second relaxation processes are set to $t_1=0.5$ and $t_2=0$. During the first relaxation process, the transition rates satisfy
$w^{0(h)}_{1,0}/w^{0(h)}_{0,1}=\exp[-\beta_h E]$,
$w^{1(h)}_{1,0}/w^{1(h)}_{0,1}=\exp[-\beta_h dE]$,
$w^{0(c)}_{1,0}/w^{0(c)}_{0,1}=\exp[-\beta_c E]$, and
$w^{1(c)}_{1,0}/w^{1(c)}_{0,1}=\exp[-\beta_c dE]$. 

Before the measurement, the probabilities are set to $P(x=0)=0.6$ and $P(x=1)=0.4$.
To ensure that the system remains in a stationary nonequilibrium state, different measurement error probabilities are required for different values of the scaling factor $d$. For $x=0$, the error probability is denoted by $\epsilon_0$, while for $x=1$ it is denoted by $\epsilon_1$. Specifically, they are given by
\be
\ba
\epsilon_0=\frac{\frac{2}{3}-\frac{w^{0(h)}_{1,0}+w^{0(c)}_{1,0}}{w^{0(h)}_{0,1}+w^{0(c)}_{0,1}}}{\frac{w^{1(h)}_{1,0}+w^{1(c)}_{1,0}}{w^{1(h)}_{0,1}+w^{1(c)}_{0,1}}-\frac{w^{0(h)}_{1,0}+w^{0(c)}_{1,0}}{w^{0(h)}_{0,1}+w^{0(c)}_{0,1}}}, \qquad \epsilon_1=1-\frac{3}{2}\epsilon_0\frac{w^{1(h)}_{1,0}+w^{1(c)}_{1,0}}{w^{1(h)}_{0,1}+w^{1(c)}_{0,1}}.
\ea
\ee

\begin{figure}[t]
\includegraphics[width=17cm]{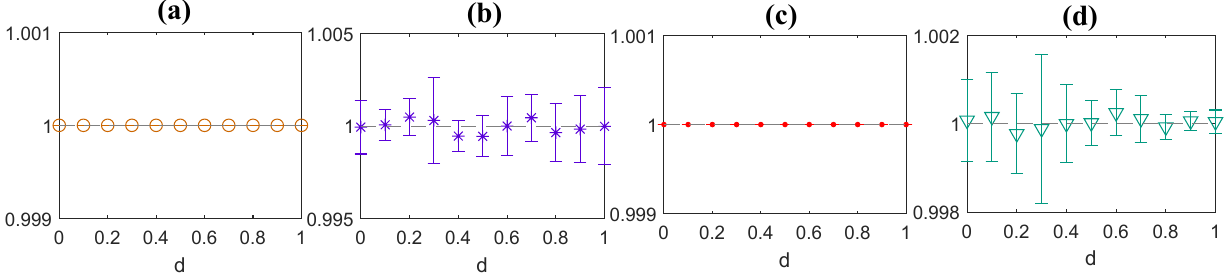}
\put(-479,33){\rotatebox{90}{\scalebox{1}{$\langle\exp(-\sigma^{\text{ex}}_{\text{X}})\rangle$}}}
\put(-362,33){\rotatebox{90}{\scalebox{1}{$\langle\exp(-\sigma^{\text{hk}}_{\text{X}})\rangle$}}}
\put(-240,33){\rotatebox{90}{\scalebox{1}{$\langle\exp(-\sigma^{\text{ex}}_{\text{I}})\rangle$}}}
\put(-124,33){\rotatebox{90}{\scalebox{1}{$\langle\exp(-\sigma^{\text{hk}}_{\text{I}})\rangle$}}}
\caption{Limiting case of a nonequilibrium steady state. (a-d) Numerical verification of the integral fluctuation relations $\langle\exp(-\sigma^{\text{ex}}_{\text{X}})\rangle=1$, $\langle\exp(-\sigma^{\text{hk}}_{\text{X}})\rangle=1$, $\langle\exp(-\sigma^{\text{ex}}_{\text{I}})\rangle=1$, and $\langle\exp(-\sigma^{\text{hk}}_{\text{I}})\rangle=1$.}
\label{Figunit}
\end{figure}

In this stationary nonequilibrium state, we also verify the integral fluctuation theorem, as shown in Fig.~\ref{Figunit}.

%%%%%%%%%%%%%%%%%%%%%%%%%
%%%%%%%%%%%%%%%%%%%%%%%

%%%%%%%%%%%%%%%%%%%%%%%%%%%%%%%%%%%%%%%%%%%%%%%%%%%%%%
\section{Comparison of Thermodynamic Bounds from Different Entropy-Production Components}
\label{Comtherbound}

In this section, we provide a systematic comparison of the thermodynamic bounds that follow from the nonnegativity of the different entropy-production components introduced in the main text. We show that the bounds obtained from different components are generally not ordered but instead provide complementary constraints. We also explain the motivation for our choice of the component used to construct the bound in the main text.  

\begin{figure}[t]
\includegraphics[width=17cm]{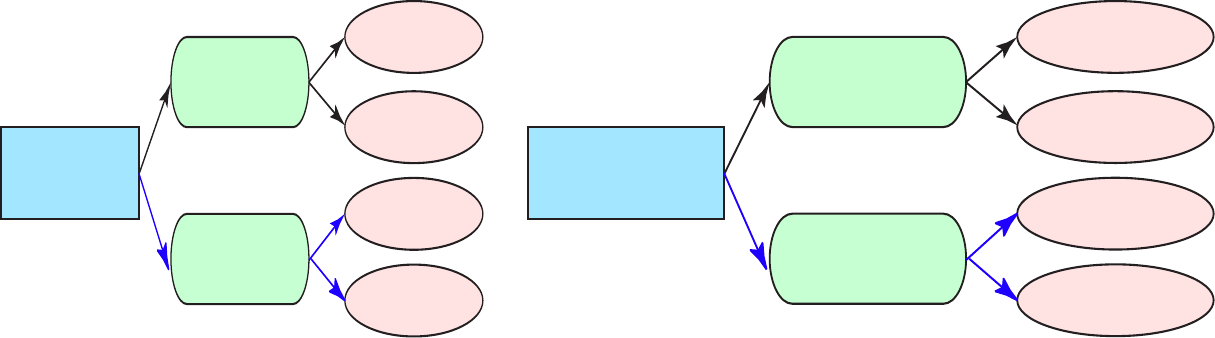}
\put(-483,135){\scalebox{1.6}{(a)}}
\put(-270,135){\scalebox{1.6}{(b)}}
\put(-476,63){\scalebox{1}{$\langle\sigma_{\text{XY}}\rangle\geq 0$}}
\put(-408,99){\scalebox{1}{$\langle\sigma_{\text{XY}}^{\text{ex}}\rangle\geq 0$}}
\put(-408,30){\scalebox{1}{$\langle\sigma_{\text{XY}}^{\text{hk}}\rangle\geq 0$}}
\put(-336,118){\scalebox{1}{$\langle\sigma_{\text{X}}^{\text{ex}}\rangle\geq 0$}}
\put(-336,81){\scalebox{1}{$\langle\sigma_{\text{I}}^{\text{ex}}\rangle\geq 0$}}
\put(-336,47){\scalebox{1}{$\langle\sigma_{\text{X}}^{\text{hk}}\rangle\geq 0$}}
\put(-336,12){\scalebox{1}{$\langle\sigma_{\text{I}}^{\text{hk}}\rangle\geq 0$}}
\put(-256,62){\scalebox{1}{$\langle\sigma\rangle\geq \langle\Delta I\rangle$}}
\put(-272,90){\scalebox{1}{Sagawa-Ueda bound}}
\put(-178,125){\scalebox{1}{Abreu-Seifert bound}}
\put(-151,104){\scalebox{1}{$\langle\sigma\rangle\geq $}}
\put(-163,92){\scalebox{1}{$ \langle\Delta I\rangle+\langle\sigma_{\text{XY}}^{\text{hk}}\rangle$}}
\put(-151,36){\scalebox{1}{$\langle\sigma\rangle\geq $}}
\put(-163,24){\scalebox{1}{$ \langle\Delta I\rangle+\langle\sigma_{\text{XY}}^{\text{ex}}\rangle$}}
\put(-64,138){\scalebox{1}{Our bound}}
\put(-64,124){\scalebox{1}{$\langle\sigma\rangle\geq \langle\Delta I\rangle+$}}
\put(-64,113){\scalebox{1}{$ \langle\sigma^{\text{hk}}_{\text{XY}}\rangle+\langle\sigma_{\text{I}}^{\text{ex}}\rangle$}}
\put(-64,87){\scalebox{1}{$\langle\sigma\rangle\geq \langle\Delta I\rangle+$}}
\put(-64,77){\scalebox{1}{$ \langle\sigma^{\text{hk}}_{\text{XY}}\rangle+\langle\sigma_{\text{X}}^{\text{ex}}\rangle$}}
\put(-64,53){\scalebox{1}{$\langle\sigma\rangle\geq \langle\Delta I\rangle+$}}
\put(-64,43){\scalebox{1}{$ \langle\sigma^{\text{ex}}_{\text{XY}}\rangle+\langle\sigma_{\text{I}}^{\text{hk}}\rangle$}}
\put(-64,18){\scalebox{1}{$\langle\sigma\rangle\geq \langle\Delta I\rangle+$}}
\put(-64,8){\scalebox{1}{$ \langle\sigma^{\text{ex}}_{\text{XY}}\rangle+\langle\sigma_{\text{X}}^{\text{hk}}\rangle$}}
\caption{(a) Hierarchical structure underlying the nonnegativity of the entropy production components. (b) Corresponding bound on the system-bath entropy production. The terms highlighted in red represent additional nonnegative irreversibility costs that arise relative to the upper-level structure.}
\label{Fig191}
\end{figure}

As illustrated in Fig.~\ref{Fig191}(a), the different entropy-production terms are nonnegative, and the corresponding bounds on the system-bath entropy production are shown in Fig.~\ref{Fig191}(b). The choice of a smaller quantity among the nonnegative components in Fig.~\ref{Fig191}(a) yields a tighter bound in Fig.~\ref{Fig191}(b). Our primary objective in this work is to identify and quantify the energetic cost related to correlation for nonequilibrium feedback systems. When $\langle\sigma_{\mathrm X}^{\mathrm{ex}}\rangle\ge 0$ is used, the resulting bound on system-bath entropy production takes the form $\langle \sigma\rangle \geq \langle\Delta I\rangle+\langle\sigma^{\text{hk}}_{\text{XY}}\rangle+\langle\sigma^{\text{ex}}_{\text{I}}\rangle$. Compared with the generalized Hatano-Sasa inequality derived by Abreu and Seifert, the additional contribution entering our bound is precisely
$\langle\sigma_{\mathrm I}^{\mathrm{ex}}\rangle$, which directly corresponds to the irreversible dissipation associated with correlations for nonstationary relaxation. This positive term contributes an additional reduction of the maximum extractable work by an amount $T\langle\sigma_{\mathrm I}^{\mathrm{ex}}\rangle$, thereby identifying a corresponding correlation-related energetic cost. In this sense, our inequality provides a systematic refinement of both the Sagawa-Ueda bound and the generalized Hatano-Sasa bound in nonequilibrium feedback settings, because it isolates and quantifies an irreversibility that was not recognized previously.

By contrast, if one instead employs the nonnegativity of $\langle\sigma_{\mathrm I}^{\mathrm{ex}}\rangle$, the corresponding bound on system-bath entropy production is given by $\langle \sigma\rangle \geq \langle\Delta I\rangle+\langle\sigma^{\text{hk}}_{\text{XY}}\rangle+\langle\sigma^{\text{ex}}_{\text{X}}\rangle$. The resulting inequality contains an additional contribution $\langle\sigma_{\mathrm X}^{\mathrm{ex}}\rangle$, which also corresponds to an irreversible dissipation and decreases the maximum extractable work. However, this quantity arises from the local nonequilibrium nature of the subsystem rather than correlation-related irreversibility. While this bound is equally valid and physically meaningful, it addresses a different aspect of irreversibility and does not isolate the correlation-related energetic cost that is central to the present work. 
%%%%%%%%%%%%%%%%%%%%%%%%%
%%%%%%%%%%%%%%%%%%%%%%%%
%%%%%%%%%%%%%%%%%%%%%%%%%
\begin{figure}[t]
\includegraphics[width=17cm]{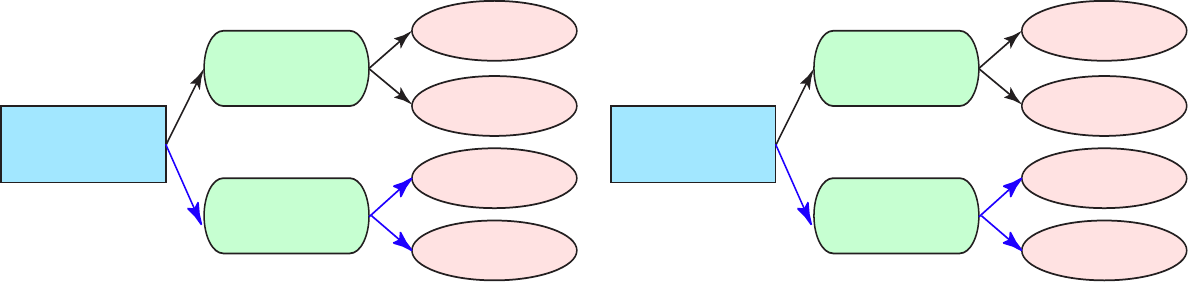}
\put(-474,55){\scalebox{1}{$\langle\sigma\rangle\geq \langle\Delta I\rangle$}}
\put(-492,78){\scalebox{1}{Sagawa-Ueda bound}}
\put(-405,105){\scalebox{1}{Abreu-Seifert bound}}
\put(-388,84){\scalebox{1}{$\langle\sigma\rangle\geq \langle\Delta I\rangle$}}
\put(-388,25){\scalebox{1}{$\langle\sigma\rangle\geq \langle\sigma\rangle$}}
\put(-306,118){\scalebox{1}{Our bound}}
\put(-308,105){\scalebox{1}{$\langle\sigma\rangle\geq \langle\Delta I\rangle+$}}
\put(-293,94){\scalebox{1}{{$\langle\sigma^{\text{ex}}_{\text{I}}\rangle$}}}
\put(-308,74){\scalebox{1}{$\langle\sigma\rangle\geq \langle\Delta I\rangle+$}}
\put(-293,63){\scalebox{1}{{$\langle\sigma^{\text{ex}}_{\text{X}}\rangle$}}}
\put(-302,40){\scalebox{1}{$\langle\sigma\rangle\geq \langle\sigma\rangle$}}
\put(-302,10){\scalebox{1}{$\langle\sigma\rangle\geq \langle\sigma\rangle$}}
\put(-483,105){\scalebox{1.6}{(a)}}
\put(-240,105){\scalebox{1.6}{(b)}}
\put(-226,55){\scalebox{1}{$\langle\sigma\rangle\geq \langle\Delta I\rangle$}}
\put(-245,78){\scalebox{1}{Sagawa-Ueda bound}}
\put(-158,105){\scalebox{1}{Abreu-Seifert bound}}
\put(-138,84){\scalebox{1}{$\langle\sigma\rangle\geq \langle\sigma\rangle$}}
\put(-141,25){\scalebox{1}{$\langle\sigma\rangle\geq \langle\Delta I\rangle$}}
\put(-62,118){\scalebox{1}{Our bound}}
\put(-56,99){\scalebox{1}{$\langle\sigma\rangle\geq \langle\sigma\rangle$}}
\put(-56,70){\scalebox{1}{$\langle\sigma\rangle\geq \langle\sigma\rangle$}}
\put(-56,44){\scalebox{1}{$\langle\sigma\rangle\geq \langle\Delta I\rangle+$}}
\put(-44,33){\scalebox{1}{$ {\langle\sigma_{\text{I}}^{\text{hk}}\rangle}$}}
\put(-56,15){\scalebox{1}{$\langle\sigma\rangle\geq \langle\Delta I\rangle+$}}
\put(-44,4){\scalebox{1}{${\langle\sigma_{\text{X}}^{\text{hk}}\rangle}$}}
\caption{Different bounds in two limiting cases: (a) Relaxation toward equilibrium. (b) In nonequilibrium steady states.}
\label{Fig192}
\end{figure}
%%%%%%%%%%%%%%%%%%%%%%%%

If one instead uses the positivity of the housekeeping contributions, $\langle\sigma^{\text{hk}}_{\text{X}}\rangle\geq 0$ or $\langle\sigma^{\text{hk}}_{\text{I}}\rangle\geq 0$, one indeed obtains bounds via a route that differs conceptually from that of Abreu and Seifert, as shown by blue arrows in Fig.~{\ref{Fig191}}. While the derivation strategy is analogous, the physical content is distinct: housekeeping terms quantify the entropy production required to maintain nonequilibrium steady states, whereas excess terms characterize irreversibility during nonstationary relaxation. The resulting inequalities are complementary to those based on excess contributions. The conceptual distinction becomes transparent in two limiting regimes. In relaxation processes toward equilibrium (Fig.~\ref{Fig192}(a)), housekeeping terms vanish identically, and the route based on the housekeeping terms' positivity (blue arrows) becomes trivial, whereas the excess-based route (black arrows) yields a significant bound. Conversely, in nonequilibrium steady states (Fig.~\ref{Fig192}(b)), all excess contributions vanish, and the route based on the excess terms' positivity (black arrows) becomes trivial. This demonstrates that the two different routes isolate fundamentally different sources of irreversibility and, in general, do not admit a universal hierarchical ordering in terms of
tightness. Moreover, the route based on the housekeeping terms' positivity does not yield a systematic tightening of the Abreu-Seifert inequality in nonequilibrium feedback processes, which motivates our focus on the excess-based construction in the present work.

We therefore emphasize that bounds obtained from the four nonnegative entropy-production components should be viewed as physically complementary rather than hierarchically ordered, and each isolates a distinct source of irreversibility and becomes optimal in different nonequilibrium regimes. Our focus on $\langle\sigma_{\mathrm X}^{\mathrm{ex}}\rangle$ is dictated by the physical objective of this work---namely, the identification of correlation-induced energetic costs in nonequilibrium feedback systems---rather than by mathematical preference. The derived bound is universally tighter than the inequalities of Sagawa-Ueda and Abreu-Seifert, which also serves as a reason for our choice.

\begin{figure}[t]
\includegraphics[width=17cm]{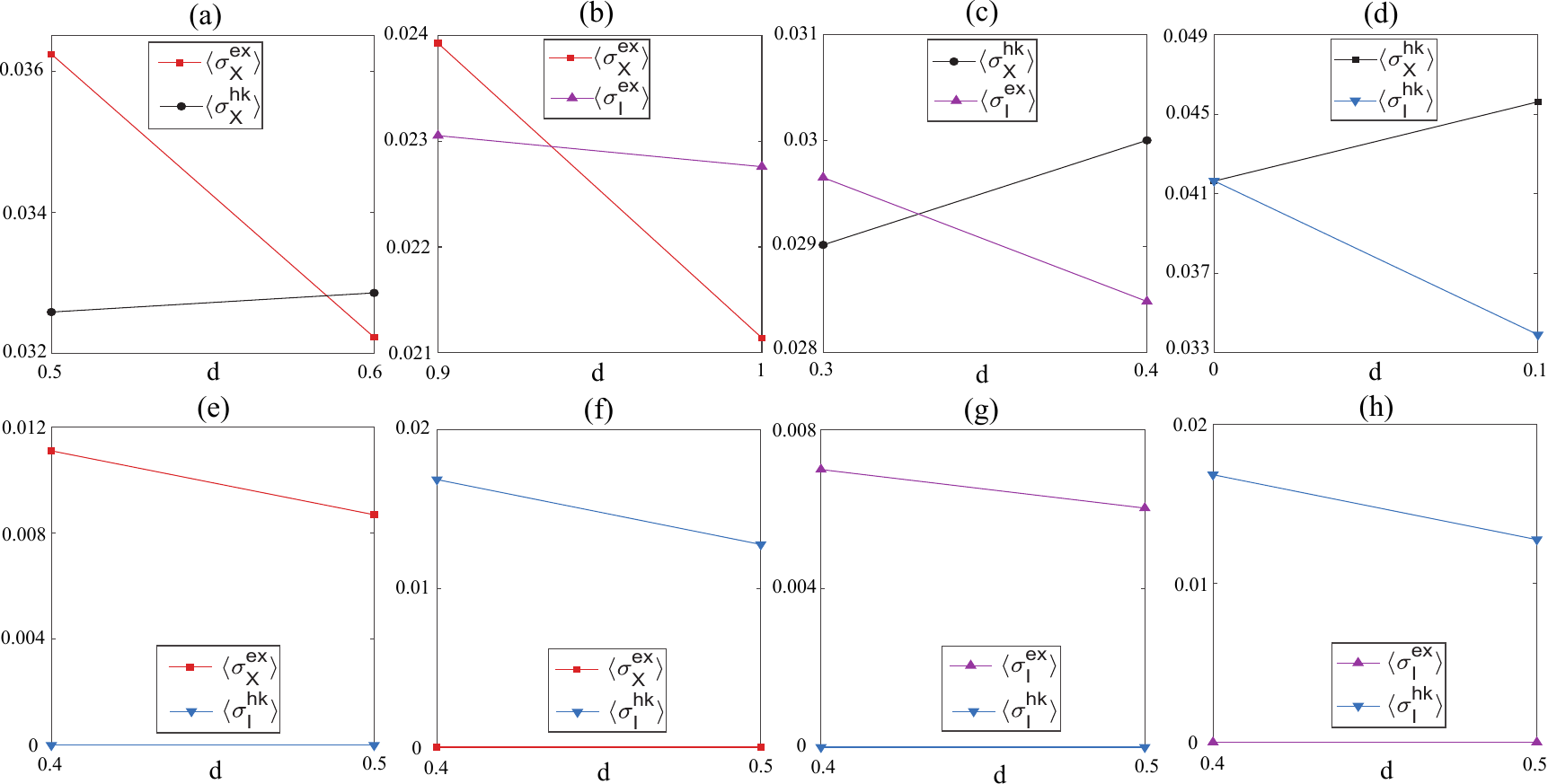}
\caption{Comparisons of the four entropy-production components. (a) $\langle\sigma^{\text{ex}}_{\text{X}}\rangle$ vs $\langle\sigma^{\text{hk}}_{\text{X}}\rangle$, (b) $\langle\sigma^{\text{ex}}_{\text{X}}\rangle$ vs $\langle\sigma^{\text{ex}}_{\text{I}}\rangle$, (c) $\langle\sigma^{\text{hk}}_{\text{X}}\rangle$ vs $\langle\sigma^{\text{ex}}_{\text{I}}\rangle$, (d) $\langle\sigma^{\text{hk}}_{\text{X}}\rangle$ vs $\langle\sigma^{\text{hk}}_{\text{I}}\rangle$, (e, f) $\langle\sigma^{\text{ex}}_{\text{X}}\rangle$ vs $\langle\sigma^{\text{hk}}_{\text{I}}\rangle$, (g, h) $\langle\sigma^{\text{ex}}_{\text{I}}\rangle$ vs $\langle\sigma^{\text{hk}}_{\text{I}}\rangle$. The parameter sets used in (a-c), (e,g), and (d,f,h) are identical to those in Fig. 4(f-j), Fig. 5(a), and Fig. 5(b) of the main text, respectively.}
\label{Fig520}
\end{figure}

Finally, we present numerical examples in Fig.~\ref{Fig520} to illustrate our results, showing that no universal ordering exists among these quantities.
%%%%%%%%%%%%%%%%%%%%%%%%%
%%%%%%%%%%%%%%%%%%%%%%%

%%%%%%%%%%%%%%%%%%%%%%%%%%%%%%%%%%%%%%%%%%%%%%%%%%%%%%%%%
\section{An example of periodic driving protocol}
\label{section3}
We consider the system in thermal contact with a single heat bath and subject to a periodic driving protocol, such that the transition rates vary periodically. In this setting, our integral fluctuation theorems and the strengthened bound on $\langle\sigma\rangle$ remain valid.

\begin{figure}[t]
\includegraphics[width=12cm]{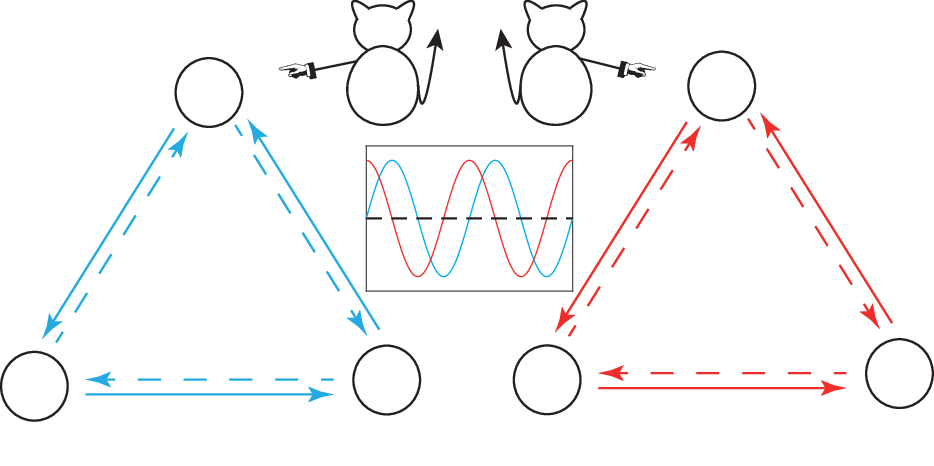}
\put(-237,108){\rotatebox{-57}{\scalebox{1.4}{$b=-1$}}}
\put(-257,100){\rotatebox{-57}{\scalebox{1.4}{$b=-0.5$}}}
\put(-46,108){\rotatebox{-57}{\scalebox{1.4}{$b=-1$}}}
\put(-70,104){\rotatebox{-57}{\scalebox{1.4}{$b=-0.5$}}}
\put(-322,79){\rotatebox{57}{\scalebox{1.4}{$b=1$}}}
\put(-310,55){\rotatebox{57}{\scalebox{1.4}{$b=-0.25$}}}
\put(-130,83){\rotatebox{57}{\scalebox{1.4}{$b=1$}}}
\put(-122,58){\rotatebox{57}{\scalebox{1.4}{$b=-0.25$}}}
\put(-286,35){{\scalebox{1.4}{$b=0.75$}}}
\put(-286,15){{\scalebox{1.4}{$b=1$}}}
\put(-95,38){{\scalebox{1.4}{$b=0.75$}}}
\put(-95,18){{\scalebox{1.4}{$b=1$}}}
\put(-280,62){\scalebox{1.6}{$w^0_{x,x'}$}}
\put(-90,65){\scalebox{1.6}{$w^1_{x,x'}$}}
\put(-195,108){\scalebox{1}{$w^0_{x,x'}$}}
\put(-208,70){\scalebox{1}{$w^1_{x,x'}$}}
\put(-172,52){\scalebox{1.4}{$t$}}
\put(-188,170){\scalebox{1.2}{Demon}}
\put(-175,158){\scalebox{1.2}{Y}}
\put(-205,135){\scalebox{1.6}{$0$}}
\put(-142,135){\scalebox{1.6}{$1$}}
\put(-350,132){\scalebox{1.2}{System X:}}
\put(-269,132){\scalebox{1.6}{$0$}}
\put(-82,134){\scalebox{1.6}{$0$}}
\put(-333,26){\scalebox{1.6}{$1$}}
\put(-204,26){\scalebox{1.6}{$2$}}
\put(-145,26){\scalebox{1.6}{$1$}}
\put(-16,28){\scalebox{1.6}{$2$}}
\caption{A feedback control model. The transition rates in the left and right panels are described by $w^{0}_{x,x'}(t)=a(1+b\gamma\sin(2\pi t/t_m))$ and $w^{1}_{x,x'}(t)=a(1+b\gamma\cos(2\pi t/t_m))$, with parameters specified as $a=0.5$, $\gamma=0.7$, and $t_m=6$. }
\label{Figdem}
\end{figure}

For simplicity, system $\text{X}$ is taken to have three states, labeled $0$, $1$, and $2$, while system $\text{Y}$ has two states, labeled $0$ and $1$. The feedback-control model, where the states of $\text{Y}$ regulate the dynamics of $\text{X}$, is illustrated in Fig.~\ref{Figdem}. The dynamics of the composite system are described by the master equation
\be
\ba
\label{eq30}
d_{t}P(x,y)=\sum_{x'}[w^{y}_{x,x'}(\lambda_t)P(x',y)-w^{y}_{x',x}(\lambda_t)P(x,y)],
\ea
\ee
where $w^{y}_{x',x}(\lambda_t)$ is the transition rate from $(x,y)$ to $(x',y)$ at time $t$. Inspired by Ref.~\cite{BBAB,BBAC}, we consider that the time-dependent transition rates are modeled by sine and cosine functions. Specifically, for $y=0$,  
\begin{equation}
\label{eee1}
w^0=
    \begin{bmatrix}
     -a(2+\frac{\gamma}{2}\sin(\frac{2\pi t}{t_m}))
    &a(1-\frac{\gamma}{4}\sin(\frac{2\pi t}{t_m}))&a(1-\gamma\sin(\frac{2\pi t}{t_m}))\\
    a(1+\gamma\sin(\frac{2\pi t}{t_m}))&-a(2+\frac{3\gamma}{4}\sin(\frac{2\pi t}{t_m}))&a(1+\frac{3\gamma}{4}\sin(\frac{2\pi t}{t_m}))\\
    a(1-\frac{\gamma}{2}\sin(\frac{2\pi t}{t_m}))&a(1+\gamma\sin(\frac{2\pi t}{t_m}))&-a(2-\frac{\gamma}{4}\sin(\frac{2\pi t}{t_m})),
    \end{bmatrix}
\end{equation}
and for $y=1$,
\begin{equation}
\label{eee2}
w^1=
    \begin{bmatrix}
     -a(2+\frac{\gamma}{2}\cos(\frac{2\pi t}{t_m}))&a(1-\frac{\gamma}{4}\cos(\frac{2\pi t}{t_m}))&a(1-\gamma\cos(\frac{2\pi t}{t_m}))\\
     a(1+\gamma\cos(\frac{2\pi t}{t_m}))&-a(2+\frac{3\gamma}{4}\cos(\frac{2\pi t}{t_m}))&a(1+\frac{3\gamma}{4}\cos(\frac{2\pi t}{t_m}))\\
      a(1-\frac{\gamma}{2}\cos(\frac{2\pi t}{t_m}))&a(1+\gamma\cos(\frac{2\pi t}{t_m}))&-a(2-\frac{\gamma}{4}\cos(\frac{2\pi t}{t_m}))  
    \end{bmatrix}
    ,
\end{equation}
with parameters $a=0.5$, $\gamma=0.7$, and $t_m=6$. Since system $\text{Y}$ does not evolve in time, we assume that the probabilities of state $\text{y}$ are fixed as $P(y=0)=0.4$ and $P(y=1)=0.6$. The initial joint probabilities in the feedback process are set as $P_i(0,0)=0.15$, $P_i(1,0)=0.10$, $P_i(2,0)=0.15$, $P_i(0,1)=0.15$, $P_i(1,1)=0.25$, and $P_i(2,1)=0.20$.

%%%%%%%%%%%%%%%%%%%%%%%%%
%%%%%%%%%%%%%%%%%%%%%%% 

\begin{figure}[t]
\includegraphics[width=14cm,height=8cm]{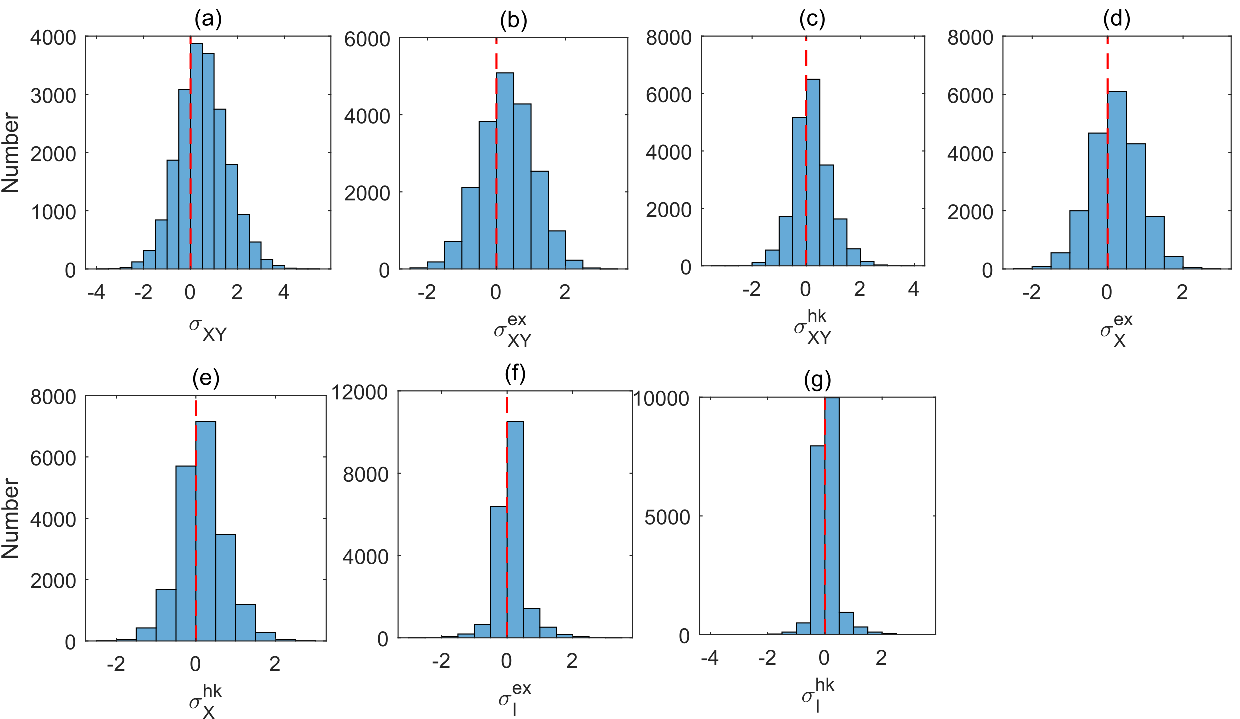}
\caption{The histograms display the distributions of entropy production at final time $t_f=12$.}
\label{Fig3}
\end{figure}

Then, we use the Gillespie algorithm to generate the stochastic trajectories~\cite{BBAA}. To obtain the average values, we randomly generate $20000$ trajectories, with $3000$, $2000$, $3000$, $3000$, $5000$, and $4000$ trajectories starting from the initial states $(0,0)$, $(1,0)$, $(2,0)$, $(0,1)$, $(1,1)$, and $(2,1)$, respectively. In Fig.~\ref{Fig3}, we have plotted histograms of the distributions of various entropy production at the final time $t_f=12$. The histograms show that negative stochastic entropy production can occur, but with a lower probability than positive values. The averages are computed as $\langle A\rangle=(1/20000)\sum_{k=1}^{20000}A[x_k(t)]$, where $x_k(t)$ denotes the $k$-th trajectory. To estimate statistical uncertainties, we perform ten independent simulations to obtain ten averages of the physical quantity at each time point. In principle, the trajectory length can be made arbitrarily large. However, longer trajectories require more extensive statistical analysis and increased computation times. 

%%%%%%%%%%%%%%%%%%%%%%%%%
%%%%%%%%%%%%%%%%%%%%%%%%

%%%%%%%%%%%%%%%%%%%%%%%%%
\begin{figure}[t]
\includegraphics[width=9.5cm]{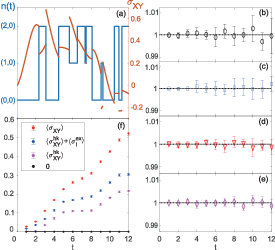}
\caption{(a) Single trajectory ${n}(t)$ and its stochastic entropy production $\sigma_{\text{XY}}$ as functions of time $t$. The state of the composite system is denoted as $(x, y)$, and the discontinuity in entropy production arises from the transition between different states. (b-e) Numerical verification of the integral fluctuation theorems. Vertical 
coordinates (top to bottom): $\langle\exp(-\sigma_{\text{X}}^{\text{ex}})\rangle$, $\langle\exp(-\sigma_{\text{X}}^{\text{hk}})\rangle$, $\langle\exp(-\sigma_{\text{I}}^{\text{ex}})\rangle$, and $\langle\exp(-\sigma_{\text{I}}^{\text{hk}})\rangle$. (f) Numerical verification of the tighter bound on system-bath entropy production.}
\label{Fig2}
\end{figure}
%%%%%%%%%%%%%%%%%%%%%%%%

Figure~\ref{Fig2}(a) shows an example trajectory exhibiting negative stochastic entropy production, illustrating that entropy production for an individual trajectory can be negative even though the average remains nonnegative. We further verify the four integral fluctuation theorems in Figs.~\ref{Fig2}(b-e), with error bars below $1\%$. Since the bounds on work and heat are derived from the bound on $\langle\sigma\rangle$, we also confirm the tighter bound on system-bath entropy production,
\be
\ba
\langle\sigma\rangle\geq\langle\sigma_{\text{XY}}^{\text{hk}}\rangle+\langle\sigma_{\text{I}}^{\text{ex}}\rangle+\langle\Delta I\rangle\geq\langle\sigma_{\text{XY}}^{\text{hk}}\rangle+\langle\Delta I\rangle\geq\langle\Delta I\rangle,
\ea
\ee
by rewriting it as
\be
\ba
\label{e5e1}
\langle\sigma_{\text{XY}}\rangle\geq\langle\sigma_{\text{XY}}^{\text{hk}}\rangle+\langle\sigma_{\text{I}}^{\text{ex}}\rangle\geq\langle\sigma_{\text{XY}}^{\text{hk}}\rangle\geq0,
\ea
\ee
as shown in Fig.~\ref{Fig2}(f).

\begin{figure}[h]
\includegraphics[width=10cm]{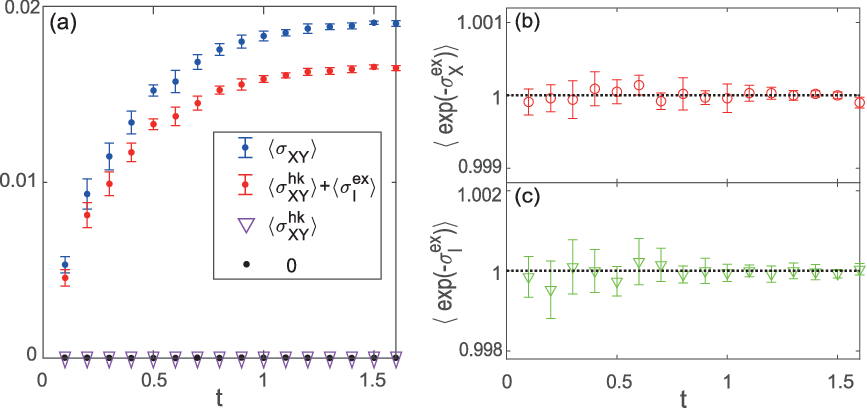}
\caption{(a) Numerical verification of the tighter bound on system-bath entropy production in the equilibrium limit. (b, c) Numerical verification of the new integral fluctuation theorems. Since $\sigma_{\text{X}}^{\text{hk}}$ and $\sigma_{\text{I}}^{\text{hk}}$ vanish, we do not show them.}
\label{Fig9986}
\end{figure}

By setting $\gamma=0$ in Eqs.~(\ref{eee1}) and (\ref{eee2}), the transition rates become time independent, and the system eventually reaches a steady state corresponding to equilibrium. This case provides another example for verifying the tighter bound on $\langle\sigma\rangle$ and the new integral fluctuation theorems, as illustrated in Fig.~\ref{Fig9986}.

%%%%%%%%%%%%%%%%%%%%%%%%%
%%%%%%%%%%%%%%%%%%%%%%% 

%%%%%%%%%%%%%%%%%%%%%%%%%%%%%%%%%%%%%%%%%%%%%%%%%%%%%%%%%
%%%%%%%%%%%%%%%%%%%%%%%%%%%%%%%%%%%%%%%%%%%%%%%%%%%%%%%%%

\section{The uncorrelated case}
\label{section4}
Here, we prove that the additional energy consumption, characterized by the entropy production $\langle\sigma_{\text{I}}^{\text{ex}}\rangle$, vanishes if the two subsystems are uncorrelated. The definition of $\langle\sigma_{\text{I}}^{\text{ex}}\rangle$ is written as $\langle\sigma_{\text{I}}^{\text{ex}}\rangle=\langle\sigma_{\text{XY}}^{\text{ex}}\rangle-\langle\sigma_{\text{X}}^{\text{ex}}\rangle$, 
where $\langle\sigma_{\text{I}}^{\text{ex}}\rangle\geq 0$ because
\be
\ba
\label{eq:29}
\langle\sigma_{\text{XY}}^{\text{ex}}\rangle &=\sum_{x_{\text{F}}(t),y}P_{\text{F}}[x_{\text{F}}(t),y]\ln{\frac{P_{\text{F}}[x_{\text{F}}(t),y]}{\overline{P}_{\text{B}}[x_{\text{B}}(t),y]}}\geq\sum_{x_{\text{F}}(t)}\{(\sum_y P_{\text{F}}[x_{\text{F}}(t),y])\ln{\frac{\sum_y P_{\text{F}}[x_{\text{F}}(t),y]}{\sum_y \overline{P}_{\text{B}}[x_{\text{B}}(t),y]}}\}\\
&=\sum_{x_{\text{F}}(t),y}P_{\text{F}}[x_{\text{F}}(t),y]\ln{\frac{P_{\text{F}}[x_{\text{F}}(t)]}{\overline{P}_{\text{B}}[x_{\text{B}}(t)]}}=\langle\sigma_{\text{X}}^{\text{ex}}\rangle.
\ea
\ee
In Eq.~(\ref{eq:29}), we have used the log sum inequality, with equality holding if and only if $P_{\text{F}}[x_{\text{F}}(t),y]/\overline{P}_{\text{B}}[x_{\text{B}}(t),y]$ does not depend on $y$~\cite{TMCOVER}. For uncorrelated subsystems $\text{X}$ and $\text{Y}$, this condition is satisfied because $P_{\text{F}}[x_{\text{F}}(t),y]/\overline{P}_{\text{B}}[x_{\text{B}}(t),y]=P_{\text{F}}[x_{\text{F}}(t)]/\overline{P}_{\text{B}}[x_{\text{B}}(t)]$, leading to $\langle\sigma_{\text{I}}^{\text{ex}}\rangle=\langle\sigma_{\text{XY}}^{\text{ex}}\rangle-\langle\sigma_{\text{X}}^{\text{ex}}\rangle=0$. An analogous reasoning applies to the housekeeping part, yielding $\langle\sigma_{\text{I}}^{\text{hk}}\rangle=0$ for uncorrelated subsystems. Alternatively, both $\sigma_{\text{I}}^{\text{ex}}$ and $\sigma_{\text{I}}^{\text{hk}}$ can be expressed using the mutual information between trajectories: $\sigma_{\text{I}}^{\text{ex}}=\ln({P_{\text{F}}[x_{\text{F}}(t)|y]}/{P_{\text{F}}[x_{\text{F}}(t)]})-\ln({\overline{P}_{\text{B}}[x_{\text{B}}(t)|y]}/{\overline{P}_{\text{B}}[x_{\text{B}}(t)]})$ and $\sigma_{\text{I}}^{\text{hk}}=\ln({P_{\text{F}}[x_{\text{F}}(t)|y]}/{P_{\text{F}}[x_{\text{F}}(t)]})-\ln({\overline{P}_{\text{F}}[x_{\text{F}}(t)|y]}/{\overline{P}_{\text{F}}[x_{\text{F}}(t)]})$. These information-related quantities vanish when $\text{X}$ and $\text{Y}$ are uncorrelated, which again shows that the additional energetic cost is necessary for the subsystems to maintain correlation. 

%%%%%%%%%%%%%%%%%%%%%%%%%
\begin{figure}[h]
\includegraphics[width=10.2cm,height=5.04cm]{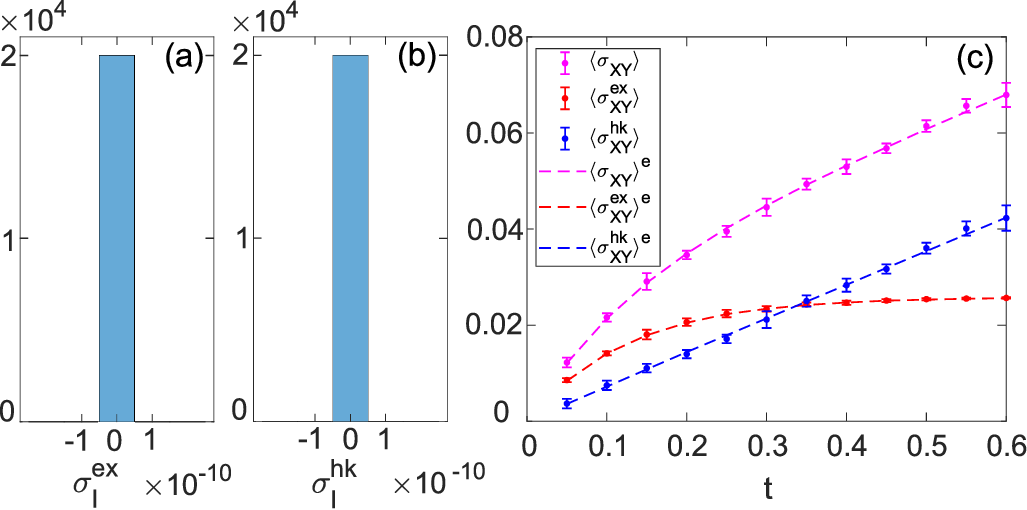}
\caption{(a, b) Histograms of the distributions of $\sigma_{\text{I}}^{\text{ex}}$ and $\sigma_{\text{I}}^{\text{hk}}$ are shown, with the vertical axis denoting the number of trajectories. (c) Confirmation of the accuracy of our codes. $\langle A\rangle$ is the simulated result using stochastic trajectories, while $\langle A\rangle^{\text{e}}$ is the exact result calculated via Eq.~(\ref{etep}-\ref{etshk}).}
\label{Fig9988}
\end{figure}
%%%%%%%%%%%%%%%%%%%%%%% 

As an illustrative example, we consider uncorrelated subsystems $\text{X}$ and $\text{Y}$ with $P(x,y)=P(x)P(y)$, and then numerically demonstrate the vanishing mixed components of excess and housekeeping entropy production. The system $\text{X}$ has three states, labeled $0$, $1$, and $2$, while system $\text{Y}$ has two states, labeled $0$ and $1$. The transition rates are chosen as 
\begin{equation}
    w^0=w^1=
    \begin{bmatrix}
        -3&1&2\\
        2&-2&2\\
        1&1&-4
    \end{bmatrix}
    ,
\end{equation}
and the initial probabilities are given as $P_i(0,0)=P_i(0,1)=0.2$, $P_i(1,0)=P_i(1,1)=0.2$, $P_i(2,0)=P_i(2,1)=0.1$. The probability evolutions can be obtained by solving the master equation, which yields:
\be
\ba
\label{jjjjjj}
P(0,0)&=0.15+0.05*\exp(-4t),\quad P(1,0)=0.25-0.05*\exp(-4t),\quad P(2,0)=0.1,\\
P(0,1)&=0.15+0.05*\exp(-4t),\quad P(1,1)=0.25-0.05*\exp(-4t),\quad P(2,1)=0.1.
\ea
\ee
The marginal probabilities are calculated as:
\be
\ba
P(x=0)&=P(0,0)+P(0,1)=0.3+0.1*\exp(-4t), \quad P(x=1)=P(1,0)+P(1,1)=0.5-0.1*\exp(-4t),\\
P(x=2)&=P(2,0)+P(2,1)=0.2,\quad P(y=0)=P(0,0)+P(1,0)+P(2,0)=0.5,\\ P(y=1)&=P(0,1)+P(1,1)+P(2,1)=0.5.
\ea
\ee
Since $P(x,y)=P(x)P(y)$ for all $x=0,1,2$ and $y=0,1$, the subsystems $\sysX$ and $\sysY$ are independent.

In this scenario, we use the Gillespie algorithm to generate stochastic trajectories and calculate the entropy production. In Fig.~\ref{Fig9988} (a) and (b), we plot the histograms of the distributions of mixed excess and housekeeping entropy production at $t_f=0.3$, showing that they are both zero for all $20000$ trajectories. This also underscores the essential role of the mixed excess and housekeeping entropy production components in sustaining correlations. 

By generating the stochastic trajectories, we can also numerically calculate the total, excess, and housekeeping entropy production, which are plotted as the points in Fig.~\ref{Fig9988} (c). Furthermore, we can also calculate the exact values of the total, excess, and housekeeping entropy production using Eq.~(\ref{etep}), Eq.~(\ref{etsex}), and Eq.~(\ref{etshk}). Here, the steady-state probabilities are given by:
$P^{\sysst}(0,0)=P^{\sysst}(0,1)=0.15$, $P^{\sysst}(1,0)=P^{\sysst}(1,1)=0.25$, and $P^{\sysst}(2,0)=P^{\sysst}(2,1)=0.1$. In Fig.~\ref{Fig9988} (c), the exact solutions for the total, excess, and housekeeping entropy production are plotted as pink-dashed, red-dashed, and blue-dashed lines, respectively. They agree well with the numerical results, verifying the accuracy of our numerical code.

%%%%%%%%%%%%%%%%%%%%%%%%%%%%%%%
%%%%%%%%%%%%%%%%%%%%%%%%%%%%%%%%%%%%%%%%%%%%%%%%%%%%%%%%%

%%%%%%%%%%%%%%%%%%%%%%%%
%%%%%%%%%%%%%%%%%%%%%%%%%%%%%%%%%%%%%%%%%%%%%%%%%%%%%%%%%

%%%%%%%%%%%%%%%%%%%%%%%%%%%%%%%%%%%%%%%%%%%%%%%%%%%%%%%%%